\documentclass[11pt]{article}

\usepackage[english]{babel}
\usepackage[T1]{fontenc}
\usepackage{lmodern}
\usepackage{graphicx}
\usepackage{geometry}
\usepackage{setspace}
\usepackage[round, authoryear]{natbib}
\usepackage{amsmath,amssymb,amsfonts,amsthm,bm,mathtools}
\usepackage{array,booktabs,multirow}
\usepackage{authblk}
\usepackage{caption}
\usepackage[ruled,lined]{algorithm2e}
\usepackage{hyperref}
\hypersetup{colorlinks=true,linkcolor=blue,citecolor=blue,urlcolor=blue}
\newcommand{\IG}{\operatorname{IG}}
\newcommand{\tr}{\operatorname{tr}}
\newcommand{\rest}{\mathrm{rest}}
\newcommand{\ind}{\mathbb{I}}
\newcommand{\A}{\mathcal{A}}
\newcommand{\I}{\mathcal{I}}
\newcommand{\tone}{\tau_{1,n}^{2}}
\newcommand{\tzero}{\tau_{0,n}^{2}}
\newcommand{\ut}{\widetilde{\bm{u}}}
\newcommand{\Normal}{\mathrm{N}}
\newcommand{\dd}{\mathop{}\!\mathrm{d}}
\DontPrintSemicolon
\SetKwInput{KwInput}{Input}
\SetKwInput{KwResult}{Result}
\SetKwFor{For}{for}{do}{end}
\providecommand{\regest}[2]{\mbox{#1{\fontsize{6}{7}\selectfont(#2)}}}
\newcommand{\ratMeanSD}[2]{%
	\ensuremath{\vcenter{\offinterlineskip
			\halign{\hfil##\hfil\cr
				\hbox{\fontsize{9}{9}\selectfont #1}\cr
				\noalign{\vskip 1.5pt}
				\hbox{\fontsize{6}{6}\selectfont (#2)}\cr
	}}}%
}

\theoremstyle{plain}
\newtheorem{theorem}{Theorem}
\newtheorem{prop}{Proposition}
\newtheorem{assumption}{Assumption}
\newtheorem{applemma}{Lemma}[section]
\newtheorem{appcor}{Corollary}[section]
\theoremstyle{remark}
\newtheorem{rmk}{Remark}

\title{PC-LeanQR: Partially Collapsed Lean Gibbs Sampling for High-Dimensional Quantile Regression}
\author[1]{Jiahao Wu}
\author[1]{Shanshan Qin\thanks{Corresponding author. Email address: \url{qinss@tjufe.edu.cn}.}}
\author[2]{Archer Gong Zhang}
\affil[1]{School of Statistics, Tianjin University of Finance and Economics}
\affil[2]{School of Mathematics and Statistics, University of Glasgow}
\date{}

\begin{document}
\maketitle

\begin{abstract}
	Bayesian quantile regression provides a rigorous probabilistic framework to model quantile-specific predictor effects and quantify their uncertainty.
	In this article, we propose PC-LeanQR, a computationally efficient Bayesian method for high-dimensional quantile regression. The method integrates a continuous spike-and-slab prior with a partially collapsed thinned Gibbs sampler to achieve both computational scalability and estimation accuracy. The sampler targets a thinned joint posterior that retains the full precision block for active coefficients while permitting conditionally independent updates for inactive ones. Meanwhile, it explores alternative active sets by sequentially updating each inclusion indicator alongside its corresponding coefficient. Under regularity conditions, we establish model selection consistency within the hierarchical Bayesian framework.	Extensive simulations demonstrate that PC-LeanQR outperforms both Bayesian and frequentist penalized competitors in parameter estimation and prediction. Furthermore, compared to other MCMC methods, it achieves greater sampling efficiency and produces the narrowest credible intervals. Finally, an application to rat eye TRIM32 data confirms its predictive performance at extreme quantiles and its ability to identify predictors whose importance differs across quantile levels. The \texttt{R} code that implements our method is available on GitHub at \href{https://github.com/jhwu9603-sketch/PC-LeanQR}{\texttt{PC-LeanQR}}.
\end{abstract}

\noindent{\bf Keywords}: Bayesian quantile regression, high-dimensional, variable selection, partially collapsed, Lean Gibbs sampling

\section{Introduction}
\label{sec:introduction}
The association between a predictor and a response may vary across
conditional quantiles. For example, a predictor may be weakly associated
with the response at the conditional median and more strongly associated
at an upper or lower quantile, or vice versa. By modeling conditional quantiles
as functions of the predictors, quantile regression can characterize
how these associations differ between the center and the tails of the
conditional distribution \citep{koenker1978}. In high-dimensional applications such as gene expression studies,
thousands of candidate predictors ($p$) may be measured on relatively few
observations ($n$). A central challenge is to identify which predictors are
associated with the quantile of interest and estimate their coefficients
reliably. The capacity of quantile
regression to capture heterogeneous predictor--response associations
has led to applications in many fields, and the resulting breadth
of applications has motivated extensive methodological research \citep{qiu2026}.

Regularization is a central tool for estimation and variable selection
in high-dimensional quantile regression. \citet{belloni2011} established
theoretical guarantees for $\ell_1$-penalized  quantile regression. \citet{wang2012}
studied nonconvex penalties in ultrahigh dimensions and allowed the
set of relevant predictors to vary across quantiles. \citet{zheng2015}
used adaptive $\ell_1$ penalties with a common tuning parameter over a
continuous range of quantile levels. Other approaches control sparsity
directly through $\ell_0$ penalties or constraints \citep{chenlee2023},
or combine an adaptive $\ell_1$ penalty with an $\ell_2$ penalty to
accommodate correlated predictors \citep{yangelastic2026}. Moreover, the nonsmooth quantile loss also poses computational challenges,
particularly when combined with a nonconvex penalty.
\citet{pengwang2015} developed an iterative coordinate descent
algorithm for this setting. \citet{tan2022} combined convolution
smoothing with concave regularization and fitted the resulting
estimator through a sequence of weighted $\ell_1$ problems.
\citet{man2024} developed a unified algorithm for several convex
penalties under convolution smoothing, while \citet{tang2024}
used finite smoothing to recover exact solutions to the original
penalized problem under suitable conditions.  In ultrahigh-dimensional settings, splitting the predictors
into blocks allows parts of the optimization to be carried out in
parallel. \citet{wen2025} developed a feature-splitting algorithm
based on three-block ADMM, and \citet{wu2026} proposed a feature-splitting
proximal point algorithm with applications to genomic data.
\citet{wufused2024} developed a multi-block ADMM algorithm for
quantile regression with a fused LASSO penalty. \citet{qiu2026} reviewed recent advances in quantile regression for
high-dimensional and complex data, including penalized estimation, debiasing, distributed learning, transfer learning, and machine learning-based approaches.

Bayesian approaches complement the frequentist literature on
high-dimensional quantile regression by using prior distributions
to regularize regression coefficients.
The asymmetric Laplace working
likelihood links Bayesian inference to the quantile check loss
\citep{yu2001}, and its normal--exponential representation
facilitates Gibbs sampling \citep{kozumi2011}. Early work connected
Bayesian shrinkage priors with LASSO, group LASSO, elastic net, and
adaptive LASSO penalties \citep{li2010,alhamzawi2012}. Most recent
work has developed more flexible shrinkage priors and sampling algorithms
for high-dimensional quantile regression models. \citet{zhangbridge2024} developed a
two-block MCMC algorithm for Bayesian bridge quantile regression.
\citet{kohns2024} introduced a horseshoe prior and a fast coefficient
sampler to improve the sampling efficiency.
\citet{fan2026} studied horseshoe, horseshoe+, and regularized
horseshoe priors for Bayesian median regression and developed
Gibbs samplers for posterior inference.  In models with explicit
inclusion indicators, the joint posterior quantifies uncertainty
about both coefficient values and which predictors are included.
Spike-and-slab priors introduce indicators that distinguish
coefficients subject to stronger and weaker shrinkage \citep{yu2013,xi2016}.
\citet{liu2024} combined two Laplace components with an asymmetric
Laplace working likelihood to develop the spike-and-slab quantile
LASSO, where their coordinate descent Expectation--Maximization (EM) algorithm computes sparse
posterior mode estimates. For data from multiple sources,
\citet{li2026} used a Gaussian spike-and-slab prior to select
predictors with effects shared across sources and applied a
low-rank correction to the variational posterior mean after
variable selection.

\begin{table}[!htbp]
	\centering
	\caption{Selected Bayesian quantile regression methods: prior specifications, computational algorithms, and software implementations.}
	\label{tab:bayesian-approaches}
	\small
	\setlength{\tabcolsep}{3pt}
	\renewcommand{\arraystretch}{1.04}
	\begin{tabular}{@{}
			>{\raggedright\arraybackslash}p{\dimexpr.235\linewidth-6pt\relax}
			>{\raggedright\arraybackslash}p{\dimexpr.315\linewidth-6pt\relax}
			>{\raggedright\arraybackslash}p{\dimexpr.195\linewidth-6pt\relax}
			>{\raggedright\arraybackslash}p{.255\linewidth}@{}}
		\toprule
		Methods & Priors & Algorithms & Software implementation \\
		\midrule
		BALQR \citep{alhamzawi2012}
		& Laplace prior with
coefficient-specific scales & Gibbs sampler
		& \texttt{R} package \texttt{Brq} \\
		QR-SSVS \citep{yu2013}
		& Point-mass spike-and-slab (Cauchy) prior  & Stochastic search variable selection
		& \texttt{R} package \texttt{MCMCpack::SSVSquantreg} \\
		BEQR \citep{xi2016}
		& Point-mass spike-and-slab   & Gibbs sampler
		& \texttt{R} package \href{https://math.pku.edu.cn/teachers/xirb/Software.html}{\texttt{BEQ}} \\
		HS-BQR \citep{kohns2024}
		& Global--local horseshoe prior & Gibbs sampler
		& \texttt{R} package  \href{https://github.com/davkoh/Horseshoe-Bayesian-Quantile-Regression}{\texttt{HS-BQR}} \\
		ssQLASSO \citep{liu2024}
		& Continuous spike-and-slab mixture double exponential prior  &  Expectation--Maximization
		& \texttt{R} package \texttt{emBayes} \\
		RBHS / RBHS+ / RBRHS \citep{fan2026}
		& Horseshoe / horseshoe+ / regularized horseshoe prior & Gibbs sampler
		& \texttt{R} package \texttt{pqrBayes} \\
		\bottomrule
	\end{tabular}
\end{table}

Table~\ref{tab:bayesian-approaches} summarizes selected high-dimensional Bayesian quantile regression methods, detailing their prior specifications, computational algorithms, and software implementations. Although these approaches have advanced the field, most remain computationally intensive in high-dimensional settings.  In particular, those relying on standard Gibbs samplers (e.g., BALQR, BEQR, HS-BQR) or stochastic search (e.g., QR-SSVS) are highly time-consuming, rendering them impractical for large-scale data.
The EM algorithm used in ssQLASSO offers faster computation but struggles to provide full posterior uncertainty quantification and is susceptible to local optima. More recently, \citet{fan2026} proposed RBHS and RBHS+ to improve the computational efficiency of MCMC sampling.
However, despite this gain in speed, they still suffer from limited estimation efficiency when applied to ultrahigh-dimensional settings, which can lead to suboptimal statistical accuracy and variable selection performance. These limitations motivate the development of our proposed PC-LeanQR method, which aims to achieve both high computational scalability and superior estimation efficiency.

We develop the PC-LeanQR method for efficient model estimation in ultrahigh-dimensional
Bayesian quantile
regression. Building on \citet{narisetty2019}, we use a continuous
Gaussian spike-and-slab prior and partition the regression coefficients into
active and inactive blocks.
To reduce the computational cost,
we define a thinned joint posterior that retains the dense precision
block for the active coefficients and permits conditionally independent
updates for the inactive coefficients.
The term \emph{Lean} in PC-LeanQR refers to this
simplification of the coefficient precision matrix.
Specifically, the proposed partially collapsed Gibbs sampler first updates the coefficients within the current active set as a block. Subsequently, it explores alternative active sets by sequentially updating each inclusion indicator and its corresponding coefficient as a pair during each sweep.
Theoretically, under regularity conditions, we establish the model selection consistency of the thinned joint posterior within the hierarchical Bayesian framework. Empirically, extensive simulations under four error distributions compare PC-LeanQR with established frequentist and Bayesian methods in terms of parameter estimation, prediction, and variable selection. For the MCMC-based competitors, we further assess algorithmic performance through the rank-normalized $\hat R$ diagnostic for convergence, effective sample size per second for sampling efficiency, and the width and coverage of credible intervals. These simulations demonstrate that PC-LeanQR generally achieves the lowest estimation and prediction errors, with PC-LeanQR and RBHS emerging as the top two methods for variable selection. Notably, among MCMC methods, PC-LeanQR delivers superior computational speed, better convergence diagnostics, and higher sampling efficiency, while yielding the narrowest credible intervals with competitive coverage probabilities. In the application to rat eye gene expression data, PC-LeanQR exhibits strong predictive performance, particularly at the extreme conditional quantiles of TRIM32 expression, while remaining highly competitive at the intermediate quantiles.  Furthermore, the probes it selects most often differ between the lower and the upper quantiles.

The remainder of the article is organized as follows.
Section~\ref{sec:skinny} introduces PC-LeanQR and describes its
posterior computation. Section~\ref{sec:theory} establishes model
selection consistency. Section~\ref{sec:simulations} reports the
simulation studies, and Section~\ref{sec:realdata} presents an
application to rat eye gene expression data. Section~\ref{sec:conclusion} concludes this article. Appendix~\ref{app:proofs} provides the detailed proofs, and Appendix~\ref{app:addsimulation} presents additional simulation results.

\section{Method}\label{sec:skinny}
	\subsection{Model specification}
For a fixed quantile level $\tau\in(0,1)$, consider a linear  regression model
\begin{equation}
	y_i=\alpha_\tau+\bm{x}_i^\top\bm{\beta}_\tau+\epsilon_i,
	~ i=1,\ldots,n,
	\label{eq:model}
\end{equation}
where $\bm{x}_i\in\mathbb{R}^p$ is the predictor vector,
$\alpha_\tau\in\mathbb{R}$ is an intercept, and
$\bm{\beta}_\tau\in\mathbb{R}^p$ contains the regression coefficients
at quantile level $\tau$. The error distribution of  $\epsilon_i$ has zero $\tau$th quantile, that is, $\Pr(\epsilon_i\leq 0\mid\theta)=\tau$. Thus, quantile regression (QR)
models the $\tau$th quantile of the response $y_i$ given predictors $\bm x_i$, i.e.,
\begin{align}
	Q_\tau(y_i\mid\bm{x}_i)
	=\alpha_\tau+\bm{x}_i^\top\bm{\beta}_\tau,  ~ i=1,\ldots,n.
\end{align}
Throughout, we  suppress
the subscript $\tau$ on $\alpha$ and $\bm{\beta}$ for notational
simplicity.  Classical quantile regression estimates this relationship by minimizing the sum of the check losses over all observations \citep{koenker1978}.
Following \citet{yu2001}, we use an asymmetric Laplace working
likelihood with independent errors and scale $\theta>0$. Let
$\bm y=(y_1,\ldots,y_n)^\top$ and
$\bm X=(\bm x_1,\ldots,\bm x_n)^\top$. The
working likelihood is
\begin{align}
	L(\alpha,\bm\beta,\theta;\bm y,\bm X)
	= \prod_{i=1}^n
	f_\tau(y_i-\alpha-\bm x_i^\top\bm\beta\mid\theta),
	\label{eq:working-likelihood}
\end{align}
where 	$f_\tau(\epsilon\mid\theta)
= \frac{\tau(1-\tau)}{\theta}
\exp\{-\rho_\tau(\epsilon)/\theta\}$ is the error density, and $\rho_\tau(\epsilon)=\epsilon\{\tau-\mathbb I(\epsilon<0)\}$
is the check loss function.
Under the Bayesian framework, to facilitate posterior computation, we express the asymmetric
Laplace distribution $\operatorname{ALD}_\tau(0,\theta)$ through a normal--exponential mixture
\citep{kozumi2011}, i.e., $
	\epsilon_i
	=\theta\varphi_1u_i
	+\theta\varphi_2\sqrt{u_i}\,w_i, ~  i = 1, \ldots, n,$
where $	u_i\sim\operatorname{Exp}(1),$ 	$w_i\sim\Normal(0,1),$ and $u_i$ is independent of $w_i$, $\varphi_1=(1-2\tau)/\{\tau(1-\tau)\}$, and $\varphi_2^2=2/\{\tau(1-\tau)\}$.	Define rescaled latent variables
$\widetilde u_i=\theta u_i \sim\operatorname{Exp}(\theta), i = 1, \ldots, n$. Conditional on  $\widetilde u_i$, the model
reduces to a Gaussian linear regression with observation-specific
variances,
which yields  the equivalent hierarchical
representation of 	$y_i$,
\begin{align}
	y_i\mid\alpha,\bm{\beta},\widetilde u_i,\theta
	\sim\Normal\left(
	\alpha+\bm{x}_i^\top\bm{\beta}
	+\varphi_1\widetilde u_i,\,
	\theta\varphi_2^2\widetilde u_i
	\right).
	\label{eq:augmented-model}
\end{align}
Therefore, we can obtain the augmented likelihood
\begin{align}
	L_{\mathrm{aug}}(\bm{y},\ut\mid\alpha,\bm{\beta},\theta,\bm{X})
	=\prod_{i=1}^n
	\phi(y_i; \alpha+\bm{x}_i^\top\bm{\beta}
	+\varphi_1\widetilde u_i, \theta\varphi_2^2\widetilde u_i)
	f(\widetilde u_i\mid\theta),
	\label{eq:augmented-likelihood}
\end{align}
where $\phi(\cdot ; \mu,\sigma^2)$ is the normal density with mean $\mu$ and variance $\sigma^2$, and $f(\widetilde u_i\mid\theta)
=\theta^{-1}\exp(-\widetilde u_i/\theta).$
Since integrating out the latent
variables $\ut$ recovers the original asymmetric Laplace likelihood \eqref{eq:working-likelihood},
the augmentation preserves the marginal posterior of the model
parameters.
This representation makes the log-likelihood quadratic in the regression parameters, which is compatible with the
Gaussian spike-and-slab prior and yields Gaussian full conditional
distributions for the regression parameters, together with
tractable updates for the latent variables and scale parameter.
The resulting augmentation provides a convenient basis for Gibbs
sampling.

	In high-dimensional settings,   $p$ may be comparable to or exceed $n$, making
unregularized estimation unstable or nonunique. We focus on sparse settings
in which a relatively small subset of predictors contributes
meaningfully to the conditional quantile of interest. Such sparsity assumptions have been widely adopted in the high-dimensional quantile regression literature. Early developments primarily relied on penalization to achieve simultaneous estimation and variable selection.
Within a Bayesian framework, a broad range of shrinkage priors has been developed to regularize
Bayesian quantile regression in high-dimensional settings.
Approaches connected prior specification to classical penalties,
including the LASSO, group LASSO, and elastic net \citep{li2010},
while adaptive LASSO formulations introduced coefficient-specific
shrinkage \citep{alhamzawi2012}.
Subsequent developments have emphasized more flexible shrinkage
mechanisms. Continuous spike-and-slab priors allow different degrees of shrinkage for negligible
and substantial coefficients \citep{dai2023,liu2024}.
Alternatively, the horseshoe prior combines a global shrinkage
parameter with coefficient-specific local scales, allowing substantial
signals to escape strong shrinkage \citep{kohns2024}.
This approach has also been applied to high-dimensional ordinal
quantile regression \citep{dao2026}, while an asymmetric horseshoe+
prior has been developed with variational Bayes inference to
accommodate asymmetry in regression coefficients \citep{wang2026}.
Related work uses a heavy-tailed scaled Student-$t$ prior within
a PAC-Bayesian framework for high-dimensional quantile prediction
\citep{mai2025}.
Spike-and-slab priors have further been incorporated into scalable
models for multi-source heterogeneous quantile regression to support
simultaneous estimation and feature selection \citep{li2026}.

\subsection{Prior design}\label{sec:prior-design}
Variable selection identifies which predictors enter the active model. We connect these variable selection indicators to the
regression coefficients through a continuous spike-and-slab
prior, where active predictors are assigned to the slab component,
whereas inactive predictors are assigned to the spike component.
The spike is intended to concentrate coefficients near zero,
representing negligible contributions to the conditional
quantile. This motivates a hierarchical prior that permits different degrees
of shrinkage across coefficients while accounting for uncertainty
in their component allocations and magnitudes.
For each predictor, let $Z_j$ denote the component to which its
coefficient is allocated in the continuous spike-and-slab prior, i.e.,
\begin{equation}
	Z_j=
	\begin{cases}
		1, & \text{if coefficient $\beta_j$ is allocated to the slab},\\
		0, & \text{if coefficient $\beta_j$ is allocated to the spike},
	\end{cases}
	\qquad j=1,\ldots,p.
\end{equation}
Define the active set $\mathcal A=\{j:Z_j=1\}$ and the inactive set
$\mathcal I=\{1,\ldots,p\}\setminus\mathcal A$. The active model size is
$s=|\mathcal A|=\sum_{j=1}^p Z_j$.  Since the spike component is continuous, being inactive does
not impose the exact restriction $\beta_j=0$.
We remark that the intercept
is always included and is excluded from the selection indicators.

The likelihood parameters are
the intercept $\alpha$, the slope vector $\bm{\beta}$, and the
asymmetric Laplace scale $\theta$. The latent indicators
$\bm{Z}=(Z_1,\ldots,Z_p)^\top$ describe the allocation of slope
coefficients to the active and inactive prior components.   Under this formulation, each coefficient is allocated to one of two components with different degrees of shrinkage, providing a natural mechanism for distinguishing active and inactive predictors. The connection between hierarchical spike-and-slab priors and selective shrinkage was further developed by \citet{ishwaran2005}. Let $\tone$ and $\tzero$ denote the slab and spike variances, respectively.
We assign  priors on $ \bm \beta, \bm Z, \alpha, \theta$ as follows,
\begin{align}
	\beta_j\mid Z_j,\tone,r
	&\overset{\mathrm{ind}}{\sim}
	\begin{cases}
		\Normal(0,\tone), & Z_j=1,\\
		\Normal(0,\tzero), & Z_j=0,
	\end{cases}
	\label{eq:spike-slab}\\
	Z_j\mid q_n
	&\overset{\mathrm{ind}}{\sim}
	\operatorname{Bernoulli}(q_n),	~ j=1,\ldots,p, \label{eq:z-prior}\\
	\alpha &\sim\Normal(0,\sigma_{\mathrm{int},0}^2), 0<\sigma_{\mathrm{int},0}^2<\infty,\label{eq:int-slab}\\
	\theta &\sim\IG(a_\theta,b_\theta).
	\label{eq:q-theta-priors}
\end{align}
The hyperparameters $\sigma_{\mathrm{int},0}^2$, $a_\theta$, and $b_\theta$
are fixed. In the current implementation, $\sigma_{\mathrm{int},0}^2=100$,
$a_\theta=2$, and $b_\theta=1$. The slope prior is governed by the
unknown variances $\tone$ and $\tzero$. The component with $Z_j=0$
is intended to provide stronger shrinkage when $\tzero<\tone$;
the variance ordering is not imposed by the ratio prior below.
Because both components are continuous, $Z_j=0$ does not set
$\beta_j$ exactly to zero. The indicators describe component allocations,
and the prior on $\bm Z$ is governed by the unknown inclusion probability $q_n$.
The high-dimensional variable selection theory of \citet{narisetty2014} and
\citet{narisetty2019} relies on sample-size-dependent spike-and-slab variances under additional
assumptions. In the numerical studies of \citet{narisetty2019}, $\tzero = 1/n$ and $\tone =
\max\{p^{2.1}/(100n),1\}$, whereas \citet{li2026} used $\tzero = 1/n$ and $\tone = 1$.
\citet{liu2024} employed the Schwarz information criterion (SIC) to select the optimal pair of
spike-and-slab parameters, while \citet{zhou2023} used a point-mass spike and a Gamma mixing
distribution for the slab variance.
In our specification, however, we assign hyperpriors to the slope variance scale and inclusion probability,  allowing them
to be learned jointly with the likelihood parameters and
selection indicators. Instead of assigning a hyperprior on $\tzero$ directly, we introduce a variance ratio $r >0$, such that $r = \tzero/\tone$. Then $\tzero=r\tone$ and is
therefore not a separate free parameter. Herein, we use the
inverse-Gamma (IG) parameterization for $\tone $, $r$, and a Beta prior for $q_n$, i.e.,
\begin{align}\label{eq:hyperpriors}
	q_n &\sim\operatorname{Beta}(a_q,b_q), ~ a_q,b_q >0,\\
	\tone &\sim\IG(\gamma_1,b_1), \gamma_1,b_1 >0,\\
	r & \sim\IG(a_r,b_r), ~a_r,b_r >0,
\end{align}
where the density function for IG is
$ f(v\mid a,b) \propto  v^{-a-1}\exp(-b/v), v>0.$
All shape and scale hyperparameters are prespecified.

\subsection{Joint posterior distribution and conditional posteriors}
\label{sec:posterior-computation}

Throughout, the quantile level $\tau\in(0,1)$ is fixed, and
all distributions are conditional on the observed design matrix
$\bm X$. We distinguish the regression parameters
$(\alpha,\bm\beta,\theta)$, latent variables $\ut$, selection
indicators $\bm Z$, and random prior hyperparameters
$(\tone,r,q_n)$. Their collection is
$
\bm\Theta
=
(\alpha,\bm\beta,\theta,\bm Z,\ut,\tone,r,q_n).$
The spike variance is determined by $\tzero=r\tone$ and is
not an additional free parameter. The quantities
$\sigma_{\mathrm{int},0}^2$, $a_\theta$, $b_\theta$, $\gamma_1$,
$b_1$, $a_r$, $b_r$, $a_q$, and $b_q$ are prespecified.

We assume that the priors on
$\alpha$, $\theta$, $\tone$, $r$, and $q_n$ are mutually
independent. Conditional on $(\bm Z,\tone,r)$, the slope
coefficients are independent, and conditional on $q_n$,
the indicators are independent. Let $p_0$ denote the joint prior density of
$(\alpha,\bm\beta,\theta,\bm Z,\tone,r,q_n)$, i.e.,
\begin{align}\label{eq:joint-prior-factorization}
	p_0 =	p(\alpha)p(\theta)p(\tone)p(r)p(q_n)p(\bm\beta, \bm Z \mid\tau_{1,n}^2,r,q_n),
\end{align}
where
\begin{align*}
	p(\alpha) &= \frac{1}{\sqrt{2\pi\sigma_{\mathrm{int},0}^2}}
	\exp\left\{-\frac{\alpha^2}{2\sigma_{\mathrm{int},0}^2}\right\}, &
	p(\theta) &= \frac{b_\theta^{a_\theta}}{\Gamma(a_\theta)}
	\theta^{-a_\theta-1}
	\exp\left\{-\frac{b_\theta}{\theta}\right\},\\
	p(\tau_{1,n}^2) &= \frac{b_1^{\gamma_1}}{\Gamma(\gamma_1)}
	(\tone)^{-\gamma_1-1}
	\exp\left\{-\frac{b_1}{\tone}\right\}, &
	p(r) &= \frac{b_r^{a_r}}{\Gamma(a_r)}
	r^{-a_r-1}
	\exp\left\{-\frac{b_r}{r}\right\},\\
	p(q_n) &= \frac{\Gamma(a_q+b_q)}{\Gamma(a_q)\Gamma(b_q)}
	q_n^{a_q-1}(1-q_n)^{b_q-1}, & &
\end{align*}
and
\[
	p(\bm\beta, \bm Z \mid\tau_{1,n}^2,r,q_n)
	=\prod_{j=1}^p
	\left\{
	q_n\phi(\beta_j;0,\tone)
	\right\}^{Z_j}
	\left\{
	(1-q_n)\phi(\beta_j;0,\tzero)
	\right\}^{1-Z_j}.
\]
Together with the  augmented likelihood in \eqref{eq:augmented-likelihood},
we have the joint posterior,
\begin{align}
	\pi(\bm\Theta\mid\bm y,\bm X)
	& \propto 	L_{\mathrm{aug}}(\bm{y},\ut\mid\alpha,\bm{\beta},\theta,\bm{X}) p_0.	\label{eq:joint-posterior-expanded}
\end{align}
Here and below, proportionality suppresses only factors
that are constant with respect to all unknown quantities
in the relevant distribution. ``$\mathrm{rest}$'' denotes
other required unknown quantities and the observed data.
Let
\begin{equation}
	\bm W
	=
	\operatorname{diag}\left(
	\frac{1}{\theta\varphi_2^2\widetilde u_1},
	\ldots,
	\frac{1}{\theta\varphi_2^2\widetilde u_n}
	\right),~
	\bm D_Z
	=
	\operatorname{diag}\left(
	\frac{Z_j}{\tone}
	+
	\frac{1-Z_j}{\tzero}
	\right)_{j=1}^p.
\end{equation}
The conditional posterior of  $\bm\beta|\mathrm{rest}$ follows a multivariate normal distribution, i.e.,
\begin{align}
	\bm\beta\mid\mathrm{rest}
	&\sim
	\Normal_p(\bm m,\bm Q^{-1}),	\label{eq:beta-full-conditional}\\
	\bm Q =
	\bm X^\top\bm W\bm X+\bm D_Z, ~&
	\bm m  =
	\bm Q^{-1}
	\bm X^\top\bm W(\bm y-\alpha\bm 1_n-\varphi_1\ut). \nonumber
\end{align}
The full conditional posterior in \eqref{eq:beta-full-conditional}
requires sampling from a $p$-dimensional Gaussian distribution
with a generally dense precision matrix. Direct formation and
factorization of this matrix require
$O(np^2+p^3)$ operations and $O(p^2)$ additional storage.
Although alternative exact Gaussian sampling algorithms can
reduce this cost, a direct implementation can be prohibitive
when $p$ is large. Following the principle of Skinny Gibbs in
\citet{narisetty2019}, we restrict the dense coefficient
update to the current active model and update the inactive
coefficients independently.

For a predictor index $j$, write
$\bm x_j=(x_{1j},\ldots,x_{nj})^\top$ for the $j$th column of $\bm X$. The shrinkage induced by common spike and slab variances depends on
the scales of the predictors. Centering and scaling each predictor
column so that $\bm1_n^\top\bm x_j=0$ and
$\bm x_j^\top\bm x_j=n$ places the regression coefficients on a
comparable scale and provides a common reference scale for the inactive-block approximation.
Rewrite the coefficient precision matrix $\bm Q$ as
\begin{align}
	\bm Q=
	\begin{pmatrix}
		\bm X_{\mathcal A}^{\top}\bm W\bm X_{\mathcal A}
		+(\tone)^{-1}\bm I_s
		&
		\bm X_{\mathcal A}^{\top}\bm W\bm X_{\mathcal I}
		\\
		\bm X_{\mathcal I}^{\top}\bm W\bm X_{\mathcal A}
		&
		\bm X_{\mathcal I}^{\top}\bm W\bm X_{\mathcal I}
		+(\tzero)^{-1}\bm I_{p-s}
	\end{pmatrix}.
\end{align}
In light of \citet{narisetty2019}, we thin this dense matrix to obtain the block-diagonal approximation as follows
\begin{equation}
	\bm Q_{\mathrm{Th}}
	=
	\begin{pmatrix}
		\bm X_{\mathcal A}^{\top}\bm W\bm X_{\mathcal A}
		+(\tone)^{-1}\bm I_s
		&
		\bm 0
		\\
		\bm 0
		&
		\left(
		\operatorname{tr}(\bm W)+(\tzero)^{-1}
		\right)\bm I_{p-s}
	\end{pmatrix}.
	\label{eq:skinny-precision}
\end{equation}
This thinning preserves the full weighted Gram matrix within the
active set, omits the active--inactive cross terms, and simplifies
the inactive weighted Gram matrix through a common diagonal
approximation, say,
$
\bm X_{\mathcal I}^{\top}\bm W\bm X_{\mathcal I}
\approx
\operatorname{tr}(\bm W)\bm I_{p-s}$.
This simplifies computation without assuming that the
observed predictor columns are orthogonal. Standardization controls
the scale of each column, but does not eliminate weighted
cross-products between columns or make their weighted sums of
squares identical. We explicitly define a thinned joint posterior that
yields the simplified coefficient update and derive all remaining
full conditional posteriors.
Define the augmented active-model likelihood as follows,
\begin{align}
	L_{\mathrm{aug},\mathcal A}
	&=
	\prod_{i=1}^n
	\phi\left(
	y_i;\,
	\alpha+\sum_{j\in\mathcal A}x_{ij}\beta_j
	+\varphi_1\widetilde u_i,\,
	\theta\varphi_2^2\widetilde u_i
	\right)
	\prod_{i=1}^n
	\theta^{-1}\exp(-\widetilde u_i/\theta).
	\label{eq:propriety-active-likelihood}
\end{align}
Then the thinned joint posterior target is given by
\begin{equation}
	\pi_{\mathrm{Th}}(\bm\Theta\mid\bm y,\bm X)
	\propto
	L_{\mathrm{aug},\mathcal A}
	\exp\left\{
	-\frac12\operatorname{tr}(\bm W)
	\sum_{j\in\mathcal I}\beta_j^2
	\right\}  p_0,
	\label{eq:skinny-joint-target}
\end{equation}
where $p_0$ is the complete prior density in
\eqref{eq:joint-prior-factorization}.
Only active coefficients
enter the response likelihood, and an additional quadratic
factor is imposed on the inactive coefficients to allow subsequent
changes in the indicator configuration. This construction
offers the greatest computational benefit when the active set is
small relative to the full predictor set, that is, $s\ll p$. Based on \eqref{eq:skinny-joint-target},  we now derive the conditional posteriors for $\alpha,\bm\beta,\theta,\bm Z,\ut,\tone,r,q_n$.

\paragraph{(1) Intercept  $\alpha$ and regression coefficients $\bm \beta$.} Let
$\bm H_{\mathcal A}=(\bm 1_n,\bm X_{\mathcal A}) \in \mathbb{R}^{n \times (s+1)},~
\bm V_{\mathcal A}=\operatorname{diag}
\{\sigma_{\mathrm{int},0}^2,\tone,\ldots,\tone\} \in \mathbb{R}^{(s+1) \times (s+1)}.$ The joint update of the intercept ($\alpha$) and active coefficients ($\bm\beta_{\mathcal A}$) and the update
of the inactive coefficients ($\bm\beta_{\mathcal I}$) use the following full conditionals,
\begin{align}
	\begin{pmatrix}\alpha\\\bm\beta_{\mathcal A}\end{pmatrix}
	\mid\mathrm{rest}
	&\sim 	\Normal_{s+1}\left(
	\bm Q_{\alpha,\mathcal A}^{-1}\bm H_{\mathcal A}^{\top}\bm W
	(\bm y-\varphi_1\ut),\,
	\bm Q_{\alpha,\mathcal A}^{-1}\right),
	\label{eq:skinny-joint-active-intercept}\\
	\bm \beta_{\I}\mid\mathrm{rest}
	&\sim
	\Normal_{p-s} \left(
	\bm	0,\,
	(\tr(\bm W )+ \tau_{0,n}^{-2})^{-1}\bm I_{p-s}
	\right),	\label{eq:skinny-inactive-update}
\end{align}
where $\bm Q_{\alpha,\mathcal A}
=\bm H_{\mathcal A}^{\top}\bm W\bm H_{\mathcal A}
+\bm V_{\mathcal A}^{-1}.$ When $\mathcal A$ is empty, the joint
Gaussian update reduces to the intercept update.
Since the inactive regression coefficients are conditionally independent, we can draw $\beta_j\mid\mathrm{rest} \overset{\mathrm{iid}}{\sim}  \Normal(0, (\tr(\bm W )+ \tau_{0,n}^{-2})^{-1})$ for $j \in \I$.
\paragraph{(2) Selection-indicator $\bm Z$.}
For each $j$, define
$
\mathcal A_{-j}
=
\{k\ne j:Z_k=1\},$
and the residual excluding predictor $j$,
$
\bm r_{-j}
=
\bm y - \varphi_1\ut-\alpha\bm 1_n
-\bm X_{\mathcal A_{-j}}
\bm\beta_{\mathcal A_{-j}}.$
Holding all other quantities fixed, changing $Z_j$ from
zero to one yields that
\begin{align*}
	\ell_j^{\mathrm{Th}}
	&=
	\log\frac{
		\Pr_{\mathrm{Th}}(Z_j=1\mid\mathrm{rest})
	}{
		\Pr_{\mathrm{Th}}(Z_j=0\mid\mathrm{rest})
	}
	\nonumber\\
	&=
	\log\frac{q_n}{1-q_n}
	+\frac12\log r
	+\frac{\beta_j^2}{2\tone}\left(\frac1r-1\right)+
	\beta_j\bm x_j^\top\bm W\bm r_{-j}
	+
	\frac{\beta_j^2}{2}
	\left(
	\operatorname{tr}(\bm W)
	-\bm x_j^\top\bm W\bm x_j
	\right).
	\label{eq:z-trace-log-odds}
\end{align*}
Therefore, we update $Z_j$ sequentially according to
\begin{equation}
	Z_j\mid\mathrm{rest}
	\sim
	\operatorname{Bernoulli}
	\left(\text{logit}^{-1}(\ell_j^{\mathrm{Th}})
	\right).
	\label{eq:skinny-fixed-indicator-update}
\end{equation}

\paragraph{(3) Latent variable $\tilde{\bm u}$ and scale parameter $\theta$.}
Define the residuals
$e_{i,\mathcal A}
=
y_i-\alpha-
\bm x_{i,\mathcal A}^\top\bm\beta_{\mathcal A}, ~ i = 1, \ldots, n$. Then the conditional posterior distributions of $\tilde{u}_i$  and $\theta$ are given by,
\begin{align}
	\widetilde u_i\mid\mathrm{rest}
	&\sim
	\operatorname{GIG}
	\left(
	\frac12,\,
	\frac{e_{i,\mathcal A}^2 +\bm \beta_{\I}^\top\bm \beta_{\I}}{\theta\varphi_2^2},\,
	\frac{1}{\theta}
	\left(2+\frac{\varphi_1^2}{\varphi_2^2}\right)
	\right),
	\label{eq:skinny-u-update} \\
	\theta \mid\mathrm{rest}
	&\sim
	\IG\left(
	a_\theta+\frac{3n}{2},\,
	b_\theta+\sum_{i=1}^n\widetilde u_i
	+\frac{1}{2\varphi_2^2}
	\sum_{i=1}^n
	\frac{(e_{i,\mathcal A}-\varphi_1\widetilde u_i)^2 + \bm \beta_{\I}^\top\bm \beta_{\I}}{\widetilde u_i}
	\right).
	\label{eq:skinny-theta-update}
\end{align}
Here $\operatorname{GIG}(\lambda,\chi,\psi)$ has density proportional to
$u^{\lambda-1}\exp\{-(\chi/u+\psi u)/2\}$ on $u>0$.
The inactive regression coefficient contribution $\bm \beta_{\I}^\top\bm \beta_{\I}$ in the conditional distributions of
$\ut$ and $\theta$ must be retained to maintain
compatibility with the same joint target.
\paragraph{(4) Hyperparameters.}The
conditional posteriors of  hyperparameters retain their conjugate forms, i.e.,
\begin{align}
	\tone\mid\mathrm{rest}
	&\sim
	\IG\left(
	\gamma_1+\frac p2,\,
	b_1+\frac12\left(\bm \beta_{\A}^\top\bm \beta_{\A}+\frac{\bm \beta_{\I}^\top\bm \beta_{\I}}{r}\right)
	\right),
	\label{eq:skinny-slab-update}\\
	r\mid\mathrm{rest}
	&\sim
	\IG\left(
	a_r+\frac{p-s}{2},\,
	b_r+\frac{\bm \beta_{\I}^\top\bm \beta_{\I}}{2\tone}
	\right),
	\label{eq:skinny-ratio-update}\\
	q_n\mid\mathrm{rest}
	&\sim
	\operatorname{Beta}(a_q+s,b_q+p-s).
	\label{eq:skinny-q-update}
\end{align}
In particular, inactive
regression coefficients still contribute to both variance updates ($\tone, \tzero$).
\begin{rmk}\label{Remark:collapsed_int}
{Partially collapsed update for $\alpha$.}
	Alternatively, we can update $\alpha$ and $\bm\beta_\A$ separately
	from their Gaussian full conditionals,
	\begin{align}
		\alpha\mid\rest
		\sim \Normal(m_\alpha,v_\alpha^2),~
		\bm\beta_\A\mid\rest
		\sim \Normal_s(\bm m_\A,\bm Q_\A^{-1}),
		\label{eq:skinny-Sep-update}
	\end{align}
where
	\begin{align*}
		v_\alpha^2
		&= \left(\sigma_{\mathrm{int},0}^{-2}+ \tr(\bm W)\right)^{-1}, &
		m_{\alpha}
		&= v_\alpha^2\bm 1_n^\top\bm W
		\left(\bm y - \bm X_{\mathcal A}\bm\beta_{\mathcal A} - \varphi_1\ut\right),\\
		\bm Q_{\mathcal A}
		&= \bm X_{\mathcal A}^\top\bm W\bm X_{\mathcal A}+(\tone)^{-1}\bm I_{s}, &
		\bm m_{\mathcal A}
		&= \bm Q_{\mathcal A}^{-1}\bm X_{\mathcal A}^\top\bm W
		(\bm y-\alpha\bm 1_n-\varphi_1\ut).
	\end{align*}
	To reduce dependence on the latent variables, we perform an
	additional slice update of $\alpha$ by integrating out $\ut$
	from \eqref{eq:skinny-joint-target}. The resulting conditional
	density is
	\begin{align}
		\pi_{\mathrm{Th}}(\alpha\mid\rest)
		&\propto \exp\left\{
		-\frac{\alpha^2}{2\sigma_{\mathrm{int},0}^2}
		-\frac{1}{2\theta}\sum_{i=1}^n
		\left[
		\sqrt{e_{i,\A}^2+\|\bm\beta_\I\|_2^2}
		+(2\tau-1)e_{i,\A}
		\right]\right\},
		\label{eq:skinny-collapsed-intercept}
	\end{align}
	where we recall that $e_{i,\A}=y_i-\alpha-\bm x_{i,\A}^\top\bm\beta_\A$
	and $\rest$ excludes $\ut$.
	We use a stepping-out and shrinkage slice transition with
	initial width one \citep{neal2003}, which leaves this conditional
	density invariant. Immediately resampling $\ut$ before updating
	$\theta$ or $\bm Z$ preserves the thinned joint posterior.
\end{rmk}
\begin{rmk}
	{Partially collapsed update for $(\beta_j,Z_j)$.}
	For each Gibbs sampling, we can jointly update $(\beta_j,Z_j)$ by first sampling $Z_j$
	with $\beta_j$ integrated out and then sampling $\beta_j$
	conditional on the newly sampled $Z_j$. Throughout this
	update, all other unknown quantities are held fixed. Thus, the first step samples $Z_j$ sequentially according to
	\begin{equation}
		Z_j\mid\mathrm{rest}
		\sim
		\operatorname{Bernoulli}
		\left(	\mathrm{logit}^{-1}(\widetilde{\ell_j}^{\mathrm{Th}})
		\right),
		\label{eq:skinny-indicator-update}
	\end{equation}
	where  the `$\mathrm{rest}$' excludes $\beta_j$, and
	\begin{align*}
		\widetilde{\ell_j}^{\mathrm{Th}}=
		\log\frac{q_n}{1-q_n}
		+\frac12\log\left\{
		1+\tzero\operatorname{tr}(\bm W)
		\right\} -
		\frac12\log\left\{
		1+\tone\bm x_j^\top\bm W\bm x_j
		\right\}
		+
		\frac{
			\tone(\bm x_j^\top\bm W\bm r_{-j})^2
		}{
			2(1+\tone\bm x_j^\top\bm W\bm x_j)
		}.
		\label{eq:joint-beta-z-log-odds}
	\end{align*}
	Immediately after sampling $Z_j$, the second step draws
	\begin{equation}
		\beta_j\mid Z_j,\mathrm{rest}
		\sim
		\begin{cases}
			\displaystyle
			\Normal\left(
			\frac{
				\tone\bm x_j^\top\bm W\bm r_{-j}
			}{
				1+\tone\bm x_j^\top\bm W\bm x_j
			},
			\frac{
				\tone
			}{
				1+\tone\bm x_j^\top\bm W\bm x_j
			}
			\right),
			& Z_j=1,\\[4mm]
			\displaystyle
			\Normal\left(
			0,\,
			(\tr(\bm W )+ \tau_{0,n}^{-2})^{-1}
			\right),
			& Z_j=0.
		\end{cases}
		\label{eq:joint-beta-z-coefficient}
	\end{equation}
	These two steps generate a draw from
	$\Pr_{\mathrm{Th}}(\beta_j,Z_j\mid\mathrm{rest})$ \citep{vandyk2008}.
	The pairs are updated sequentially for $j=1,\ldots,p$,
	recomputing $\mathcal A_{-j}$ and $\bm r_{-j}$ from the
	most recently available values.  This block update allows an inactive coefficient to enter
	the active model and receive a data-informed coefficient
	draw in the same step. It avoids conditioning the inclusion
	decision on a potentially very small current spike draw,
	although improved mixing is not guaranteed in every design. A sequential sweep of these pair updates is a valid Gibbs
	update for the thinned joint posterior. An additional joint
	Gaussian update of the active coefficients is included
	to address dependence among correlated active predictors.
\end{rmk}
\begin{rmk}
	The prior on $r$ has support $(0,\infty)$, so it
	does not enforce $\tzero<\tone$. Thus, the terms ``spike''
	and ``slab'' describe the intended shrinkage roles rather
	than an imposed variance ordering. If the ordering is
	required, the prior on $r$ can instead be restricted to
	$(0,1)$, in which case its full conditional is the
	corresponding inverse-Gamma distribution truncated to
	$(0,1)$. The unrestricted specification does not itself establish convergence of $r$ or model selection consistency.
\end{rmk}
\subsection{The proposed partially collapsed Gibbs sampler}\label{sec:implemented-sampler}
We initialize $\tone$, $r$, $\theta$, and $q_n$ from their respective
priors, set $\alpha=0$, draw
$\widetilde u_i\sim\operatorname{Exp}(\theta)$ and
$Z_j\sim\operatorname{Bernoulli}(q_n)$, and draw each slope from
\eqref{eq:spike-slab}. A user-specified seed controls initialization and subsequent sampling. Algorithm~\ref{alg:thinned-sampler} summarizes the proposed partially
collapsed Gibbs sampler targeting the thinned joint posterior
defined in \eqref{eq:skinny-joint-target}. The complete sampling loop is implemented in \texttt{C++} using \texttt{Rcpp} and
\texttt{RcppArmadillo}, with a reference implementation provided in \texttt{R}.
Compiled code is cached for reuse within
each \texttt{R} session.  To facilitate reproducibility, the code and implementation of PC-LeanQR are publicly available at \url{https://github.com/jhwu9603-sketch/PC-LeanQR}.

The coefficient-block update in Block 2 and the subsequent coordinate-pair updates in  Block 5 serve complementary purposes. Conditional on the current indicators, the joint update of the intercept and active coefficients accommodates their posterior dependence and permits coordinated moves within the current active set. The subsequent coordinate-pair sweep explores changes in active-set membership. For each predictor, integrating out its coefficient when updating the indicator avoids conditioning the inclusion decision on a potentially strongly shrunken current coefficient. The immediate coefficient draw then aligns its value with the newly sampled indicator. Updating the residual after each pair propagates these changes to subsequent predictors. Moreover, the coordinate-pair sweep uses the latent variables and scale refreshed in Blocks 3--4. Thus, repeated coefficient updates combine exploration within the current active set with exploration of alternative active sets, allowing predictors to enter
the model even when the active set is initially empty. Although a coefficient may therefore be updated more
than once, each step is a valid conditional update for
the thinned joint posterior in \eqref{eq:skinny-joint-target}. The sampler also permits separate intercept and active-slope updates, and enables  additional collapsed intercept transitions, where the latter is given in Remark~\ref{Remark:collapsed_int}.

The overall cost per
sweep is
$
O(np+ns^2+s^3).$
Since $s\leq n$, this reduces to
$O(n(p+s^2))$, which is of the same order as the
$O(n(p\vee s^2))$ complexity reported
by \citet{narisetty2019}.
Thus, learning the additional scale and variance
hyperparameters does not change the leading
computational order.
Without the Skinny construction, a direct
update of the full coefficient vector requires forming
the $p\times p$ precision matrix, yielding a per-sweep cost of $O(np^2+p^3)$, whereas exact Woodbury sampling of
all coefficients costs $O(n^2p+n^3)$.  Although the
Woodbury-based implementation scales linearly with
$p$, its quadratic dependence on $n$ can still make
computation costly for large sample sizes.

We remark that throughout the numerical studies, we set $a_q=b_q=1$, $\gamma_1=3$, $b_1=32$, $a_r=2$, and $b_r=10^{-4}$. The choice $a_q=b_q=1$ yields a uniform prior on $q_n$.

\begin{algorithm}[H]
	\caption{The proposed partially collapsed  Gibbs sampler for the
		thinned joint posterior.}
	\label{alg:thinned-sampler}
	\KwInput{Data $(\bm y,\bm X)$, quantile level $\tau$, valid initial
		values $\bm\Theta^{(0)}$, burn-in length $B$, and number of retained
		draws $M$, $B = M = 10,000$.}

	\KwResult{Retained draws
		$\{\bm\Theta^{(m)}\}_{m=B+1}^{B+M}$.}

	Initialize the current state at $\bm\Theta^{(0)}$.
	Use the latest available values in every update\;

	\For{$m\gets 1$ \KwTo $B+M$}{

		\textbf{Block 1.} Update the variance parameters $\tone$ and $\tzero$.\;
		Form $\mathcal A$ and $\mathcal I$ from the current indicators;\;
		Sample $\tone$ using \eqref{eq:skinny-slab-update};\;
		Sample $r$ using \eqref{eq:skinny-ratio-update}
		with the newly sampled $\tone$, and set $\tzero=r\tone$.\;

		\BlankLine
		\textbf{Block 2.} Update the intercept and regression coefficients, $\alpha, \bm\beta_{\mathcal A}, \bm\beta_{\mathcal I}$.\;
		Compute $\bm W$ from the current $\theta$ and $\ut$;\;
		Sample $(\alpha,\bm\beta_{\mathcal A})$ jointly using
		\eqref{eq:skinny-joint-active-intercept};\;
		Sample $\bm\beta_{\mathcal I}$ using
		\eqref{eq:skinny-inactive-update}.\;

		\BlankLine
		\textbf{Block 3.} Update the intercept and latent variables $\alpha,\ut $.\;
		Sample $\alpha$ by a slice transition targeting
		\eqref{eq:skinny-collapsed-intercept};\;
		Sample $\ut$ using \eqref{eq:skinny-u-update}
		with the updated intercept and regression coefficients.\;

		\BlankLine
		\textbf{Block 4.} Update the scale parameter $\theta$.\;
		Sample $\theta$ using \eqref{eq:skinny-theta-update},
		retaining the same inactive-coefficient contribution\;
		Recompute $\bm W$ using the updated $\theta$ and $\ut$\;

		\BlankLine
		\textbf{Block 5.} Jointly update coefficients and indicators $(Z_j,\beta_j)$.\;
		\For{$j\gets 1$ \KwTo $p$}{
			Sample $Z_j$ using \eqref{eq:skinny-indicator-update}, with $\beta_j$ integrated out;\;
			Immediately sample $\beta_j$ using
			\eqref{eq:joint-beta-z-coefficient};\;
			Update the active set and active residual before
			proceeding to predictor $j+1$.\;
		}
		\BlankLine
		\textbf{Block 6.} Update the inclusion probability $q_n$.\;
		Sample $q_n$ using \eqref{eq:skinny-q-update}
		with the latest indicators.\;
		\If{$m>B$}{
			Save the current state as $\bm\Theta^{(m)}$.\;
		}
	}
\end{algorithm}

\subsection{Posterior estimation and variable selection}
\label{sec:estimation}

Let
$\{\alpha^{(m)},\bm\beta^{(m)},\bm Z^{(m)},q_n^{(m)}\}_{m=1}^M$
denote the retained posterior draws. We use the posterior means as their point estimates, i.e.,
\begin{equation}
	\widehat\alpha=\frac1M\sum_{m=1}^M\alpha^{(m)},~
	\widehat\beta_{j}=\frac1M\sum_{m=1}^M\beta_j^{(m)}, j = 1, \ldots, p.
	\label{eq:estimation}
\end{equation}
In addition to the point estimates, we quantify posterior uncertainty using an approximate
$100(1-\gamma)\%$ credible interval, i.e.,
for $\eta\in\{\alpha,\beta_1,\ldots,\beta_p\}$,
\begin{equation}
	\operatorname{CI}_{1-\gamma}(\eta)=
	\left[\operatorname{Quantile}_{\gamma/2}\{\eta^{(m)}\}_{m=1}^M,
	\operatorname{Quantile}_{1-\gamma/2}\{\eta^{(m)}\}_{m=1}^M\right],
	\label{eq:posterior-credible-interval}
\end{equation}
where $\operatorname{Quantile}_a$ denotes the empirical
quantile at probability level $a$.
We use $\gamma=0.05$ to obtain 95\% credible intervals.
These intervals quantify
uncertainty under $\pi_{\mathrm{Th}}$, subject to Monte Carlo error.
They are neither simultaneous intervals nor exact-posterior intervals
under the original full likelihood. For variable selection, we first estimate the posterior inclusion probability (PIP) for each predictor by
\begin{align}
	\widehat{\operatorname{PIP}}_j=\frac1M\sum_{m=1}^M Z_j^{(m)},~ j = 1, \ldots, p.
\end{align}
Then  the selected indicators and active set are given by
\begin{equation}
	\widehat Z_j=\ind\{\widehat{\operatorname{PIP}}_j\geq c\},~
	\widehat{\mathcal A}=\{j:\widehat{\operatorname{PIP}}_j\geq c, j = 1, \ldots,p\},
	\label{eq:adaptive-selection-rule}
\end{equation}
where the threshold $c=0.5$. Thus, a predictor is selected
when its posterior inclusion probability is at least $c$. The selection rule  is used consistently throughout the
simulations.
\begin{rmk}
	Instead of the fixed threshold $c = 0.5$, one can also let $c$ be the posterior mean of $q_n$, i.e., $\widehat q_n
	= \frac1M\sum_{m=1}^M q_n^{(m)}$, which provides a common,
	data-adaptive reference level for assessing individual
	inclusion probabilities. Thus, a predictor is selected
	when its posterior inclusion probability is at least the
	estimated overall inclusion propensity.   In the real data analysis,  we set $c$ to the posterior mean of $q_n$.
\end{rmk}

\section{Model Selection Consistency}
\label{sec:theory}

We consider the high-dimensional quantile regression model
\eqref{eq:model} with a fixed design matrix $\bm X$.  In the asymptotic analysis, write $p=p_n$.
Let $\alpha^*$ and $\bm\beta^*$ denote the true intercept and
regression coefficient vector, respectively.
Let $Z_j^*=\mathbf{1}\{\beta_j^*\ne0\}$ denote true inclusion.
	The true active set is $\mathcal A^*=\{j:Z_j^*=1\}$, with size
	$s_n^*=|\mathcal A^*|$. For any candidate active set $\mathcal A$, define the design matrix
including the intercept and the corresponding regression parameter
vector as $
\boldsymbol{H}_{\mathcal{A}}=(\boldsymbol{1}_n,\boldsymbol{X}_{\mathcal{A}}),~
\boldsymbol{\vartheta}_{\mathcal{A}}=(\alpha,\boldsymbol{\beta}_{\mathcal{A}}^\top)^\top.$ To establish model selection consistency
for the proposed hierarchical Bayesian model, we make the
following assumptions. We remark that the dependence of the
true parameters and active set on $n$ is suppressed.
\begin{assumption}[Model dimensionality and sparsity]
	\label{ass:model-dim}
	There exists a constant $0<\xi<1$ such that
	\begin{equation}\label{eq:consistency:T-3}
		\log p\asymp n^\xi,~
		s_n^*\le k_n,~ k_n\ge 1,~
		k_n^2\log p=o(n),
	\end{equation}
	where $k_n$ is a deterministic upper bound on the true model size.
\end{assumption}

\begin{assumption}[Design matrix]
	\label{ass:sparse-design}
	There exist constants
	$C,\underline{\lambda},\overline{\lambda}>0$, such that the following conditions hold
	for all sufficiently large $n$:

	\begin{enumerate}
		\item[(i)] The entries of the design matrix $\bm X$  are uniformly bounded, i.e.,
		\begin{align}
			\max_{1\le i\le n,\;1\le j\le p}|x_{ij}|\le C.
		\end{align}
		\item[(ii)] For every subset
		$\mathcal A\subseteq\{1,\ldots,p\}$ with $|\mathcal A|\le 2k_n$,
		the eigenvalues of the normalized Gram matrix
		$n^{-1}\boldsymbol H_{\mathcal A}^{\top}\boldsymbol H_{\mathcal A}$
		satisfy that
		\begin{equation}\label{eq:consistency:T-4}
			\underline{\lambda}
			\le
			\lambda_{\min}\left(
			\frac1n\boldsymbol H_{\mathcal A}^{\top}\boldsymbol H_{\mathcal A}
			\right)
			\le
			\lambda_{\max}\left(
			\frac1n\boldsymbol H_{\mathcal A}^{\top}\boldsymbol H_{\mathcal A}
			\right)
			\le
			\overline{\lambda}.
		\end{equation}
		\item[(iii)] For every such subset $\mathcal A$ and every unit vector  $\boldsymbol u\in\mathbb R^{|\mathcal A|+1}$, the sample average of the fourth
		powers satisfies
		\begin{equation}\label{eq:consistency:T-5}
			\frac1n\sum_{i=1}^n
			|\boldsymbol z_{i,\mathcal A}^{\top}\boldsymbol u|^4
			\le C,
		\end{equation}
		where $\boldsymbol z_{i,\mathcal A}^{\top}$ is the $i$th row of
		$\boldsymbol H_{\mathcal A}$, and the same constant $C$ applies
		to all such subsets and vectors for all sufficiently large $n$.
	\end{enumerate}
\end{assumption}

\begin{assumption}[Error distribution and signal strength]
	\label{ass:errors-signals}
	The errors are independent and identically distributed as
	$\operatorname{ALD}_\tau(0,\theta^*)$, where $\theta^*>0$
	is fixed. The true intercept and
	coefficients remain bounded. There exist constants $0<b^* \leq B^*< \infty$,
	such that
	\begin{equation}\label{eq:consistency:T-6}
		|\alpha^*|\leq B^*,~
		b^* \leq \min_{j\in\mathcal{A}^*}|\beta_j^*| \leq \max_{j\in\mathcal{A}^*}|\beta_j^*|\leq B^*.
	\end{equation}
\end{assumption}

\begin{assumption}[Prior hyperparameters]
	\label{ass:prior-hyperparameters}
	For the hierarchical priors specified in Section~\ref{sec:prior-design}, set $a_q=1$.
	The hyperparameters
	$\sigma_{\mathrm{int},0}^2$, $a_\theta$, $b_\theta$, and $b_1$
	are fixed positive constants, while $\gamma_1>1$ and $a_r>1/2$
	are also fixed. Let $b_q=b_{q,n}$ and $b_r=b_{r,n}$ be deterministic positive
	sequences. For all sufficiently large $n$, they satisfy that
	\begin{equation}\label{eq:consistency:T-8}
		p_n^{3k_n}\le b_{q,n}\le p_n^{5k_n}, ~
		n^2p_nk_n b_{r,n}=O(1).
	\end{equation}
\end{assumption}
Assumption~\ref{ass:model-dim} allows the number of predictors $p$ to grow
exponentially in $n^\xi$, where $0<\xi<1$. Thus, $p$ can
grow faster than any fixed power of $n$, allowing a setting
with $p_n\gg n$. Under this growth rate, the sparsity condition
$k_n^2\log p_n=o(n)$ is equivalent to $k_n=o(n^{(1-\xi)/2})$. It therefore limits the growth of the true model size as the dimension increases. The bound $k_n$ applies only to the true model size. All $2^{p}$
candidate models remain in the model space. Assumption~\ref{ass:sparse-design} controls the design within small submodels. The eigenvalue bounds prevent exact or near collinearity and keep their scales bounded, while the
fourth-moment bound prevents the variation of linear combinations
from being concentrated in a few observations. The conditions
cover subsets of at most $2k_n$ predictors so that they apply
to the union of the true model and any candidate model containing
at most $k_n$ predictors. These bounds are used to establish
a uniform lower bound on the increase in quantile loss around
the true regression parameter. Assumption~\ref{ass:errors-signals} requires correctly specified ALD errors for the theoretical analysis. The upper bounds on the true parameters help ensure sufficient prior mass near
their true values. The positive lower bound on the nonzero
coefficients prevents true signals from vanishing as $n$
increases and allows models that omit true predictors to be
separated from the true model through the quantile loss.
Simulations with non-ALD errors assess finite-sample performance
under likelihood misspecification, beyond the scope of
the current theory. Assumption~\ref{ass:prior-hyperparameters} controls the prior moments and the strength of shrinkage as the dimension grows. The condition $\gamma_1>1$ gives a finite prior mean for the slab variance, while $a_r>1/2$ gives a finite prior half moment for $r$.
The lower bound on $b_{q,n}$ limits the total prior mass
assigned to unnecessarily large models. Its upper bound
prevents the prior probability of the true model from
decreasing too quickly. The restriction on $b_{r,n}$ controls
the cumulative contribution of the inactive coefficients
to the thinning correction. These restrictions provide
a set of sufficient conditions for the consistency results.

We first  establish a marginal representation
of the thinned target by integrating out $\widetilde{\bm u}$
and provide explicit bounds on the resulting thinning correction.
\begin{prop}
	\label{prop:thinning-correction}
	Let $h=\|\bm\beta_{\mathcal I}\|_2$ and define
	$
	\rho_{\tau,h}(u)
	=\frac{1}{2}\sqrt{u^2+h^2}
	+\left(\tau-\frac{1}{2}\right)u.$ Then
	$\rho_{\tau,0}=\rho_\tau$ and $0\le\rho_{\tau,h}(u)-\rho_\tau(u)\le h/2$ for every
	$u\in\mathbb R$.
	Recall that $e_{i,\mathcal A}
	=y_i-\alpha-\bm x_{i,\mathcal A}^{\top}
	\bm\beta_{\mathcal A}$.
	Integrating out $\widetilde{\bm u}$ in
	\eqref{eq:skinny-joint-target} yields
	\begin{align}
		\pi_{\mathrm{Th}}(\alpha,\bm\beta,\theta,\bm Z,
		\tau_{1,n}^2,r,q_n\mid\bm y,\bm X)
	\propto
		p_0 L_{\mathcal A}
		\exp\{-\Delta_{\mathcal A}\},
		\label{eq:thinned-decomposition}
	\end{align}
	where
	$L_{\mathcal A}
	=\prod_{i=1}^n f_\tau(e_{i,\mathcal A}\mid\theta)$
	is the active-model likelihood and
	\begin{align}
		\Delta_{\mathcal A}
		=
		\frac{1}{\theta}\sum_{i=1}^n
		\left\{
		\rho_{\tau,h}(e_{i,\mathcal A})
		-\rho_\tau(e_{i,\mathcal A})
		\right\}
		=
		\frac{1}{2\theta}\sum_{i=1}^n
		\left\{
		\sqrt{e_{i,\mathcal A}^2+h^2}
		-|e_{i,\mathcal A}|
		\right\}.
		\label{eq:thinning-discrepancy}
	\end{align}
	Moreover, for every $\theta>0$,
	\begin{equation}
		0\leq\Delta_{\mathcal A}
		\leq\frac{n}{2\theta}
		\|\bm\beta_{\mathcal I}\|_2.
		\label{eq:thinning-discrepancy-bound}
	\end{equation}
\end{prop}
\begin{proof}
	By the normal--exponential mixture representation
	of the asymmetric Laplace distribution and the identity
	$
	\int_0^\infty u^{-1/2}
	\exp\{-a/u-bu\}\dd u
	=\sqrt{\frac{\pi}{b}}\exp\{-2\sqrt{ab}\},$
	for $a\geq0$ and $b>0$, integrating out
	$\widetilde{\bm u}$ in
	\eqref{eq:skinny-joint-target} gives
	\begin{align*}
		\int L_{\mathrm{aug},\mathcal A}
		\exp\left\{
		-\frac12\operatorname{tr}(\bm W)
		\|\bm\beta_{\mathcal I}\|_2^2
		\right\}
		\dd\widetilde{\bm u}
		&=
		\left\{\frac{\tau(1-\tau)}{\theta}\right\}^n
		\exp\left\{
		-\frac{1}{2\theta}\sum_{i=1}^n
		\left[
		\sqrt{e_{i,\mathcal A}^2+h^2}
		+(2\tau-1)e_{i,\mathcal A}
		\right]\right\}\\
		&=
		L_{\mathcal A}\exp\{-\Delta_{\mathcal A}\}.
	\end{align*}
	Since
	$
	|u|\leq\sqrt{u^2+h^2}\leq|u|+h$
	for every $u\in\mathbb R$ and $h\geq0$, we have
	$
	0\leq\rho_{\tau,h}(u)-\rho_\tau(u)
	\leq\frac h2.$
	Summing over $i=1,\ldots,n$ establishes
	\eqref{eq:thinning-discrepancy-bound}.
\end{proof}
Proposition~\ref{prop:thinning-correction} provides
a statistical interpretation of the proposed thinning
approach. Thinning implicitly induces a smooth
approximation to the quantile check loss, with the degree
of smoothing determined by the aggregate magnitude of
the inactive coefficients. In particular,
$\rho_{\tau,0}=\rho_\tau$, and the approximation error
is uniformly bounded by
$\|\bm\beta_{\mathcal I}\|_2/2$.
Thus, the shrinkage imposed by the spike component
also controls the discrepancy between the thinned
target and its active-model counterpart.
This property is instrumental in the proof of Theorem~\ref{thm:hierarchical-selection} below.

We now establish model selection consistency under the hierarchical prior.
Let $\Pi_n$ denote the
posterior under the thinned joint target in
\eqref{eq:skinny-joint-target}, and let $\bm Z^*\in\{0,1\}^p$ denote
the true selection vector. Throughout, convergence in probability is with respect to the true sampling distribution $P$ of $\bm y$ given $\bm X$.

\begin{theorem}[Hierarchical model selection consistency]
	\label{thm:hierarchical-selection}
	Under Assumptions~\ref{ass:model-dim}--\ref{ass:prior-hyperparameters}, the marginal model
	posterior under the thinned joint target satisfies
	\begin{equation}\label{eq:marginal-selection-consistency}
		\Pi_n(\bm Z=\bm Z^*\mid\bm y,\bm X)
		=1-O_P\bigl(p^{-k_n/2}\bigr)
		\xrightarrow{P}1 ~ \text{as} ~ n\to\infty.
	\end{equation}
\end{theorem}
The proof is provided in Appendix~\ref{app:proofs}. We establish model selection consistency
by directly bounding the integrated posterior odds of all incorrect
models against the true model. The proof bounds the total posterior odds of incorrect models under the
active-model reference likelihood. It then transfers this bound to the
thinned posterior by controlling the thinning correction for the true
model.

\section{Simulations}
\label{sec:simulations}

We conduct simulation studies to assess the estimation, prediction,
and variable selection performance of PC-LeanQR. The frequentist
competitors include convolution-smoothed quantile regression with
LASSO, MCP, and SCAD penalties \citep{tan2022}, penalized quantile
regression with the same three penalties \citep{sherwood2025},
and LASSO quantile regression fitted using the feature-splitting
proximal point algorithm \citep{wu2026}. These methods are
implemented using the \texttt{R} packages \texttt{conquer}
\citep{conquer2023}, \texttt{rqPen}, and \texttt{fsQRPPA},
respectively. The Bayesian competitors include spike-and-slab quantile LASSO
(ssQLASSO) \citep{liu2024} and robust Bayesian quantile regression
with horseshoe (RBHS) and horseshoe+ (RBHS+) priors
\citep{fan2026}. We use \texttt{emBayes} \citep{emBayes2024}
for ssQLASSO and \texttt{pqrBayes} \citep{pqrBayes2026}
for RBHS and RBHS+. For PC-LeanQR, RBHS, and RBHS+,
coefficient estimates are posterior means. For the methods implemented in \texttt{conquer},
\texttt{rqPen}, and \texttt{fsQRPPA}, regularization parameters
are selected by five-fold cross-validation. For ssQLASSO, the spike and slab scales are selected by five-fold
cross-validation. The model is then fitted using the EM algorithm
with the selected scales, a convergence tolerance of $0.01$, and a maximum of 100 iterations.

\subsection{Simulation design and evaluation metrics}\label{sec:SimDesign}
We generate observations from \eqref{eq:model} with predictors
$\bm x_i\sim \Normal_p(\boldsymbol 0,\boldsymbol\Sigma)$,
where $\Sigma_{jk}=0.5^{|j-k|}$ for $j,k = 1, \ldots,p$. The true intercept is
$\alpha^*=2$, and the coefficient vector $\bm\beta^*$ has
ten nonzero entries,
$
(\beta^*_{1},\beta^*_{3},\ldots,\beta^*_{19})
=
(1.8,1.6,1.4,1.2,1.0,-1.0,-1.2,-1.4,-1.6,-1.8).$
All remaining coefficients are zero. We consider
$p\in\{1000,2000,5000\}$ and
$\tau\in\{0.25,0.50,0.75\}$. In each replication, we generate
200 observations, using the first 100 for training and the
remaining 100 for testing. Before fitting, the predictor columns
are randomly permuted.
We consider four error distributions:
(i) the standard normal distribution (N);
(ii) the skew-Laplace distribution with location zero, unit scale,
and skewness parameter one (AL) \citep{alhamzawi2012};
(iii) Student's $t$ distribution with two degrees of freedom (T)
\citep{liu2024}; and
(iv) the mixture of normals
$0.85 \Normal(0,1)+0.15 \Normal(0,25)$ (MN)
\citep{tan2022,liu2024}. For all four error distributions, the generated errors are centered by subtracting their respective $\tau$th quantiles.

We evaluate the methods in three aspects: parameter estimation,
prediction, and variable selection.
Parameter estimation is assessed using the $\ell_1$ estimation
error (L1E) and squared $\ell_2$ estimation error (L2E),
\begin{align}
	\mathrm{L1E}
	=
	|\widehat\alpha-\alpha^*|
	+
	\|\widehat{\bm\beta}-\bm\beta^*\|_1,~
	\mathrm{L2E}
	=
	(\widehat\alpha-\alpha^*)^2
	+
	\|\widehat{\bm\beta}-\bm\beta^*\|_2^2.
\end{align}
Both measures include the intercept and all slope coefficients.
Prediction is evaluated on an independent test set of size
$n$. We report the quantile prediction error
(QPE), together with the mean squared error (MSE) and mean
absolute error (MAE) attributable to slope estimation:
\begin{align}
	\mathrm{QPE}
	&=
	\frac{1}{n}
	\sum_{i=1}^{n}
	\rho_\tau\!\left(
	y_{\mathrm{test},i}-\widehat\alpha-\bm x_{\mathrm{test},i}^\top\widehat{\bm\beta}
	\right), \label{eq:QPE}\\
	\mathrm{MSE}
	&=
	\frac{1}{n}
	\left\|
	\bm X_{\mathrm{test}}
	(\widehat{\bm\beta}-\bm\beta^*)
	\right\|_2^2,~
	\mathrm{MAE}
	=
	\frac{1}{n}
	\left\|
	\bm X_{\mathrm{test}}
	(\widehat{\bm\beta}-\bm\beta^*)
	\right\|_1,
\end{align}
where $(y_{\mathrm{test},i},\bm x_{\mathrm{test},i})$ denotes the $i$-th test observation, and
$\bm X_{\mathrm{test}}$ is the test design matrix.
Smaller values of these prediction and estimation measures
indicate better performance.
Variable selection is assessed using accuracy and the Matthews
correlation coefficient (MCC). Let TP, FP, TN, and FN denote
the numbers of true positives, false positives, true negatives,
and false negatives, respectively. We calculate
\begin{align}
	 \mathrm{Accuracy}
	=
	\frac{\mathrm{TP}+\mathrm{TN}}{p}, ~
	\mathrm{MCC}
	=
	\frac{
		\mathrm{TP} \cdot\mathrm{TN}-\mathrm{FP}\cdot\mathrm{FN}
	}{
		\sqrt{
			(\mathrm{TP}+\mathrm{FP})
			(\mathrm{TP}+\mathrm{FN})
			(\mathrm{TN}+\mathrm{FP})
			(\mathrm{TN}+\mathrm{FN})
		}
	}.
\end{align}
Larger values indicate better variable selection performance.
The intercept is excluded from support recovery. Accuracy measures the proportion of predictors correctly classified
as active or inactive. In sparse settings, it can remain high
even when many true predictors are missed, because most predictors
are inactive. MCC measures the association between the true and
estimated selection indicators and can distinguish methods
with similar accuracy but different signal recovery
\citep{Chicco2020}. We therefore report both measures, with
particular attention to MCC when evaluating sparse support recovery.
Each simulation setting is repeated 100 times. Performance measures
are calculated for each replication and averaged over the
100 replications. We remark that MCC summaries include only replications with a nonzero
denominator.
\subsection{Comparative results}\label{sec:sim-Comparative-results}
For brevity, we report the results for $p=2000$ in the main text,
focusing on six methods: LASSO (conquer), Q-LASSO (rqPen),
LASSO (fsQRPPA), ssQLASSO (emBayes), RBHS, and PC-LeanQR.
Results for $p=1000$ and $5000$, together with those for five
additional methods, namely MCP (conquer), SCAD (conquer),
Q-MCP (rqPen), Q-SCAD (rqPen), and RBHS+, are provided in Appendix~\ref{app:addsimulation}.

\begin{table}[!htbp]
	\centering
	\caption{{\small Comparison of parameter estimation errors
		and prediction errors
		under four error distributions with $n=100$, $p=2000$,
		and $\tau\in\{0.25,0.50,0.75\}$.}}
	\label{tab:sim-p2000}
	\fontsize{7}{8}\selectfont
	\setlength{\tabcolsep}{1.5pt}
	\renewcommand{\arraystretch}{0.90}
	\setlength{\aboverulesep}{1pt}
	\setlength{\belowrulesep}{1pt}
\begin{tabular}{@{}cclrrrrr@{}}
		\toprule
		$\tau$ & Error & Method & \multicolumn{1}{c}{QPE} & \multicolumn{1}{c}{MSE} & \multicolumn{1}{c}{MAE} & \multicolumn{1}{c}{L1E} & \multicolumn{1}{c}{L2E} \\
		\midrule
		\multirow[c]{26}{*}{0.25} & \multirow[c]{6}{*}{N} & LASSO (conquer) & \mbox{0.6090{\fontsize{6}{7}\selectfont(0.1237)}} & \mbox{2.1855{\fontsize{6}{7}\selectfont(1.2971)}} & \mbox{1.1403{\fontsize{6}{7}\selectfont(0.3081)}} & \mbox{6.8178{\fontsize{6}{7}\selectfont(1.6739)}} & \mbox{2.2465{\fontsize{6}{7}\selectfont(1.3006)}} \\
		& & Q-LASSO (rqPen) & \mbox{0.6795{\fontsize{6}{7}\selectfont(0.1162)}} & \mbox{1.8194{\fontsize{6}{7}\selectfont(0.8019)}} & \mbox{1.0518{\fontsize{6}{7}\selectfont(0.2265)}} & \mbox{9.5648{\fontsize{6}{7}\selectfont(1.4993)}} & \mbox{2.3738{\fontsize{6}{7}\selectfont(0.9074)}} \\
		& & LASSO (fsQRPPA) & \mbox{0.7507{\fontsize{6}{7}\selectfont(0.1527)}} & \mbox{3.9114{\fontsize{6}{7}\selectfont(1.9507)}} & \mbox{1.5345{\fontsize{6}{7}\selectfont(0.3815)}} & \mbox{9.0709{\fontsize{6}{7}\selectfont(2.0733)}} & \mbox{3.9567{\fontsize{6}{7}\selectfont(1.8367)}} \\
		& & ssQLASSO (emBayes) & \mbox{0.5071{\fontsize{6}{7}\selectfont(0.1171)}} & \mbox{1.0504{\fontsize{6}{7}\selectfont(0.7423)}} & \mbox{0.7715{\fontsize{6}{7}\selectfont(0.2666)}} & \mbox{4.0159{\fontsize{6}{7}\selectfont(2.1571)}} & \mbox{1.2896{\fontsize{6}{7}\selectfont(0.9706)}} \\
		& & RBHS & \mbox{0.3770{\fontsize{6}{7}\selectfont(0.0435)}} & \mbox{0.2284{\fontsize{6}{7}\selectfont(0.1219)}} & \mbox{0.3725{\fontsize{6}{7}\selectfont(0.0907)}} & \mbox{5.6127{\fontsize{6}{7}\selectfont(0.7253)}} & \mbox{0.3198{\fontsize{6}{7}\selectfont(0.1790)}} \\
		& & PC-LeanQR & \mbox{\textbf{0.3491}{\fontsize{6}{7}\selectfont(0.0323)}} & \mbox{\textbf{0.1753}{\fontsize{6}{7}\selectfont(0.1003)}} & \mbox{\textbf{0.3246}{\fontsize{6}{7}\selectfont(0.0859)}} & \mbox{\textbf{1.7741}{\fontsize{6}{7}\selectfont(0.3278)}} & \mbox{\textbf{0.2044}{\fontsize{6}{7}\selectfont(0.1071)}} \\
\bottomrule
	\end{tabular}
	\par
	\fontsize{7.5}{9.5}\selectfont
	\par
\end{table}
\begin{figure}[!htb]
	\centering
	\includegraphics[width=0.9\textwidth]{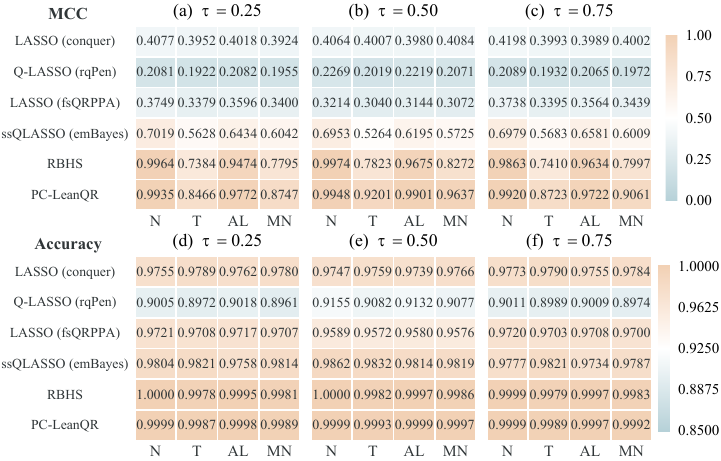}
	\caption{\small{Variable selection performance measured by the Matthews
		correlation coefficient (MCC: top three panels) and accuracy
		(bottom three panels)
		at $\tau\in\{0.25,0.50,0.75\}$ with $n=100$, ${p=2000}$.
		Cell values report averages across 100 simulation replications.
		Higher values indicate better performance.
		Color scales are shared across quantile levels within each metric,
		with warmer colors indicating higher values. }}
	\label{fig:sim-selection-p2000}
\end{figure}

Table~\ref{tab:sim-p2000} summarizes the estimation and prediction
performance of the six methods.
Entries are means over 100 replications, with standard deviations
in parentheses. PC-LeanQR consistently outperforms its competitors,
achieving the lowest mean QPE, MSE, MAE, L1E, and L2E across
all settings. RBHS ranks second in QPE, MSE, MAE, and L2E
throughout, whereas ssQLASSO ranks second in L1E in 10 of
the 12 settings. At each quantile level, estimation and prediction errors are
generally smallest under N, followed by AL, and larger under
MN and T. For example, at $\tau=0.50$, the mean MSEs of
PC-LeanQR are 0.1528, 0.3359, 0.8107, and 1.5898 under N, AL,
MN, and T, respectively. The other four metrics exhibit the
same ordering. The larger standard deviations under MN and T
further indicate greater variability across replications.

Figure~\ref{fig:sim-selection-p2000} compares the variable selection
performance of the six methods in terms of MCC and accuracy.
PC-LeanQR achieves the highest MCC in 10 of the 12 settings,
with RBHS performing slightly better in the remaining two settings
under N errors at $\tau=0.25$ and $0.50$. Both methods consistently
outperform the other competitors in MCC and accuracy, with
ssQLASSO ranking third in MCC across all settings. At each quantile level, PC-LeanQR, RBHS, ssQLASSO (emBayes),
and LASSO (fsQRPPA) achieve higher MCC values under N and AL
than under MN and T. This pattern is less consistent for
LASSO (conquer). Differences across error distributions and
quantile levels are less pronounced in accuracy than in MCC.
For example, at $\tau=0.25$, the accuracy of PC-LeanQR remains
at or above 0.9987, while its MCC decreases from 0.9935 to
0.8466. In high-dimensional sparse settings, the large proportion
of inactive predictors can mask errors in active set recovery,
making MCC more informative for assessing variable selection
performance.

Overall, PC-LeanQR achieves the best estimation and prediction
performance, with PC-LeanQR and RBHS leading in variable
selection. Performance is generally more stable under N and AL
than under T and MN, where extreme observations can increase
both errors and variability across replications. Although
PC-LeanQR's performance also declines under T and MN as the
dimension increases (see Appendix~\ref{app:addsimulation}), it retains the
strongest overall performance across the settings considered.
\subsection{MCMC performance and credible interval assessment}\label{sec:sim-BayesMCMC}
\begin{figure}[!htb]
	\centering
	\includegraphics[width=\textwidth]{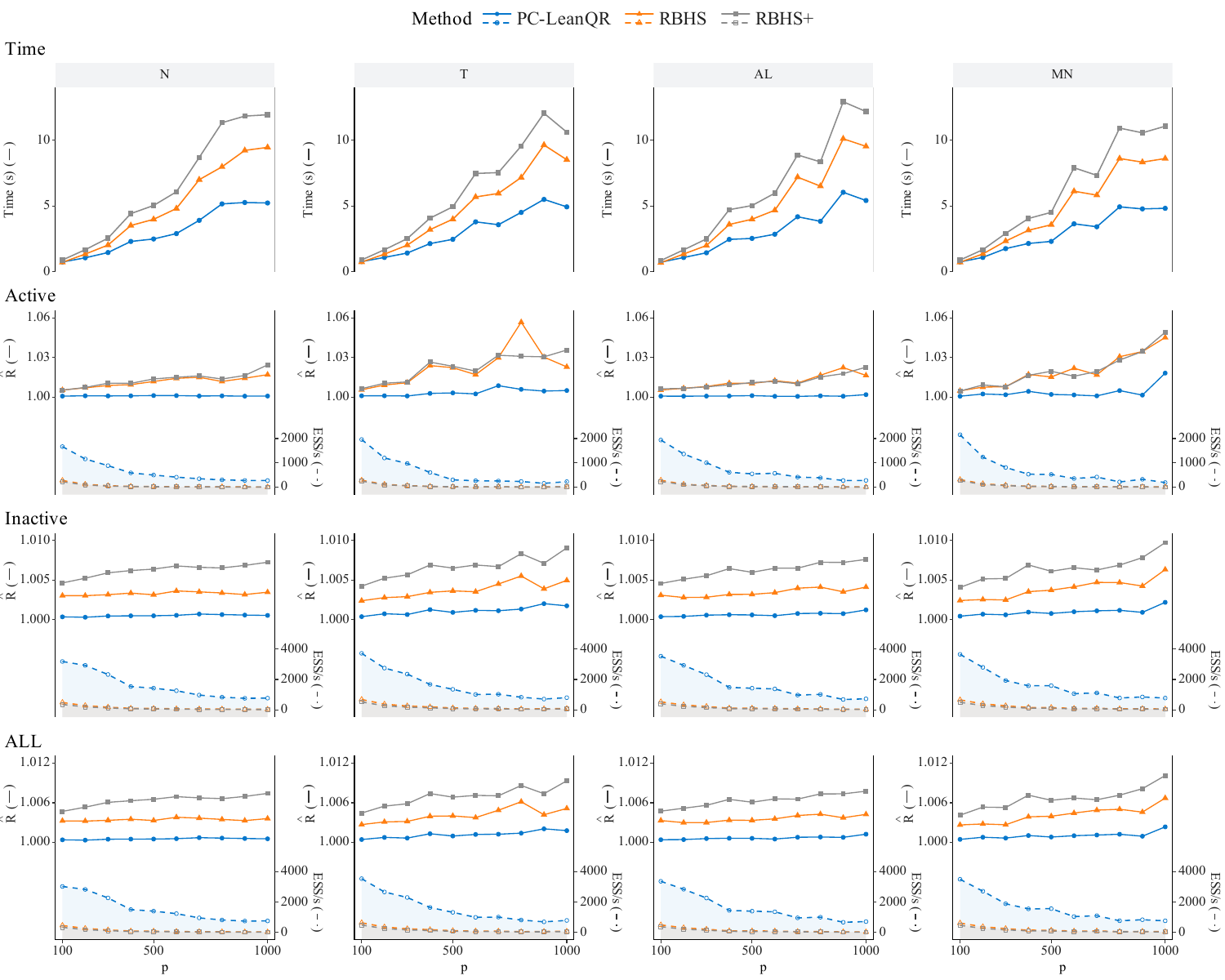}
	\caption{\small{Computational performance measured by running time, $\widehat{R}$, and effective sample size per second (ESS/s) for PC-LeanQR, RBHS, and RBHS+
		as $p$ increases.  The first row reports computation time per
		chain in seconds. The remaining rows report $\widehat{R}$
		(solid lines, left axes) and ESS/s
		(dashed lines, right axes) for  active ($\bm \beta_\A$), inactive ($\bm \beta_\I$), and all regression 	coefficients ($\bm \beta$), respectively. }}
	\label{fig:Time_Rhat_ESS}
\end{figure}
\begin{figure}[!htb]
	\centering
	\includegraphics[width=\textwidth]{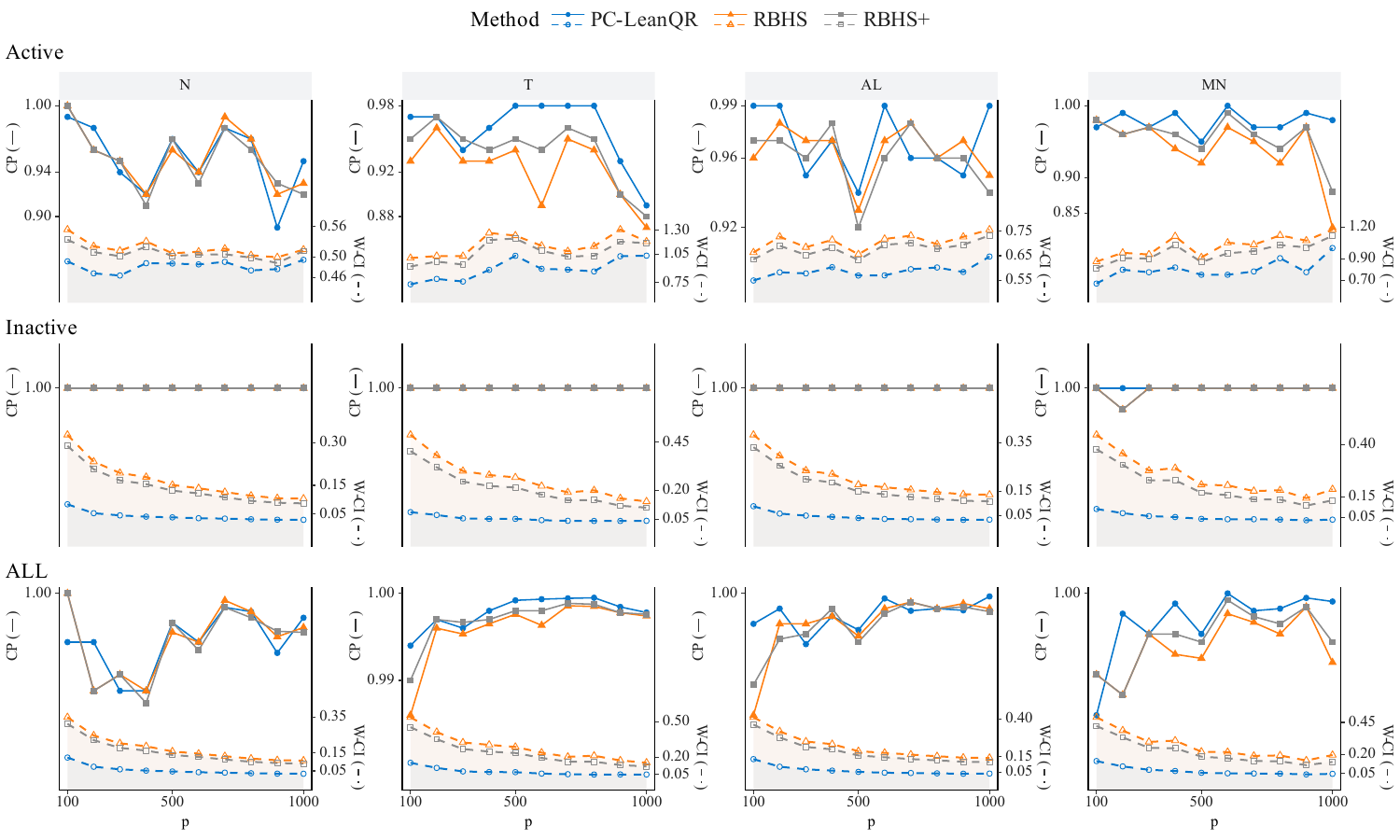}
	\caption{\small{Empirical coverage probabilities (CP; solid lines, left axes)
		and average  widths of credible intervals (W-CI; dashed lines, right axes)
		for PC-LeanQR, RBHS, and RBHS+ as $p$
		increases. Rows correspond to active ($\bm \beta_\A$), inactive ($\bm \beta_\I$), and all regression 	coefficients ($\bm \beta$), respectively.} }
	\label{fig:CP-WCI}
\end{figure}
We further compare PC-LeanQR, RBHS, and RBHS+ in terms of
computational efficiency, MCMC convergence, and credible interval
performance. ssQLASSO (emBayes) is excluded from this comparison
because its parameter estimates are obtained using an EM algorithm.
We set $n=100$, $\tau=0.50$, and
$p\in\{100,200,\ldots,1000\}$. The remaining data generation
settings are the same as those in Section~\ref{sec:SimDesign}.
Each setting is repeated 10 times. Within each replication, we run four chains for each method using
distinct random seeds. For each chain, we discard the first 5,000
iterations as burn-in and retain the next 5,000 draws.

Diagnostics are computed separately for each regression coefficient
using its posterior draws from all four chains. We assess convergence using the
rank-normalized $\widehat R$ diagnostic of \citet{vehtari2021},
implemented in \texttt{posterior::rhat}.  Sampling efficiency is measured by effective
sample size per second (ESS/s), with ESS computed using
\texttt{posterior::ess\_basic}.\footnote{Official documentation:
	\href{https://mc-stan.org/posterior/reference/ess_basic.html}{basic ESS}
	and
	\href{https://mc-stan.org/posterior/reference/rhat.html}{rank-normalized $\widehat R$}.}

Figure~\ref{fig:Time_Rhat_ESS} compares runtime (Time), convergence
diagnostics ($\hat R$), and sampling efficiency (ESS/s) across predictor dimensions.
Values of $\widehat R$ close to one indicate better agreement
between chains, while higher ESS/s indicates more effective
samples obtained per unit time. Runtime generally increases
and ESS/s decreases as $p$ grows. PC-LeanQR nevertheless
requires less computation time in most settings, consistently
achieves the highest ESS/s, and has mean $\widehat R$ values
closest to one. For active regression coefficients, the mean $\widehat R$
departs further from one than for inactive coefficients.
These departures are more pronounced under T and MN errors
as dimension increases, particularly for RBHS and RBHS+,
while PC-LeanQR generally maintains values closer to one.
The overall averages closely resemble those of the inactive
group because most coefficients are inactive, making separate
assessment of active coefficients important.

Figure~\ref{fig:CP-WCI} compares empirical coverage probabilities
(CP) and average credible interval widths (W-CI) over the same
range of predictor dimensions. PC-LeanQR consistently produces
the narrowest intervals, whereas RBHS gives the widest intervals
and RBHS+ lies between them. Coverage performance varies across
settings, with no method uniformly dominating the others.  Intervals are generally wider under T and MN, reflecting greater uncertainty, but
greater width does not always ensure higher coverage.  For inactive coefficients, CP remains close to one for all three methods.

\section{Real Data Analysis}
\label{sec:realdata}
\begin{table}[!htbp]
	\centering
	\caption{\small{Predictive performance for the rat eye TRIM32
		data, measured by quantile prediction error (QPE) and calibration
		error (CE). Entries report means across 100 random data splits,
		with standard deviations in parentheses. Boldface indicates the
		lowest mean for each metric at each quantile level.}}
	\label{tab:rat-performance}
	\footnotesize
	\setlength{\tabcolsep}{2.5pt}
	\renewcommand{\arraystretch}{1.10}
	\begin{tabular}{@{}l*{10}{r}@{}}
		\toprule
		Method & \multicolumn{2}{c}{$\tau=0.10$} & \multicolumn{2}{c}{$\tau=0.25$} & \multicolumn{2}{c}{$\tau=0.50$} & \multicolumn{2}{c}{$\tau=0.75$} & \multicolumn{2}{c}{$\tau=0.90$} \\
		\cmidrule(lr){2-3}\cmidrule(lr){4-5}\cmidrule(lr){6-7}\cmidrule(lr){8-9}\cmidrule(lr){10-11}
		& $\mathrm{QPE}$ & $\mathrm{CE}$ & $\mathrm{QPE}$ & $\mathrm{CE}$ & $\mathrm{QPE}$ & $\mathrm{CE}$ & $\mathrm{QPE}$ & $\mathrm{CE}$ & $\mathrm{QPE}$ & $\mathrm{CE}$ \\
		\hline
		\addlinespace[3pt]
		LASSO (conquer) & \ratMeanSD{0.0368}{0.0069} & \ratMeanSD{0.0912}{0.0120} & \ratMeanSD{0.0450}{0.0102} & \ratMeanSD{0.1363}{0.0662} & \ratMeanSD{0.0454}{0.0075} & \ratMeanSD{0.0713}{0.0599} & \ratMeanSD{0.0428}{0.0105} & \ratMeanSD{0.1333}{0.0770} & \ratMeanSD{0.0332}{0.0073} & \ratMeanSD{0.0920}{0.0166} \\
		\addlinespace[3pt]
		SCAD (conquer) & \ratMeanSD{0.0387}{0.0057} & \ratMeanSD{0.0915}{0.0119} & \ratMeanSD{0.0512}{0.0085} & \ratMeanSD{0.1825}{0.0387} & \ratMeanSD{0.0461}{0.0074} & \ratMeanSD{0.0675}{0.0562} & \ratMeanSD{0.0507}{0.0122} & \ratMeanSD{0.1880}{0.0404} & \ratMeanSD{0.0365}{0.0095} & \ratMeanSD{0.0925}{0.0157} \\
		\addlinespace[3pt]
		MCP (conquer) & \ratMeanSD{0.0386}{0.0058} & \ratMeanSD{0.0910}{0.0121} & \ratMeanSD{0.0516}{0.0086} & \ratMeanSD{0.1802}{0.0396} & \ratMeanSD{0.0475}{0.0084} & \ratMeanSD{\textbf{0.0670}}{0.0553} & \ratMeanSD{0.0516}{0.0118} & \ratMeanSD{0.1815}{0.0424} & \ratMeanSD{0.0372}{0.0113} & \ratMeanSD{0.0922}{0.0177} \\
		\addlinespace[3pt]
		Q-LASSO (rqPen) & \ratMeanSD{0.0463}{0.0126} & \ratMeanSD{0.3352}{0.0893} & \ratMeanSD{0.0406}{0.0086} & \ratMeanSD{0.0905}{0.0614} & \ratMeanSD{0.0458}{0.0075} & \ratMeanSD{0.0740}{0.0554} & \ratMeanSD{0.0366}{0.0054} & \ratMeanSD{0.0793}{0.0643} & \ratMeanSD{0.0467}{0.0169} & \ratMeanSD{0.3245}{0.0895} \\
		\addlinespace[3pt]
		Q-SCAD (rqPen) & \ratMeanSD{0.1097}{0.4461} & \ratMeanSD{0.3327}{0.0930} & \ratMeanSD{0.0409}{0.0082} & \ratMeanSD{0.0883}{0.0613} & \ratMeanSD{0.0470}{0.0085} & \ratMeanSD{0.0740}{0.0599} & \ratMeanSD{0.0365}{0.0054} & \ratMeanSD{0.0740}{0.0628} & \ratMeanSD{0.1022}{0.4491} & \ratMeanSD{0.3383}{0.0892} \\
		\addlinespace[3pt]
		Q-MCP (rqPen) & \ratMeanSD{0.1005}{0.3220} & \ratMeanSD{0.3425}{0.0924} & \ratMeanSD{0.0411}{0.0086} & \ratMeanSD{0.0928}{0.0629} & \ratMeanSD{0.0475}{0.0101} & \ratMeanSD{0.0710}{0.0593} & \ratMeanSD{\textbf{0.0364}}{0.0051} & \ratMeanSD{0.0745}{0.0582} & \ratMeanSD{0.0680}{0.0692} & \ratMeanSD{0.3445}{0.0900} \\
		\addlinespace[3pt]
		LASSO (fsQRPPA) & \ratMeanSD{0.0308}{0.0111} & \ratMeanSD{0.1240}{0.1029} & \ratMeanSD{0.0448}{0.0114} & \ratMeanSD{0.1390}{0.1057} & \ratMeanSD{0.0488}{0.0089} & \ratMeanSD{0.1330}{0.0918} & \ratMeanSD{0.0407}{0.0079} & \ratMeanSD{0.1490}{0.0976} & \ratMeanSD{0.0236}{0.0055} & \ratMeanSD{0.1060}{0.0817} \\
		\addlinespace[3pt]
		ssQLASSO (emBayes) & \ratMeanSD{0.0291}{0.0090} & \ratMeanSD{0.1653}{0.0695} & \ratMeanSD{\textbf{0.0384}}{0.0081} & \ratMeanSD{0.1160}{0.0744} & \ratMeanSD{\textbf{0.0441}}{0.0075} & \ratMeanSD{0.0743}{0.0594} & \ratMeanSD{0.0365}{0.0068} & \ratMeanSD{0.1128}{0.0762} & \ratMeanSD{0.0253}{0.0076} & \ratMeanSD{0.1622}{0.0850} \\
		\addlinespace[3pt]
		RBHS & \ratMeanSD{0.0765}{0.2334} & \ratMeanSD{0.0697}{0.0762} & \ratMeanSD{0.0426}{0.0092} & \ratMeanSD{0.0775}{0.0594} & \ratMeanSD{0.0474}{0.0071} & \ratMeanSD{0.0718}{0.0625} & \ratMeanSD{0.0373}{0.0046} & \ratMeanSD{0.0632}{0.0576} & \ratMeanSD{0.1094}{0.3886} & \ratMeanSD{0.0698}{0.0919} \\
		\addlinespace[3pt]
		RBHS+ & \ratMeanSD{0.0323}{0.0429} & \ratMeanSD{0.0517}{0.0516} & \ratMeanSD{0.0426}{0.0089} & \ratMeanSD{\textbf{0.0758}}{0.0614} & \ratMeanSD{0.0476}{0.0072} & \ratMeanSD{0.0700}{0.0597} & \ratMeanSD{0.0374}{0.0047} & \ratMeanSD{0.0652}{0.0573} & \ratMeanSD{0.0230}{0.0183} & \ratMeanSD{0.0552}{0.0544} \\
		\addlinespace[3pt]
		PC-LeanQR & \ratMeanSD{\textbf{0.0282}}{0.0089} & \ratMeanSD{\textbf{0.0425}}{0.0315} & \ratMeanSD{0.0415}{0.0084} & \ratMeanSD{0.0770}{0.0521} & \ratMeanSD{0.0477}{0.0068} & \ratMeanSD{0.0715}{0.0596} & \ratMeanSD{0.0378}{0.0044} & \ratMeanSD{\textbf{0.0620}}{0.0427} & \ratMeanSD{\textbf{0.0214}}{0.0026} & \ratMeanSD{\textbf{0.0500}}{0.0273} \\
		\bottomrule
	\end{tabular}
\end{table}
\begin{table}[!htb]
	\centering
	\caption{Probe-selection frequencies of PC-LeanQR on the rat eye TRIM32 data across 100 random splits at five quantile levels. Probes are ranked by selection count within each level, and the final row reports the mean model size (standard deviation in parentheses).}
	\label{tab:rat-selection-frequencies}
	\label{tab:rat-selection-size}
	\fontsize{8}{9}\selectfont
	\setlength{\tabcolsep}{3pt}
	\renewcommand{\arraystretch}{0.95}
	\begin{tabular}{@{}lr lr lr lr lr@{}}
		\toprule
		\multicolumn{2}{c}{$\tau=0.10$} &
		\multicolumn{2}{c}{$\tau=0.25$} &
		\multicolumn{2}{c}{$\tau=0.50$} &
		\multicolumn{2}{c}{$\tau=0.75$} &
		\multicolumn{2}{c}{$\tau=0.90$} \\
		\cmidrule(lr){1-2}\cmidrule(lr){3-4}
		\cmidrule(lr){5-6}\cmidrule(lr){7-8}\cmidrule(lr){9-10}
		Probe & Count & Probe & Count & Probe & Count & Probe & Count & Probe & Count \\
		\midrule
		1378366\_at & 62 & 1378366\_at & 66 & 1385157\_at & 12 & 1385157\_at & 39 & 1385157\_at & 43 \\
		1379079\_at & 54 & 1397361\_x\_at & 60 & 1395542\_at & 12 & 1395542\_at & 19 & 1394153\_at & 16 \\
		1397361\_x\_at & 48 & 1379079\_at & 49 & 1378366\_at & 11 & 1394153\_at & 16 & 1393837\_at & 12 \\
		1370868\_at & 33 & 1381964\_at & 32 & 1385925\_at & 8 & 1398594\_at & 8 & 1395542\_at & 11 \\
		1367555\_at & 30 & 1385477\_at & 32 & 1394118\_at & 8 & 1385925\_at & 6 & 1377451\_at & 7 \\
		1372975\_at & 27 & 1395542\_at & 24 & 1398594\_at & 5 & 1393837\_at & 5 & 1398594\_at & 6 \\
		1393773\_at & 24 & 1367555\_at & 23 & 1394153\_at & 4 & 1398587\_at & 3 & 1398587\_at & 6 \\
		1385477\_at & 23 & 1371182\_at & 20 & 1397361\_x\_at & 3 & 1394689\_at & 2 & 1385925\_at & 4 \\
		1381964\_at & 18 & 1370868\_at & 15 & 1398587\_at & 2 & 1394118\_at & 2 & 1370995\_at & 2 \\
		1386160\_at & 16 & 1394118\_at & 13 & 1379079\_at & 2 & 1377451\_at & 2 & 1394689\_at & 1 \\
		1395542\_at & 16 & 1398594\_at & 13 & 1394026\_at & 2 & 1398595\_at & 2 & 1378740\_at & 1 \\
		1394118\_at & 14 & 1372975\_at & 13 & 1372975\_at & 2 & 1378777\_at & 1 & 1375921\_at & 1 \\
		1373005\_at & 13 & 1393773\_at & 11 & 1378777\_at & 1 & 1370995\_at & 1 & 1392180\_at & 1 \\
		1377775\_at & 13 & 1385157\_at & 6 & 1370995\_at & 1 & 1394026\_at & 1 & 1376780\_at & 1 \\
		1371182\_at & 12 & 1386160\_at & 5 & 1393837\_at & 1 & 1391625\_at & 1 & 1370810\_at & 1 \\
		1390328\_at & 12 & 1394026\_at & 4 & & & 1372975\_at & 1 & 1371213\_at & 1 \\
		1394026\_at & 12 & 1394153\_at & 3 & & & 1388167\_at & 1 & 1379818\_at & 1 \\
		1385157\_at & 11 & 1385925\_at & 2 & & & 1378366\_at & 1 & & \\
		1392327\_s\_at & 10 & 1392327\_s\_at & 2 & & & & & & \\
		1374863\_at & 7 & 1390328\_at & 2 & & & & & & \\
		1394153\_at & 6 & 1383052\_a\_at & 2 & & & & & & \\
		1388971\_s\_at & 6 & 1392136\_at & 2 & & & & & & \\
		1393837\_at & 5 & 1392650\_at & 2 & & & & & & \\
		1369492\_at & 5 & 1393837\_at & 1 & & & & & & \\
		1392136\_at & 3 & 1377451\_at & 1 & & & & & & \\
		1377451\_at & 3 & 1388971\_s\_at & 1 & & & & & & \\
		1380651\_at & 3 & 1385286\_at & 1 & & & & & & \\
		1385286\_at & 2 & 1376080\_at & 1 & & & & & & \\
		1385925\_at & 2 & 1398587\_at & 1 & & & & & & \\
		1369654\_at & 2 & 1380651\_at & 1 & & & & & & \\
		1375788\_at & 2 & 1379818\_at & 1 & & & & & & \\
		1377556\_at & 2 & 1375788\_at & 1 & & & & & & \\
		1398594\_at & 1 & 1377556\_at & 1 & & & & & & \\
		1376080\_at & 1 & 1369654\_at & 1 & & & & & & \\
		1398587\_at & 1 & 1384394\_at & 1 & & & & & & \\
		1379830\_at & 1 & 1384293\_at & 1 & & & & & & \\
		1383052\_a\_at & 1 & 1389986\_at & 1 & & & & & & \\
		1387060\_at & 1 & & & & & & & & \\
		1379101\_at & 1 & & & & & & & & \\
		1375921\_at & 1 & & & & & & & & \\
		1384309\_at & 1 & & & & & & & & \\
		1377778\_at & 1 & & & & & & & & \\
		1398716\_at & 1 & & & & & & & & \\
		1389868\_at & 1 & & & & & & & & \\
		1396403\_at & 1 & & & & & & & & \\
		1393585\_at & 1 & & & & & & & & \\
		1390735\_at & 1 & & & & & & & & \\
		\midrule
		\multicolumn{2}{r}{5.11{\fontsize{6}{7}\selectfont(2.99)}} &
		\multicolumn{2}{r}{4.15{\fontsize{6}{7}\selectfont(2.63)}} &
		\multicolumn{2}{r}{0.74{\fontsize{6}{7}\selectfont(1.13)}} &
		\multicolumn{2}{r}{1.11{\fontsize{6}{7}\selectfont(1.19)}} &
		\multicolumn{2}{r}{1.15{\fontsize{6}{7}\selectfont(1.51)}} \\
		\bottomrule
	\end{tabular}
\end{table}
The rat eye microarray data set (GSE5680) contains gene expression measurements from 120 male rats \citep{scheetz2006}. It has been widely used to evaluate methods for high-dimensional regression,
including penalized regression and variable screening \citep{huang2008,wangkimli2013,luo2014,li2015flare}, nonparametric and additive modeling \citep{huang2010,fan2011}, and quantile regression \citep{wang2012,lee2014,ma2017,sherwood2022,fan2026}. TRIM32 has been implicated in Bardet--Biedl syndrome, a genetically heterogeneous disorder in which retinal degeneration is a clinical feature
\citep{chiang2006}. Following \citet{fan2026}, we use TRIM32 expression (probe~\texttt{1389163\_at}) as the response.  After excluding control probes and the TRIM32 probe, we retain probes whose maximum expression is at least the lower quartile of the pooled expression values and whose expression range is at least $2$. Among the probes that pass both criteria, we select the $p=300$ with the largest coefficients of variation as predictors.

We take $\tau\in\{0.10,0.25,0.50,0.75,0.90\}$
to assess how associations with candidate probes vary across the lower, central, and upper quantiles of the conditional distribution of TRIM32 expression. We randomly split the data 100 times, using $80$ observations for training and $40$ for testing in each split. We evaluate predictive performance using the quantile prediction error (QPE) defined in \eqref{eq:QPE} and the empirical quantile calibration error $\mathrm{CE}
=
\left|n^{-1}\sum_{i=1}^{n}
\mathbf{1}\{y_i\leq\widehat{y}_i\}
-\tau
\right|,$
where $n=40$ is the test set size and $\widehat{y}_i$ is the fitted conditional $\tau$th quantile for test observation $i$. QPE measures the average check loss, while CE measures how far the proportion of responses at or below their fitted quantiles deviates from the target level $\tau$. We compute both measures separately for each split and report their means and standard deviations across the 100 random splits.

Table~\ref{tab:rat-performance} reports the QPE and CE on the rat eye TRIM32 data. At the extreme quantile levels $\tau = 0.10$ and $0.90$, PC-LeanQR attains the lowest mean QPE and the lowest mean CE among all eleven methods. At the intermediate levels, no method dominates. The lowest mean QPE is attained by ssQLASSO at $\tau = 0.25$ and $0.50$ and by Q-MCP (rqPen) at $\tau = 0.75$, while the lowest mean CE is attained by RBHS+ at $\tau = 0.25$, MCP (conquer) at $\tau = 0.50$, and PC-LeanQR at $\tau = 0.75$. At these three levels, the mean QPE of PC-LeanQR is within 0.004 of the best value, for example, 0.0477 versus 0.0441 at $\tau = 0.50$.

Table~\ref{tab:rat-selection-frequencies} reports how often each probe is selected by PC-LeanQR across the 100 splits. The mean model size depends strongly on the quantile level: it is 5.11 and 4.15 at $\tau = 0.10$ and $0.25$, 0.74 at the median, and 1.11 and 1.15 at $\tau = 0.75$ and $0.90$. The probes selected most often also change with $\tau$. Probes \texttt{1378366\_at}, \texttt{1397361\_x\_at}, and \texttt{1379079\_at} are selected in more than 45 of the 100 splits at both $\tau = 0.10$ and $0.25$, but in at most 11 splits at the median and in at most one split at $\tau = 0.75$ and $0.90$. In the upper tail, \texttt{1385157\_at} is selected in 39 and 43 splits at $\tau = 0.75$ and $0.90$, compared with 6 to 12 splits at the lower levels and the median. At the median, no probe is selected in more than 12 splits. Seven probes are selected at least once at every quantile level, but several of them are selected in only one or two splits at some levels. Only \texttt{1395542\_at} is selected in at least 11 splits at every level (11 to 24). The counts of \texttt{1394153\_at} range from 3 to 16 and those of \texttt{1385925\_at} from 2 to 8.

In summary, on the rat eye TRIM32 data, PC-LeanQR attains the lowest mean QPE and CE at the extreme quantile levels $\tau = 0.10$ and $0.90$, and the lowest mean CE at $\tau = 0.75$. At the intermediate levels, its prediction errors are close to the best values among the competing methods. The selected models are larger in the lower tail than at the median and in the upper tail, and the probes selected most often differ between the lower and the upper quantiles. Within the prescreened candidate set, this suggests that the associations with TRIM32 expression depend on the quantile level.

\section{Conclusions}\label{sec:conclusion}

We developed PC-LeanQR for efficient estimation and posterior inference
in high-dimensional Bayesian quantile regression.
The method combines a continuous Gaussian
spike-and-slab prior with a partially collapsed Gibbs sampler. The
thinned joint posterior retains the full $s\times s ~ (s\leq n)$  precision block
for the active coefficients and permits conditionally independent
updates of the inactive coefficients, resulting in a per-sweep cost of $O(n(p+s^2))$, compared with $O(np^2+p^3)$
for directly forming and factoring the full precision matrix. Under regularity conditions, we established model selection consistency for the marginal model posterior under the thinned joint target. Across different error distributions
and dimensions, PC-LeanQR generally achieved the best
estimation and prediction accuracy. PC-LeanQR and RBHS were the two
strongest methods for variable selection in the main comparison.
At a fixed sample size, increasing the number of predictors had a
greater effect on estimation and variable selection under T and MN
errors than under N and AL errors. Among the three MCMC methods,
PC-LeanQR ran faster in most settings, sampled more efficiently, and
showed better agreement across chains. It also produced the narrowest
credible intervals while maintaining competitive empirical coverage. In the rat eye gene expression analysis, PC-LeanQR achieved the
lowest mean test-set quantile prediction and calibration errors at
the extreme quantiles and remained competitive
in prediction at the intermediate quantiles. Within the prescreened
candidate set, the probes most frequently selected across repeated
data splits differed between the lower and upper quantiles, suggesting
that associations with TRIM32 expression vary across its conditional
distribution.

\section*{Acknowledgments}
Shanshan Qin was partially supported by the National Natural Science Foundation of China (No.12201454).

\section*{Statement of AI Use}

Generative AI tools were used to assist with proof cross-checking, consistency checks between the text and the tables, and language editing. The authors reviewed the resulting changes and take full responsibility for the manuscript.

\bibliographystyle{apalike}
\bibliography{PCLeanQR_Reference}

\clearpage
\appendix
\numberwithin{equation}{section}
\numberwithin{table}{section}
\numberwithin{figure}{section}

\section{Technical Details}\label{app:proofs}
The appendix contains the required Lemmas and the proof of the main theorem. Throughout the appendix, $C,c,c',C'$ denote positive constants that may change from line to line. The notation $\Pi_n$ refers to the posterior induced by the thinned joint target in \eqref{eq:skinny-joint-target}. We work under Assumptions~\ref{ass:model-dim}--\ref{ass:prior-hyperparameters}.
Probability, expectation, and
variance, denoted by $P$, $E$, and $\operatorname{Var}$,
respectively, are taken under the true sampling distribution
unless otherwise stated. We use $s^*=s_n^*$ and $\|\cdot\|=\|\cdot\|_2$.
Let $\phi_d(\cdot;\bm 0,\bm\Sigma)$ denote the $d$-variate normal density.

Let $[p]=\{1,\ldots,p\}$, $\mathcal A=\{j\in[p]:Z_j=1\}$ and $\mathcal I=[p]\setminus\mathcal A$, with $s=|\mathcal A|=\sum_{j=1}^pZ_j$. The true inclusion vector $\bm Z^*$ corresponds to $\mathcal A^*=\{j\in[p]:\beta_j^*\neq0\}$, with $s^*=|\mathcal A^*|$ and $\mathcal I^*=[p]\setminus\mathcal A^*$. Let $\bm\vartheta_{\mathcal A}=(\alpha,\bm\beta_{\mathcal A}^{\top})^\top$ and $\bm{\vartheta}^*=(\alpha^*,\bm{\beta}_{\mathcal A^*}^{*\top})^\top$. For any $\mathcal A\supseteq\mathcal A^*$, the vector $\bm{\vartheta}_{\mathcal A}^*$ retains the true coefficients and pads the additional positions with zeros. The model is represented by the inclusion vector $\bm Z=(Z_1,\ldots,Z_p)^\top\in\{0,1\}^p$ or $\mathcal{A}$.
For the true model $\A^*$ and a candidate model $\A$, define their residuals respectively by
$\epsilon_i=y_i-\alpha^*-\bm x_{i,\mathcal A^*}^{\top}
\bm\beta_{\mathcal A^*}^*,
~
e_{i,\mathcal A}=y_i-\alpha-\bm x_{i,\mathcal A}^{\top}\bm\beta_{\mathcal A}.$
For $\mathcal A\supseteq\mathcal A^*$, the residual at
$\bm\vartheta_{\mathcal A}^*$ equals $\epsilon_i$. Then their quantile losses are given by
$
	Q_{*}=\sum_{i=1}^n\rho_\tau(\epsilon_i), ~	Q(\bm{\vartheta}_{\mathcal{A}})
	=\sum_{i=1}^n\rho_\tau(e_{i,\mathcal A}),$
where $\rho_\tau(u)=u\{\tau-\mathbb{I}(u<0)\}.$
Let $\bm\eta=(\tau_{1,n}^2,r,q_n)$. By prior independence,
$p(\bm\eta)=p(\tau_{1,n}^2)p(r)p(q_n)$. The thinned joint target
in \eqref{eq:skinny-joint-target} can be written as
\begin{align}
	\pi_{\mathrm{Th}}(\bm\Theta\mid\bm y,\bm X)
	&\propto L_{\mathrm{aug},\mathcal A}
	\exp\!\left\{-\tfrac12\operatorname{tr}(\bm W)
	\|\bm\beta_{\mathcal I}\|^2\right\}p(\alpha)p(\theta)
	p(\bm\beta\mid\bm Z,\tau_{1,n}^2,r)\,
	p(\bm Z\mid q_n)\,p(\bm\eta),
	\label{eq:A-1}
\end{align}
where the augmented active-model likelihood $L_{\mathrm{aug},\mathcal A}$
is defined in \eqref{eq:propriety-active-likelihood}. The conditional
priors for inclusion indicators and  the regression coefficients  are
$p(\bm Z\mid q_n) =q_n^s(1-q_n)^{p-s},$ and $
p(\bm\beta\mid\bm Z,\tau_{1,n}^2,r)
=\prod_{j=1}^p
\{\phi(\beta_j;0,\tone)\}^{Z_j}
\{\phi(\beta_j;0,\tzero)\}^{1-Z_j}$.
By integrating out $(\alpha,\theta,\bm{\beta},
\widetilde{\bm{u}})$ from
\eqref{eq:A-1},  we obtain
the resulting
unnormalized joint posterior of $(\bm Z,\bm\eta)$,
\begin{equation}\label{eq:A-2}
	g_n(\bm Z,\bm\eta\mid\bm X,\bm y)
	=
	p(\bm\eta)\,p(\bm Z\mid q_n)\,
	m_{\mathrm{Th}}(\bm Z;\tau_{1,n}^2,r),
\end{equation}
where the conditional model weight under the thinned target  at the given $\tau_{1,n}^2,r$ is
\begin{align}
	m_{\mathrm{Th}}(\bm Z;\tau_{1,n}^2,r)
	=
	\int L_{\mathrm{aug},\mathcal A}
	\exp\!\left\{-\tfrac12\operatorname{tr}(\bm W)
	\|\bm\beta_{\mathcal I}\|^2\right\}p(\alpha)p(\theta) p(\bm\beta\mid\bm Z,\tau_{1,n}^2,r)
	\dd \alpha\dd \theta\dd \bm\beta\dd \widetilde{\bm u}.
	\label{eq:mth}
\end{align}
Averaging $	m_{\mathrm{Th}}(\bm Z;\tau_{1,n}^2,r)$ over the joint prior of $\tau_{1,n}^2$ and $r$
gives that
\begin{equation}
	m_{\mathrm{Th}}(\bm Z)
	=
	\int_0^\infty\!\!\int_0^\infty
	m_{\mathrm{Th}}(\bm Z;\tau_{1,n}^2,r)\,
	p(\tau_{1,n}^2)p(r)\dd \tau_{1,n}^2\dd r.
\end{equation}
Rewrite the active model likelihood  by integrating out the latent
variable $\widetilde{\bm u}$, i.e.,
\begin{align}\label{eq:ald-active-likelihood}
	L_{\mathcal{A}}(\alpha,\bm{\beta}_{\mathcal{A}},\theta)
	=\int_{\mathbb{R}_+^n}L_{\mathrm{aug},\mathcal A}
	(\bm y,\widetilde{\bm u}\mid\alpha,\bm{\beta}_{\mathcal{A}},\theta,\bm X)
	\dd \widetilde{\bm u} = \prod_{i=1}^n f_\tau(e_{i,\A}|\theta).
\end{align}
For a fixed inclusion vector $\bm Z$ with active set $\mathcal A$,
we define the reference marginal likelihood conditional on the slab
variance $\tau_{1,n}^2$ by
\begin{equation}\label{eq:E-1}
	m_{\mathcal A}(\bm Z;\tau_{1,n}^2)
	=
	\int
	L_{\mathcal A}(\alpha,\bm\beta_{\mathcal A},\theta)\,
	p(\alpha)p(\theta)\,
	\phi_s(\bm\beta_{\mathcal A};\bm 0,\tau_{1,n}^2\bm I_s)
	\dd \alpha\dd \theta\dd \bm\beta_{\mathcal A}.
\end{equation}
Averaging over the slab-variance prior gives the reference marginal
likelihood for model $\bm Z$,
\begin{equation}\label{eq:E-1-Ma}
	m_{\mathcal A}(\bm Z)
	=
	\int_0^\infty
	m_{\mathcal A}(\bm Z;\tau_{1,n}^2)\,
	p(\tau_{1,n}^2)\dd \tau_{1,n}^2.
\end{equation}
Let $\Pi_{\mathcal A}(\cdot\mid\bm y,\bm X)$ denote the reference
posterior distribution of
$(\alpha,\bm\beta_{\mathcal A},\theta,\tau_{1,n}^2)$ for this model.
By Bayes' rule, its joint density is
\begin{equation}\label{eq:reference-posterior}
	\begin{aligned}
		\pi_{\mathcal A}(\alpha,\bm\beta_{\mathcal A},\theta,\tau_{1,n}^2
		\mid\bm y,\bm X)
		=
		\frac{
			L_{\mathcal A}(\alpha,\bm\beta_{\mathcal A},\theta)\,
			p(\alpha)p(\theta)\,
			\phi_s(\bm\beta_{\mathcal A};\bm 0,\tau_{1,n}^2\bm I_s)\,
			p(\tau_{1,n}^2)
		}{
			m_{\mathcal A}(\bm Z)
		},
	\end{aligned}
\end{equation}
where the normalizing constant is the reference marginal likelihood
in \eqref{eq:E-1-Ma}. We write $E_{\mathcal A}(\cdot\mid\bm y,\bm X)$ for expectation
under this distribution and suppress the fixed design $\bm X$
when convenient.

\subsection{Lemmas}
\label{app:setup}
\begin{applemma}
	\label{lem:skinny-correction}
	For each candidate model $\bm Z$ and every $\tau_{1,n}^2,r>0$,
	\begin{align}
		0<m_{\mathrm{Th}}(\bm Z;\tau_{1,n}^2,r)
		\le m_{\mathcal A}(\bm Z;\tau_{1,n}^2). \label{eq:conditional-weight-domination}
	\end{align}
	Furthermore, there exists
	$\bar{\omega}_n(\bm Z)\in(0,1]$ such that
	\begin{align}\label{eq:B-1}
		m_{\mathrm{Th}}(\bm Z)
		=\bar{\omega}_n(\bm Z)m_{\mathcal A}(\bm Z).
	\end{align}
\end{applemma}

\begin{proof}
    By Proposition~\ref{prop:thinning-correction}, we have $\Delta_{\mathcal A}\geq0$ and hence $0<\exp\{-\Delta_{\mathcal A}\}\leq1$.
   Then the integral defining
	$m_{\mathrm{Th}}(\bm Z;\tau_{1,n}^2,r)$ is positive and bounded
	above by the integral with $e^{-\Delta_{\mathcal A}}$ set to one.
	Integrating over the conditional prior of $\bm\beta_{\mathcal I}$
	in this upper bound gives $m_{\mathcal A}(\bm Z;\tau_{1,n}^2)$
	in \eqref{eq:E-1}. This proves \eqref{eq:conditional-weight-domination}.

	For fixed data, the reference ALD likelihood is positive and bounded
	by $[\tau(1-\tau)/\theta]^n$. The proper priors therefore give
	$
	0<m_{\mathcal A}(\bm Z)
	\le [\tau(1-\tau)]^n
	\frac{\Gamma(a_\theta+n)}{\Gamma(a_\theta)b_\theta^n}
	<\infty,$
	where the bound uses the $n$th moment of $\theta^{-1}$ under its prior. Then, we have that
	\begin{align*}
		m_{\mathrm{Th}}(\bm Z)
		=\int L_{\mathcal A}e^{-\Delta_{\mathcal A}}
		p(\alpha)p(\theta)
		p(\bm\beta\mid\bm Z,\tau_{1,n}^2,r)
		p(\tau_{1,n}^2)p(r)
		\dd \alpha\dd \theta\dd \bm\beta\dd \tau_{1,n}^2\dd r
		=m_{\mathcal A}(\bm Z)
		\bar{\omega}_n(\bm Z),
	\end{align*}
	where
	\begin{align}\label{eq:B-2}
	0<	\bar{\omega}_n(\bm Z)
		&=\frac{1}{m_{\mathcal A}(\bm Z)}
		\int L_{\mathcal A}e^{-\Delta_{\mathcal A}}
		p(\alpha)p(\theta)
		p(\bm\beta\mid\bm Z,\tau_{1,n}^2,r) p(\tau_{1,n}^2)p(r)
		\dd \alpha\dd \theta\dd \bm\beta\dd \tau_{1,n}^2\dd r \nonumber\\
		&\le\frac{1}{m_{\mathcal A}(\bm Z)}
		\int L_{\mathcal A}p(\alpha)p(\theta)
		p(\bm\beta\mid\bm Z,\tau_{1,n}^2,r) p(\tau_{1,n}^2)p(r)
		\dd \alpha\dd \theta\dd \bm\beta\dd \tau_{1,n}^2\dd r \nonumber\\
		&=\frac{1}{m_{\mathcal A}(\bm Z)}
		\int L_{\mathcal A}p(\alpha)p(\theta)
		\phi_s(\bm\beta_{\mathcal A};
		\bm0,\tau_{1,n}^2\bm I_s)  p(\tau_{1,n}^2)
		\dd \alpha\dd \theta\dd \bm\beta_{\mathcal A}
		\dd \tau_{1,n}^2 = 1,
	\end{align}
where the inequality uses $e^{-\Delta_{\mathcal A}}\leq 1$, the next equality uses
$\int p(\bm\beta_{\mathcal I}\mid\bm Z,\tau_{1,n}^2,r)p(r)\dd \bm\beta_{\mathcal I}\dd r=1$,
and the last equality follows from \eqref{eq:E-1} and \eqref{eq:E-1-Ma}. This completes the proof.
\end{proof}
\begin{applemma}
	\label{lem:true-denom}
	There exists $C>0$ such that, for any sufficiently large $n$,
	\begin{align}\label{eq:C-4}
		\frac{m_{\mathcal A^*}(\bm Z^*)}{L_*(\bm{y})}\ge e^{-Ck_n\log n},
	\end{align}
	where $L_*(\bm{y})
	=\{\tau(1-\tau)\}^n(\theta^*)^{-n}\exp\{-Q_{*}/\theta^*\}.$
\end{applemma}
\begin{proof}
	Define the set
	$\mathcal C_n
	=\{\bm\vartheta_{\mathcal A^*}:
	\|\bm\vartheta_{\mathcal A^*}-\bm\vartheta^*\|_\infty\le r_n\},$
	where $r_n=\{n(k_n+1)\}^{-1}$.
	Then the size of $\mathcal C_n$ satisfies that, $
		|\mathcal C_n|
		=(2r_n)^{s^*+1}
		=\exp\left\{-(s^*+1)\log\frac{n(k_n+1)}{2}\right\}
		\ge \exp\{-C_1 k_n\log n\},$
	where the inequality holds by Assumption~\ref{ass:model-dim}, with $k_n\ge1$, $s^*\le k_n$, and
	$k_n=O(n)$.

	For $\bm\vartheta_{\mathcal A^*}\in \mathcal C_n$, the true-model residual satisfies
	$e_{i,\mathcal A^*}(\bm\vartheta^*)=\epsilon_i$ and
	$e_{i,\mathcal A^*}(\bm\vartheta_{\mathcal A^*})-\epsilon_i
	=-\bm z_{i,\mathcal A^*}^{\top}(\bm\vartheta_{\mathcal A^*}-\bm\vartheta^*).$
	By the triangle inequality and the $1$-Lipschitz property of
	$\rho_\tau$,
	\begin{align*}
		|Q(\bm\vartheta_{\mathcal A^*})-Q_*|
		&\le\sum_{i=1}^n
		|\rho_\tau(e_{i,\mathcal A^*}(\bm\vartheta_{\mathcal A^*}))-\rho_\tau(\epsilon_i)|\le\sum_{i=1}^n|e_{i,\mathcal A^*}(\bm\vartheta_{\mathcal A^*})-\epsilon_i|\\
		&=\sum_{i=1}^n
		|\bm z_{i,\mathcal A^*}^{\top}(\bm\vartheta_{\mathcal A^*}-\bm\vartheta^*)|\le\sum_{i=1}^n\|\bm z_{i,\mathcal A^*}\|_1
		\|\bm\vartheta_{\mathcal A^*}-\bm\vartheta^*\|_\infty
		\le Cn(k_n+1)r_n=C,
	\end{align*}
	where the third `$\leq$' holds by H\"older's inequality, and the last `$\leq$' follows from Assumption~\ref{ass:sparse-design}(i).

	By integrating out the slab variance, we have the marginal prior density of $\bm\vartheta_{\A}$, i.e.,
	\begin{align}\label{eq:C-3}
		\begin{aligned}
			p(\bm\vartheta_{\mathcal A}\mid\bm Z)
			&=\phi(\alpha;0,\sigma_{\mathrm{int},0}^2)
			\frac{b_1^{\gamma_1}\Gamma(\gamma_1+s/2)}
			{(2\pi)^{s/2}\Gamma(\gamma_1)}
			\Bigl(b_1+\|\bm{\beta}_{\mathcal{A}}\|^2/2\Bigr)^{-\gamma_1-s/2}.
		\end{aligned}
	\end{align}
	On $\mathcal C_n$,  $b_1+\|\bm\beta_{\mathcal A^*}\|^2/2\le C_0(k_n+1)$
	for a constant $C_0\ge1$, by Assumption~\ref{ass:errors-signals}. The intercept prior density also has a uniform positive lower
	bound on $\mathcal C_n$, since $|\alpha|\le B^*+r_n$. Also, $\Gamma(\gamma_1+s^*/2)$ is bounded below by a
	positive constant uniformly in $s^*$, since $\Gamma$ is positive
	and continuous on $[\gamma_1,\infty)$ and diverges at infinity.
	Substituting these bounds into \eqref{eq:C-3} gives
	\begin{align*}
		\inf_{\bm\vartheta_{\mathcal A^*}\in\mathcal C_n}p(\bm\vartheta_{\mathcal A^*}\mid\bm Z^*)
		\ge c_1(2\pi)^{-s^*/2}
		\{C_0(k_n+1)\}^{-\gamma_1-s^*/2}\ge \exp\{-C_2 k_n\log(k_n+1)\}.
	\end{align*}
	The second `$\geq$' follows by taking logarithms and under the truth $s^*\le k_n$ in  Assumption~\ref{ass:model-dim}.

	To prove \eqref{eq:C-4}, let $I_n=[\theta^*,\theta^*+n^{-1}]$.
	The scale prior is continuous and positive at $\theta^*$, so
	$\int_{I_n}p(\theta)\dd \theta\ge c_2/n$ for all sufficiently large
	$n$.  By \eqref{eq:ald-active-likelihood}, on $\mathcal C_n\times I_n$ the likelihood ratio satisfies
	\begin{align*}
		\frac{L_{\mathcal A^*}(\bm\vartheta_{\mathcal A^*},\theta)}{L_*(\bm y)}
		&=\left(\frac{\theta^*}{\theta}\right)^n
		\exp\left\{-\frac{Q(\bm\vartheta_{\mathcal A^*})-Q_*}{\theta}
		+Q_*(\theta^{*-1}-\theta^{-1})\right\}\\
		&\ge \left(\frac{\theta^*}{\theta^*+n^{-1}}\right)^n
		e^{-C/\theta^*}
		\ge e^{-(1+C)/\theta^*}
		=c_0.
	\end{align*}
	The first inequality uses the loss bound and the nonnegativity of
	$Q_*(\theta^{*-1}-\theta^{-1})$ when $\theta\ge\theta^*$.
	The last inequality uses $\log(1+x)\le x$ with
	$x=(n\theta^*)^{-1}$. By \eqref{eq:E-1-Ma},
	\begin{align*}
		\frac{m_{\mathcal A^*}(\bm Z^*)}{L_*(\bm y)}
		&=\int_{\mathbb R^{s^*+1}}\int_0^\infty
		\frac{L_{\mathcal A^*}(\bm\vartheta_{\mathcal A^*},\theta)}{L_*(\bm y)}
		p(\bm\vartheta_{\mathcal A^*}\mid\bm Z^*)p(\theta)\dd \theta\dd \bm\vartheta\\
		&\ge\int_{\mathcal C_n}\int_{I_n}
		\frac{L_{\mathcal A^*}(\bm\vartheta_{\mathcal A^*},\theta)}{L_*(\bm y)}
		p(\bm\vartheta_{\mathcal A^*}\mid\bm Z^*)p(\theta)\dd \theta\dd \bm\vartheta\\
		&\ge c_0\left(\inf_{\bm\vartheta_{\mathcal A^*}\in\mathcal C_n}p(\bm\vartheta_{\mathcal A^*}\mid\bm Z^*)\right)
		(2r_n)^{s^*+1}\int_{I_n}p(\theta)\dd \theta\\
		&\ge \frac{c_0c_2}{n}
		\exp\{-C_1 k_n\log n-C_2 k_n\log(k_n+1)\}\ge \exp\{-C k_n\log n\}.
	\end{align*}
\end{proof}
\begin{applemma}
	\label{lem:active-weight}
	Denote $\nu_n=n+a_\theta$ and $B_n=b_\theta+Q_*$. By \eqref{eq:E-1} and \eqref{eq:E-1-Ma}, $m_{\A}(\bm Z)$ can be formulated as,
	\begin{align}\label{eq:maz}
		m_{\mathcal A}(\bm Z)
		=\{\tau(1-\tau)\}^n\frac{b_\theta^{a_\theta}\Gamma(\nu_n)}{\Gamma(a_\theta)}
		B_n^{-\nu_n}J_{\mathcal A},
	\end{align}
	where
	\begin{align}\label{eq:C-2}
		J_{\mathcal A}
		=\int p(\bm\vartheta_{\mathcal A}\mid\bm Z)
		\left\{\frac{b_\theta+Q(\bm\vartheta_{\mathcal A})}{B_n}\right\}^{-\nu_n}
		\dd \bm\vartheta_{\mathcal A}.
	\end{align}
	There exists $C>0$ such that
	\begin{align}\label{eq:C-5}
		P\bigl(J_{\mathcal{A}^*}\ge e^{-Ck_n\log n}\bigr)\to1.
	\end{align}
\end{applemma}

\begin{proof}
	Let $\mathcal B_n=\{B_n\ge n\theta^*/2\}$. Under Assumption~\ref{ass:errors-signals},
	$\rho_\tau(\epsilon_i)/\theta^*\sim\operatorname{Exp}(1)$, so
	$E\{\rho_\tau(\epsilon_i)\}=\theta^*$ and
	$\operatorname{Var}\{\rho_\tau(\epsilon_i)\}=(\theta^*)^2$.
	Since $b_\theta>0$, by Chebyshev's inequality, we have that
	\[
	P(\mathcal B_n^c)
	\le P\!\left(\left|Q_*/n-\theta^*\right|\ge\theta^*/2\right)
	\le \frac{4}{n}.
	\]
	Thus $P(\mathcal B_n)\to1$.
	By \eqref{eq:E-1} and \eqref{eq:E-1-Ma},
	\begin{align*}
		m_{\mathcal A}(\bm Z)
		&=\int L_{\mathcal A}(\alpha,\bm\beta_{\mathcal A},\theta)
		p(\alpha)p(\theta)\phi_s(\bm\beta_{\mathcal A};\bm 0,\tau_{1,n}^2\bm I_s)p(\tau_{1,n}^2)
		\dd \alpha\dd \theta\dd \bm\beta_{\mathcal A}\dd \tau_{1,n}^2\\
		&=\{\tau(1-\tau)\}^n\frac{b_\theta^{a_\theta}\Gamma(\nu_n)}{\Gamma(a_\theta)}
		\int p(\bm\vartheta_{\mathcal A}\mid\bm Z)
		\bigl\{b_\theta+Q(\bm\vartheta_{\mathcal A})\bigr\}^{-\nu_n}
		\dd \bm\vartheta_{\mathcal A}\\
		&=\{\tau(1-\tau)\}^n\frac{b_\theta^{a_\theta}\Gamma(\nu_n)}{\Gamma(a_\theta)}
		B_n^{-\nu_n}J_{\mathcal A},
	\end{align*}
	where the second equality uses the gamma integral $\int_0^\infty\theta^{-\nu_n-1}e^{-D/\theta}\dd \theta=\Gamma(\nu_n)D^{-\nu_n}$ with $D=b_\theta+Q(\bm\vartheta_{\mathcal A})$. Hence, the prefactor is common to all models and $J_{\mathcal A}/J_{\mathcal A^*}=m_{\A}(\bm Z)/m_{\mathcal A^*}(\bm Z^*)$.

	On $\mathcal C_n$ we have $Q(\bm\vartheta)\le Q_*+C$, hence $b_\theta+Q(\bm\vartheta)\le B_n+C$, while $\nu_n/B_n\le4/\theta^*$ on $\mathcal B_n$. Since $x\mapsto x^{-\nu_n}$ is decreasing for $x>0$,
	\begin{align*}
		J_{\mathcal A^*}
		&=\int p(\bm\vartheta\mid\bm Z^*)
		\left\{\frac{b_\theta+Q(\bm\vartheta)}{B_n}\right\}^{-\nu_n}
		\dd \bm\vartheta\\
		&\ge \int_{\mathcal C_n}p(\bm\vartheta\mid\bm Z^*)
		\left(1+\frac{C}{B_n}\right)^{-\nu_n}
		\dd \bm\vartheta
		\ge e^{-C\nu_n/B_n}\int_{\mathcal C_n}p(\bm\vartheta\mid\bm Z^*)\dd \bm\vartheta\\
		&\ge e^{-4C/\theta^*}\int_{\mathcal C_n}p(\bm\vartheta\mid\bm Z^*)\dd \bm\vartheta
		\ge e^{-4C/\theta^*}\left(\inf_{\bm\vartheta\in\mathcal C_n}p(\bm\vartheta\mid\bm Z^*)\right)(2r_n)^{s^*+1}
		\ge \exp\{-C k_n\log n\},
	\end{align*}
	which proves $J_{\mathcal A^*}\ge e^{-Ck_n\log n}$ on $\mathcal B_n$; since $P(\mathcal B_n)\to1$, \eqref{eq:C-5} follows.
\end{proof}
\begin{applemma}
	\label{lem:risk-sep}
		Let $f_\epsilon$ be the true ALD error density. Fix $u_*>0$ and let
		$f_*=\inf_{|v|\le u_*}f_\epsilon(v)>0$. Let $C$ be the
		fourth-moment bound in Assumption~\ref{ass:sparse-design}(iii). For any  $\delta$ with
		$
		0<\delta<
		\min\left\{\frac{\theta^*}{4\sqrt{\overline\lambda}},
		\frac{b^*}{2},\sqrt{\frac{\underline\lambda u_*^2}{2C}}\right\},$
		put $c_*=f_*\underline\lambda\delta^2/8$. Then
	\begin{align}\label{eq:C-6}
		P\Biggl[
		\inf_{{
				\mathcal{A}\supseteq\mathcal{A}^*, \,
				|\mathcal{A}|\le2k_n}}
		\inf_{\|\bm{e}\|=1}
		\bigl\{
		Q
		(\bm{\vartheta}_{\mathcal{A}}^*
		+\delta\bm{e})
		-Q_{*}
		\bigr\}
		\ge c_*n
		\Biggr]\longrightarrow1.
	\end{align}
\end{applemma}

\begin{proof}
	Let $t_i=\bm z_{i,\mathcal A}^{\top}\bm e$ and
	$\mathbb G_{\mathcal A,n}(\bm e)=n^{-1}\sum_{i=1}^n
	[\rho_\tau(\epsilon_i-\delta t_i)-\rho_\tau(\epsilon_i)
	-E\{\rho_\tau(\epsilon_i-\delta t_i)-\rho_\tau(\epsilon_i)\}]$.
	Since $e_{i,\mathcal A}(\bm\vartheta_{\mathcal A}^*)=\epsilon_i$,
	we have
	\begin{align}\label{eq:lemma4combine}
		Q(\bm\vartheta_{\mathcal A}^*+\delta\bm e)-Q_*
		=\underbrace{n\mathbb G_{\mathcal A,n}(\bm e)}_{\text{Term I}}
		+\underbrace{\sum_{i=1}^n E
			\{\rho_\tau(\epsilon_i-\delta t_i)-\rho_\tau(\epsilon_i)\}}
		_{\text{Term II}}.
	\end{align}
	We bound Term I and Term II separately.

	\emph{Term I.}
	By the $1$-Lipschitz property of $\rho_\tau$,
	$|\rho_\tau(\epsilon_i-\delta t_i)-\rho_\tau(\epsilon_i)|
	\le\delta|t_i|$. Hence, Hoeffding's inequality gives
	\begin{align*}
		P\bigl(|\mathbb G_{\mathcal A,n}(\bm e)|\ge c_*/2\bigr)
		\le 2\exp\left\{
		-\frac{n^2c_*^2}{8\delta^2\sum_{i=1}^n t_i^2}
		\right\} \le 2\exp\left\{
		-\frac{nc_*^2}{8\delta^2\overline\lambda}
		\right\}
		=2e^{-c'n},
	\end{align*}
	where the second inequality follows from
	$\sum_{i=1}^n t_i^2\le n\overline\lambda$ under
	Assumption~\ref{ass:sparse-design}(ii) and $c'=c_*^2/(8\delta^2\overline\lambda)>0$.
	For any two unit vectors $\bm e,\bm e'$, the Lipschitz property
	of $\rho_\tau$, the Cauchy--Schwarz inequality and
	Assumption~\ref{ass:sparse-design}(ii) give
	\begin{align*}
		|\mathbb G_{\mathcal A,n}(\bm e)-\mathbb G_{\mathcal A,n}(\bm e')|
		&\le\frac{2\delta}{n}\sum_{i=1}^n
		|\bm z_{i,\mathcal A}^{\top}(\bm e-\bm e')|
		\le2\delta\sqrt{\overline\lambda}\|\bm e-\bm e'\|.
	\end{align*}
	Let $\mathcal N_{\mathcal A}$ be an $\varepsilon$-net of the
	unit sphere in $\mathbb R^{s+1}$, with
	$\varepsilon=\min\{1,c_*/(4\delta\sqrt{\overline\lambda})\}$
	and $|\mathcal N_{\mathcal A}|\le(1+2/\varepsilon)^{s+1}$.
	Then $\sup_{\bm e}|\mathbb G_{\mathcal A,n}(\bm e)|
	\le\max_{\bm e_j\in\mathcal N_{\mathcal A}}
	|\mathbb G_{\mathcal A,n}(\bm e_j)|+c_*/2$.
	Since
	$|\{\mathcal A:\mathcal A\supseteq\mathcal A^*,\,
	|\mathcal A|\le2k_n\}|
	\le\sum_{j=0}^{2k_n-s^*}\binom{p-s^*}{j}
	\le(2k_n+1)p^{2k_n}$, a union bound gives
	\begin{align*}
		P\left(
		\bigcup_{\mathcal A}\bigcup_{\bm e}
		\{|\mathbb G_{\mathcal A,n}(\bm e)|\ge c_*\}
		\right)
		&\le
		\sum_{\mathcal A}\sum_{\bm e_j\in\mathcal N_{\mathcal A}}
		P\bigl(|\mathbb G_{\mathcal A,n}(\bm e_j)|\ge c_*/2\bigr)\\
		&\le2(2k_n+1)p^{2k_n}
		\left(1+\frac2\varepsilon\right)^{2k_n+1}e^{-c'n}\\
		&\le\exp\{Ck_n\log p-c'n\}\to0,
	\end{align*}
	where the convergence follows from $k_n\log p=o(n)$
	under Assumption~\ref{ass:model-dim}.

	\emph{Term II.}
	By Assumption~\ref{ass:errors-signals},
	$\epsilon_i\sim\operatorname{ALD}_\tau(0,\theta^*)$, with
	$F_\epsilon(0)=\tau$ and density
	$f_\epsilon(v)=\tau(1-\tau)(\theta^*)^{-1}
	\exp\{-\rho_\tau(v)/\theta^*\}$.
	For any fixed $u_*>0$,
	$\inf_{|v|\le u_*}f_\epsilon(v)\ge f_*>0$, where
	$f_*=\tau(1-\tau)(\theta^*)^{-1}
	\exp\{-u_*\max\{\tau,1-\tau\}/\theta^*\}$.
	By Knight's identity,
	\begin{align*}
		E \{\rho_\tau(\epsilon_i-\delta t_i)-\rho_\tau(\epsilon_i)\} =\int_0^{\delta t_i}\{F_\epsilon(v)-F_\epsilon(0)\}\dd v \ge\frac{f_*}{2}\delta^2t_i^2
		\mathbb I(|\delta t_i|\le u_*).
	\end{align*}
	Consequently, by Assumption~\ref{ass:sparse-design}(ii)--(iii),
	\begin{align*}
		\frac1n\text{Term II}
		&\ge\frac{f_*\delta^2}{2}
		\left\{\frac1n\sum_{i=1}^n t_i^2
		-\frac1n\sum_{i=1}^n t_i^2
		\mathbb I(|\delta t_i|>u_*)\right\}\ge\frac{f_*\delta^2}{2}
		\left\{\frac1n\sum_{i=1}^n t_i^2
		-\frac{\delta^2}{nu_*^2}\sum_{i=1}^n t_i^4\right\}\\
		&\ge\frac{f_*\delta^2}{2}
		\left(\underline\lambda-\frac{C\delta^2}{u_*^2}\right)
		\ge\frac{f_*\underline\lambda\delta^2}{4}=2c_*,
	\end{align*}
	where the last inequality follows from the choice of $\delta$.
	Combining Term I and Term II in \eqref{eq:lemma4combine},
	we obtain
	\begin{align*}
		P\left(
		\inf_{\mathcal A}\inf_{\bm e}
		\{Q(\bm\vartheta_{\mathcal A}^*
		+\delta\bm e)-Q_*\}\ge c_*n
		\right) \ge
		1-P\left(
		\bigcup_{\mathcal A}\bigcup_{\bm e}
		\{|\mathbb G_{\mathcal A,n}(\bm e)|\ge c_*\}
		\right) \to 1,
	\end{align*}
	which proves \eqref{eq:C-6}.
\end{proof}
\begin{appcor}
	\label{cor:underfit-loss}
		For any model satisfying
		$|\mathcal{A}|\le s^*$ and $\mathcal{A}\ne\mathcal{A}^*$, we have that
		\begin{equation}\label{eq:C-9}
			P\!\left(
			\inf_{{\mathcal A\ne\mathcal A^*, \, |\mathcal A|\le s^*}}
			\;\inf_{\bm\vartheta_{\mathcal A}}
			\{Q(\bm\vartheta_{\mathcal A})-Q_*\}\ge c_*n
			\right)\longrightarrow1,
		\end{equation}
		where 	$c_*$ is the same as in Lemma~\ref{lem:risk-sep}.
\end{appcor}
\begin{proof}
	For any $\mathcal A\ne\mathcal A^*$ with $|\mathcal A|\le s^*$, set $\mathcal A_+=\mathcal A\cup\mathcal A^*$, and let $\bm\vartheta_{\mathcal A_+}$ be
    the extension of $\bm\vartheta_{\mathcal A}$ obtained by setting the coefficients indexed by $\mathcal A_+\setminus\mathcal A$ to zero.
    Thus we have
	$Q(\bm\vartheta_{\mathcal A})
	= Q(\bm\vartheta_{\mathcal A_+})$ ,
	$\|\bm\vartheta_{\mathcal A_+}-\bm\vartheta^*_{\mathcal A_+}\|\ge
	\min_{j\in\mathcal A_+\setminus\mathcal A}|\beta_j^*|\ge b^*>\delta$,  since $\mathcal A$ omits at least one true predictor. Also $|\mathcal A_+|\le|\mathcal A|+|\mathcal A^*|\le2k_n$.
	Define $\widetilde{\bm\vartheta}_{\mathcal A_+}
	=(1-t)\bm\vartheta^*_{\mathcal A_+}
	+t\bm\vartheta_{\mathcal A_+}
	$, where $t=
	\frac{\delta}
	{\|\bm\vartheta_{\mathcal A_+}
		-\bm\vartheta^*_{\mathcal A_+}\|}\in(0,1]$. Hence we have
	$\|\widetilde{\bm\vartheta}_{\mathcal A_+}
	-\bm\vartheta^*_{\mathcal A_+}\|=\delta$.
	By Lemma~\ref{lem:risk-sep} and the convexity of $Q$,
	$
	c_*n
	\leq
	Q(\widetilde{\bm\vartheta}_{\mathcal A_+})
	-Q_*
	\leq
	t\bigl\{
	Q(\bm\vartheta_{\mathcal A_+})-Q_*
	\bigr\}
	= t \bigl\{Q(\bm\vartheta_{\mathcal A})-Q_*\bigr\}$, which proves \eqref{eq:C-9}.
\end{proof}
\begin{applemma}
	\label{lem:integrated-active-odds}
	Define $\bar p(\bm Z)=\int_0^1 p(\bm Z\mid q)p(q)\dd q$ and
	$\bar R_n=
	\sum_{\bm Z\ne\bm Z^*}
	\frac{\bar p(\bm Z)m_{\mathcal A}(\bm Z)}
	{\bar p(\bm Z^*)m_{\mathcal A^*}(\bm Z^*)}.$ For some constant $c'>0$, we have that
	\[
	\bar R_n
	=O_{P}\!\left(e^{-c'n}+e^{-k_n\log p/2}\right).
	\]
\end{applemma}

\begin{proof}
	By \eqref{eq:maz}, we have
	$m_{\mathcal A}(\bm Z)/m_{\mathcal A^*}(\bm Z^*)
	=J_{\mathcal A}/J_{\mathcal A^*}$.
	Thus, $\bar R_n$ can be reformulated as
	\begin{align*}
		\bar R_n
		=
		\underbrace{
			\sum_{{\bm Z:\,s\le s^*, \,
					\bm Z\ne\bm Z^*}}
			\frac{\bar p(\bm Z)J_{\mathcal A}}
			{\bar p(\bm Z^*)J_{\mathcal A^*}}
		}_{\bar R_n^U~(\text{Term I})}
		+
		\underbrace{
			\sum_{\bm Z:\,s>s^*}
			\frac{\bar p(\bm Z)m_{\mathcal A}(\bm Z)}
			{\bar p(\bm Z^*)m_{\mathcal A^*}(\bm Z^*)}
		}_{\bar R_n^L~(\text{Term II})}.
	\end{align*}
	We bound Term I and Term II separately.

	\emph{Term I.}
	By Corollary~\ref{cor:underfit-loss}, with probability tending
	to one,
	\[
	Q(\bm\vartheta_{\mathcal A})-Q_*\ge c_*n
	\]
	simultaneously for every $\bm Z\ne\bm Z^*$ with $s\le s^*$ and
	every $\bm\vartheta_{\mathcal A}\in\mathbb R^{s+1}$. Also,
	$B_n/n\xrightarrow{P}\theta^*$ by Assumption~\ref{ass:errors-signals}, so
	$P(B_n\le2\theta^*n)\to1$. By \eqref{eq:C-2}, on the intersection of these two events,
	\begin{align*}
		J_{\mathcal A}
		=\int p(\bm\vartheta_{\mathcal A}\mid\bm Z)
		\left\{
		1+\frac{Q(\bm\vartheta_{\mathcal A})-Q_*}
		{B_n}
		\right\}^{-\nu_n}
		\dd \bm\vartheta_{\mathcal A}
		\le
		\left(1+\frac{c_*n}{B_n}\right)^{-\nu_n}
		\int p(\bm\vartheta_{\mathcal A}\mid\bm Z)
		\dd \bm\vartheta_{\mathcal A}
		\le e^{-cn},
	\end{align*}
	for some constant $c>0$, where the last inequality
	follows from $\nu_n=n+a_\theta$.
	Consequently, by \eqref{eq:C-5} and
	$\sum_{\bm Z\in\{0,1\}^p}\bar p(\bm Z)=1$,
	\begin{align*}
		\bar R_n^U
		\le
		\frac{e^{-cn}}{J_{\mathcal A^*}\bar p(\bm Z^*)}
		\sum_{{\bm Z:\,s\le s^*, \,
				\bm Z\ne\bm Z^*}}\bar p(\bm Z) \le
		\frac{e^{-cn}}{J_{\mathcal A^*}\bar p(\bm Z^*)} \le
		\frac{\exp\{-cn+Ck_n\log n\}}
		{\bar p(\bm Z^*)}
	\end{align*}
	with probability tending to one.

	To bound $\bar p(\bm Z^*)$, integrating out $q_n$
	under its $\operatorname{Beta}(1,b_{q,n})$ prior gives
	\begin{align}\label{eq:C-10}
			\bar p(\bm Z)
			=\int_0^1 p(\bm Z\mid q)p(q)\dd q
			=b_{q,n}\int_0^1
			q^s(1-q)^{p-s+b_{q,n}-1}\dd q
			=\frac{b_{q,n}s!}
			{\prod_{\ell=0}^{s}(b_{q,n}+p-s+\ell)}.
	\end{align}
	Since $b_{q,n}\ge p^{3k_n}\ge p$ (Assumption~\ref{ass:prior-hyperparameters}) for all sufficiently
	large $n$,
	\begin{align*}
		\bar p(\bm Z^*)\ge
		\frac{b_{q,n}}{(b_{q,n}+p)^{s^*+1}}\ge
		2^{-(s^*+1)}b_{q,n}^{-s^*}\ge
		2^{-(k_n+1)}p^{-5k_n^2},
	\end{align*}
	where the last inequality follows from 	$b_{q,n}\le p^{5k_n}$ by Assumption~\ref{ass:prior-hyperparameters} and $s^*\le k_n$ by Assumption~\ref{ass:model-dim}.
	Substituting this bound into the inequality
	for $\bar R_n^U$, we obtain
$
		\bar R_n^U\le
		\exp\{-cn+Ck_n\log n+Ck_n^2\log p\}\le e^{-c'n}$
	with  probability tending to one, where the last
	inequality follows from
	$k_n\log n+k_n^2\log p=o(n)$ under
	Assumption~\ref{ass:model-dim}, for some constant
	$c'>0$. Hence,
	\begin{align}\label{eq:C-11}
		\bar R_n^U=O_{P}(e^{-c'n}).
	\end{align}

	\emph{Term II.}
	Using the true-model lower bound in \eqref{eq:C-4}, we obtain
	\begin{align*}
		S_n
		=\sum_{\bm Z:\,s>s^*}
		\frac{\bar p(\bm Z)}{\bar p(\bm Z^*)}
		\frac{m_{\mathcal A}(\bm Z)}{L_*(\bm y)},~
		\bar R_n^L = \sum_{\bm Z:\,s>s^*}
		\frac{\bar p(\bm Z)}{\bar p(\bm Z^*)}
		\frac{m_{\mathcal A}(\bm Z)}{m_{\mathcal A^*}(\bm Z^*)}
		=\frac{L_*(\bm y)}{m_{\mathcal A^*}(\bm Z^*)}S_n
		\le e^{Ck_n\log n}S_n.
	\end{align*}
	Since $S_n\ge0$, by Markov's inequality,
	\begin{align}\label{eq:L5}
		P\bigl(\bar R_n^L>e^{-k_n\log p/2}\bigr) \le
		P\bigl(S_n>
		e^{-Ck_n\log n-k_n\log p/2}\bigr) \le
		e^{Ck_n\log n+k_n\log p/2}E (S_n).
	\end{align}
	Thus, it suffices to bound $E (S_n)$.
	By Assumption~\ref{ass:errors-signals} and the fact that
	$m_{\mathcal A}(\bm Z;\bm y)$ is a prior predictive density,
	we have
	\begin{align*}
		E (S_n) =\sum_{\bm Z:\,s>s^*}
		\frac{\bar p(\bm Z)}{\bar p(\bm Z^*)}
		E \left\{
		\frac{m_{\mathcal A}(\bm Z)}{L_*(\bm y)}
		\right\} =\sum_{\bm Z:\,s>s^*}
		\frac{\bar p(\bm Z)}{\bar p(\bm Z^*)}
		\int_{\mathbb R^n}
		m_{\mathcal A}(\bm Z;\bm y)\dd \bm y =\frac{\sum_{\bm Z:\,s>s^*}\bar p(\bm Z)}
		{\bar p(\bm Z^*)}.
	\end{align*}
	To bound this ratio, summing \eqref{eq:C-10}
	over all models of size $s$ gives
	\begin{align*}
		\sum_{\bm Z:\,|\mathcal A|=s}\bar p(\bm Z) =\binom{p}{s}b_{q,n}
		\frac{\Gamma(s+1)\Gamma(p-s+b_{q,n})}
		{\Gamma(p+b_{q,n}+1)} =b_{q,n}\frac{p!}{(p-s)!}
		\frac{\Gamma(p-s+b_{q,n})}
		{\Gamma(p+b_{q,n}+1)}.
	\end{align*}
	Hence, for $0\le s<p$,
	\begin{align*}
		\frac{\sum_{\bm Z:\,|\mathcal A|=s+1}\bar p(\bm Z)}
		{\sum_{\bm Z:\,|\mathcal A|=s}\bar p(\bm Z)} =\frac{p-s}{p-s+b_{q,n}-1} \le\frac{p}{b_{q,n}}.
	\end{align*}
	Since $p/b_{q,n}=o(1)$ and all models of size
	$s^*$ have the same integrated prior mass,
	\begin{align*}
		E(S_n)
		=\frac{\sum_{\bm Z:\,s>s^*}\bar p(\bm Z)}
		{\bar p(\bm Z^*)}
		&\le
		\frac{\sum_{\bm Z:\,s=s^*}\bar p(\bm Z)}
		{\bar p(\bm Z^*)}
		\sum_{\ell=1}^{p-s^*}
		\left(\frac{p}{b_{q,n}}\right)^\ell
		\le
		\binom{p}{s^*}
		\frac{p/b_{q,n}}{1-p/b_{q,n}}\\
		&\le
		(1+o(1))\frac{p^{s^*+1}}{b_{q,n}}
		\le
		(1+o(1))p^{-k_n},
	\end{align*}
	where the last inequality follows from
	$b_{q,n}\ge p^{3k_n}$, $s^*\le k_n$, and $k_n\ge1$,
	since $s^*+1-3k_n\le-k_n$.
	Substituting the bound for $E(S_n)$ into \eqref{eq:L5} yields
	\begin{align*}
		P\bigl(\bar R_n^L>e^{-k_n\log p/2}\bigr)\le
		(1+o(1))
		\exp\left\{
		Ck_n\log n-\frac{k_n\log p}{2}
		\right\} \to 0,
	\end{align*}
	where the convergence follows from
	$\log n=o(\log p)$ under
	Assumption~\ref{ass:model-dim}.
	Therefore,
	\begin{align}\label{eq:C-12}
		\bar R_n^L
		=O_{P}(e^{-k_n\log p/2}).
	\end{align}

	Combining Term I and Term II in
	\eqref{eq:C-11} and \eqref{eq:C-12}, we obtain
	\begin{align}\label{eq:C-13}
		\bar R_n
		=\bar R_n^U+\bar R_n^L
		=O_{P}\!\left(
		e^{-c'n}+e^{-k_n\log p/2}
		\right)
		=o_{P}(1).
	\end{align}
\end{proof}
\begin{applemma}
	\label{lem:kappa}
	There exists a constant $c>0$ such that, with probability
	tending to one,
	\begin{align}\label{eq:true-model-scale-bound}
		\inf_{\bm\vartheta_{\mathcal A^*}}
		\{b_\theta+Q(\bm\vartheta_{\mathcal A^*})\}\ge cn.
	\end{align}
	Moreover,
	\begin{align}\label{eq:D-1}
		\kappa_n=E_{\mathcal A^*}
		\left(\frac{\sqrt{\tau_{1,n}^2}}{\theta}\Bigm|\bm y\right)
		=O_{P}(1).
	\end{align}
\end{applemma}
\begin{proof}
	Under the reference posterior $\Pi_{\mathcal A^*}$,
	$\theta$ and $\tau_{1,n}^2$ are conditionally independent
	given $\bm\vartheta_{\mathcal A^*}$. Their inverse-gamma conditionals
	below are taken under the reference posterior. Thus
	\begin{align*}
		\kappa_n
		=E_{\mathcal A^*}
		\left(\frac{\sqrt{\tau_{1,n}^2}}{\theta}\Bigm|\bm y\right)=E_{\mathcal A^*}(
		\underbrace{E_{\mathcal A^*}
			(\theta^{-1}\mid\bm\vartheta_{\mathcal A^*},\bm y)}
		_{\text{Term I}}
		\underbrace{E_{\mathcal A^*}
			(\sqrt{\tau_{1,n}^2}\mid\bm\vartheta_{\mathcal A^*},\bm y)}
		_{\text{Term II}}
		\Bigm|\bm y).
	\end{align*}
	We bound Term I and Term II separately.

	\emph{Term I.}
	Since
	$\theta\mid\bm\vartheta_{\mathcal A^*},\bm y
	\sim\operatorname{IG}
	(\nu_n,b_\theta+Q(\bm\vartheta_{\mathcal A^*}))$,
	we have
$
		E_{\mathcal A^*}
		(\theta^{-1}\mid\bm\vartheta_{\mathcal A^*},\bm y)
		=\frac{\nu_n}
		{b_\theta+Q(\bm\vartheta_{\mathcal A^*})}.$
	For $\|\bm\vartheta_{\mathcal A^*}-\bm\vartheta^*\|\le\delta$,
	the $1$-Lipschitz property of $\rho_\tau$ and
	Assumption~\ref{ass:sparse-design}(ii) give
	\begin{align}\label{eq:true-model-loss-growth-1}
		|Q(\bm\vartheta_{\mathcal A^*})-Q_*|
		\le n\sqrt{\overline\lambda}
		\|\bm\vartheta_{\mathcal A^*}-\bm\vartheta^*\|
		\le n\sqrt{\overline\lambda}\delta.
	\end{align}
	On the event in Lemma~\ref{lem:risk-sep}, for
$\|\bm\vartheta_{\mathcal A^*}-\bm\vartheta^*\|>\delta$,
following the proof of Corollary~\ref{cor:underfit-loss}, we have that,
	\begin{align}\label{eq:true-model-loss-growth}
		Q(\bm\vartheta_{\mathcal A^*})-Q_*
		\ge\frac{c_*n}{\delta}
		\|\bm\vartheta_{\mathcal A^*}-\bm\vartheta^*\|.
	\end{align}
	Since $P(Q_*\ge\theta^*n/2)\to1$ under
	Assumption~\ref{ass:errors-signals} and
	$\delta<\theta^*/(4\sqrt{\overline\lambda})$, combining \eqref{eq:true-model-loss-growth-1} and \eqref{eq:true-model-loss-growth} yields
$
		\inf_{\bm\vartheta_{\mathcal A^*}}
		\{b_\theta+Q(\bm\vartheta_{\mathcal A^*})\}
		\ge Q_*-n\sqrt{\overline\lambda}\delta
		\ge\frac{\theta^*n}{4}$
	with  probability tending to one, which proves
	\eqref{eq:true-model-scale-bound}.
	Consequently,
	$\sup_{\bm\vartheta_{\mathcal A^*}}
	E_{\mathcal A^*}
	(\theta^{-1}\mid\bm\vartheta_{\mathcal A^*},\bm y)
	\le4\nu_n/(\theta^*n)\le C$ with  probability
	tending to one.

	\emph{Term II.}
	Since
	$\tau_{1,n}^2\mid\bm\vartheta_{\mathcal A^*},\bm y
	\sim\operatorname{IG}
	(\gamma_1+s^*/2,b_1+\|\bm\beta_{\mathcal A^*}\|^2/2)$
	and $\gamma_1>1$ under Assumption~\ref{ass:prior-hyperparameters}, by
	Jensen's inequality, it follows that
	\begin{align*}
		E_{\mathcal A^*}
		(\sqrt{\tau_{1,n}^2}\mid\bm\vartheta_{\mathcal A^*},\bm y)
		\le
		\left\{
		\frac{b_1+\|\bm\beta_{\mathcal A^*}\|^2/2}
		{\gamma_1+s^*/2-1}
		\right\}^{1/2}\le C\frac{1+\|\bm\beta_{\mathcal A^*}\|}
		{\sqrt{s^*+1}}.
	\end{align*}
	Combining the bounds for Term I and Term II gives
	\begin{align}
		\kappa_n
		\le C\frac{1+
			E_{\mathcal A^*}(\|\bm\beta_{\mathcal A^*}\|\mid\bm y)}
		{\sqrt{s^*+1}}, \label{eq:lemma6_kn}
	\end{align}
	with probability tending to one.
	It remains to bound
	$E_{\mathcal A^*}(\|\bm\beta_{\mathcal A^*}\|\mid\bm y)$.

	The bounds in \eqref{eq:C-5} and \eqref{eq:true-model-loss-growth},
	together with $B_n\le 2\theta^*n$, hold jointly on an event whose probability tends to one. On this event, \eqref{eq:C-2} gives
	the following bound simultaneously for all $t\ge\delta$,
	\begin{align*}
		\Pi_{\mathcal A^*}
		(\|\bm\vartheta_{\mathcal A^*}-\bm\vartheta^*\|>t\mid\bm y)
		&\quad=\frac{1}{J_{\mathcal A^*}}
		\int_{\|\bm\vartheta_{\mathcal A^*}-\bm\vartheta^*\|>t}
		p(\bm\vartheta_{\mathcal A^*}\mid\bm Z^*)
		\left\{
		\frac{b_\theta+Q(\bm\vartheta_{\mathcal A^*})}
		{B_n}\right\}^{-\nu_n}
		\dd \bm\vartheta_{\mathcal A^*}\\
		&\quad\le\frac{(1+ct)^{-\nu_n}}{J_{\mathcal A^*}}
		\le e^{Ck_n\log n}(1+ct)^{-\nu_n},
	\end{align*}
	where $c=c_*/(2\theta^*\delta)>0$.
	By the tail integral identity,
	\begin{align}\label{eq:true-model-posterior-tail}
		E_{\mathcal A^*}
		(\|\bm\vartheta_{\mathcal A^*}-\bm\vartheta^*\|\mid\bm y)
		&=\int_0^\delta \Pi_{\mathcal A^*}
		(\|\bm\vartheta_{\mathcal A^*}-\bm\vartheta^*\|>t\mid\bm y)\dd t + \int_\delta^\infty \Pi_{\mathcal A^*}
		(\|\bm\vartheta_{\mathcal A^*}-\bm\vartheta^*\|>t\mid\bm y)\dd t \nonumber\\
		&\le\delta+e^{Ck_n\log n}
		\int_\delta^\infty(1+ct)^{-\nu_n}\dd t
		=\delta+o(1),
	\end{align}
	where the last equality follows from $k_n\log n=o(n)$
	and $\nu_n\asymp n$.
	By Assumption~\ref{ass:errors-signals} and the triangle inequality,
	\begin{align*}
		E_{\mathcal A^*}(\|\bm\beta_{\mathcal A^*}\|\mid\bm y)
		\le \|\bm\beta_{\mathcal A^*}^*\|
		+E_{\mathcal A^*}(\|\bm\vartheta_{\mathcal A^*}-\bm\vartheta^*\|
		\mid\bm y)
		\le B^*\sqrt{s^*}+O_{P}(1),
	\end{align*}
	which, together with \eqref{eq:lemma6_kn}, yields that
	\begin{align*}
		\kappa_n
		\le C\frac{1+C\sqrt{s^*}+O_{P}(1)}
		{\sqrt{s^*+1}}
		=O_{P}(1).
	\end{align*}
	This completes the proof.
\end{proof}

\begin{applemma}
	\label{lem:omega-bound}
	Let $\bar\omega_n(\bm Z^*)$ and $\kappa_n$ be defined
	in \eqref{eq:B-2} and \eqref{eq:D-1}, respectively. We have that
	\begin{align}\label{eq:D-3}
		\bar\omega_n(\bm Z^*)^{-1}\le e^{D_n} = O_{P}(1),~
	\end{align}
	where 	$D_n=\frac{n\sqrt{p-s^*}}{2}\sqrt{b_{r,n}}
	\frac{\Gamma(a_r-1/2)}{\Gamma(a_r)}\kappa_n
	=O_{P}(k_n^{-1/2}).$
\end{applemma}

\begin{proof}
	By \eqref{eq:B-2} and Jensen's inequality, we have
	\begin{align}
		\log\{\bar\omega_n(\bm Z^*)^{-1}\}
		&\le
		\frac{1}{m_{\mathcal A^*}(\bm Z^*)}
		\int L_{\mathcal A^*}\Delta_{\mathcal A^*}
		p(\alpha)p(\theta)
		p(\bm\beta\mid\bm Z^*,\tau_{1,n}^2,r)
		p(\tau_{1,n}^2)p(r)
		\dd \alpha\dd \theta\dd \bm\beta\dd \tau_{1,n}^2\dd r \nonumber\\
		&=E_{\mathcal A^*}\left[
		\int \Delta_{\mathcal A^*}
		p(\bm\beta_{\mathcal I^*}\mid
		\bm Z^*,\tau_{1,n}^2,r)
		p(r)\dd \bm\beta_{\mathcal I^*}\dd r
		\Bigm|\bm y\right]\nonumber\\
        &  \le\frac n2 E_{\mathcal A^*}\left[
		\frac1\theta
		\int\|\bm\beta_{\mathcal I^*}\|
		p(\bm\beta_{\mathcal I^*}\mid
		\bm Z^*,\tau_{1,n}^2,r)
		p(r)\dd \bm\beta_{\mathcal I^*}\dd r
		\Bigm|\bm y\right], \label{eq:logwn}
	\end{align}
    where the equality follows from the definition of $E_{\mathcal A^*}(\cdot\mid\bm y)$ and the last inequality follows from \eqref{eq:thinning-discrepancy-bound} with $\mathcal A=\mathcal A^*$.
	Under the conditional prior
	$\bm\beta_{\mathcal I^*}\mid\bm Z^*,\tau_{1,n}^2,r
	\sim \Normal_{p-s^*}(\bm0,r\tau_{1,n}^2\bm I_{p-s^*})$,
	by Jensen's inequality
	\begin{align}\label{eq:betaIbound}
		\int\|\bm\beta_{\mathcal I^*}\|
		p(\bm\beta_{\mathcal I^*}\mid
		\bm Z^*,\tau_{1,n}^2,r)
		\dd \bm\beta_{\mathcal I^*} \le
		\left\{
		\int\|\bm\beta_{\mathcal I^*}\|^2
		p(\bm\beta_{\mathcal I^*}\mid
		\bm Z^*,\tau_{1,n}^2,r)
		\dd \bm\beta_{\mathcal I^*}
		\right\}^{\frac{1}{2}}
		=\sqrt{(p-s^*)r\tau_{1,n}^2}.
	\end{align}
	Substituting \eqref{eq:betaIbound} into \eqref{eq:logwn} yields
	\begin{align*}
		\log\{\bar\omega_n(\bm Z^*)^{-1}\}
		\le \frac{n\sqrt{p-s^*}}2\,\kappa_n
		\int_0^\infty\sqrt r\,p(r)\dd r
		=\frac{n\sqrt{p-s^*}}2\,\kappa_n\sqrt{b_{r,n}}
		\frac{\Gamma(a_r-1/2)}{\Gamma(a_r)}
		=D_n,
	\end{align*}
	where the first equality follows from \eqref{eq:D-1} and
	$r\sim\operatorname{IG}(a_r,b_{r,n})$ with $a_r>1/2$.
	By Assumption~\ref{ass:prior-hyperparameters} and
	Lemma~\ref{lem:kappa},
	$b_{r,n}=O((n^2pk_n)^{-1})$ and
	$\kappa_n=O_{P}(1)$. Hence,
$
		D_n
		\le Cn\sqrt{pb_{r,n}}\kappa_n
		=O_{P}(k_n^{-1/2}).$
	Since $k_n\ge1$, $D_n=O_{P}(1)$ and hence
		$e^{D_n}=O_{P}(1)$. The bound in \eqref{eq:D-3}
		gives $\bar\omega_n(\bm Z^*)^{-1}=O_{P}(1)$.
\end{proof}
\subsection{Proof of Theorem~\ref{thm:hierarchical-selection}}
\label{app:th2}

\begin{proof}
	By the definition of the marginal model posterior, the sum of the
	posterior odds of all incorrect models against the true model is
	\begin{align*}
		\frac{1-\Pi_n(\bm Z=\bm Z^*\mid\bm y,\bm X)}
		{\Pi_n(\bm Z=\bm Z^*\mid\bm y,\bm X)}
		&=\frac{\displaystyle\sum_{\bm Z\ne\bm Z^*}
			\bar p(\bm Z)m_{\mathrm{Th}}(\bm Z)}
		{\bar p(\bm Z^*)m_{\mathrm{Th}}(\bm Z^*)}\\
		&\le \bar\omega_n(\bm Z^*)^{-1}
		\sum_{\bm Z\ne\bm Z^*}
		\frac{\bar p(\bm Z)m_{\mathcal A}(\bm Z)}
		{\bar p(\bm Z^*)m_{\mathcal A^*}(\bm Z^*)}\\
		&=\bar\omega_n(\bm Z^*)^{-1}\bar R_n
		=O_P\bigl(p^{-k_n/2}\bigr),
	\end{align*}
	where the inequality follows from Lemma~\ref{lem:skinny-correction}, and the
	last equality holds by Lemmas~\ref{lem:integrated-active-odds}
	and~\ref{lem:omega-bound}, since $k_n\log p=o(n)$ under
	Assumption~\ref{ass:model-dim} gives $e^{-c'n}=o(p^{-k_n/2})$.
	The left hand side is at least $1-\Pi_n(\bm Z=\bm Z^*\mid\bm y,\bm X)$,
	which proves \eqref{eq:marginal-selection-consistency}.
\end{proof}

\clearpage
\section{Additional Simulation Results}\label{app:addsimulation}

This appendix supplements the simulation results
reported in Section~\ref{sec:simulations}.

\begin{figure}[htbp]
	\centering
	\includegraphics[width=0.9\textwidth]{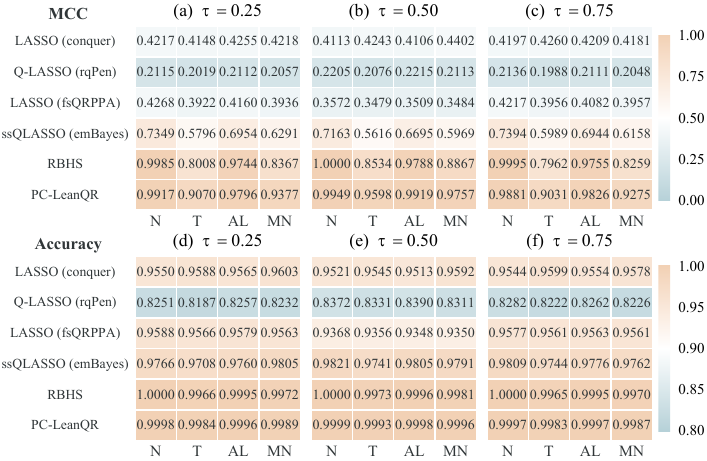}
	\caption{\small{Variable selection performance measured by the Matthews
		correlation coefficient (MCC: top three panels) and accuracy
		(bottom three panels)
		at $\tau\in\{0.25,0.50,0.75\}$ with $n=100$, $\bm{p=1000}$.
		Within each panel, rows represent methods and columns represent
		the N, T, AL, and MN error distributions.
		Cell values report averages across 100 simulation replications.
		Higher values indicate better performance.
		Color scales are shared across quantile levels within each metric,
		with warmer colors indicating higher values. Additional results for other comparative  methods: MCP (conquer), SCAD (conquer), Q-MCP (rqPen), Q-SCAD (rqPen), and RBHS+ are reported in Table~\ref{tab:additional-selection-all}.}}
	\label{fig:sim-selection-p1000}
\end{figure}

\begin{figure}[!htbp]
	\centering
	\includegraphics[width=0.9\textwidth]{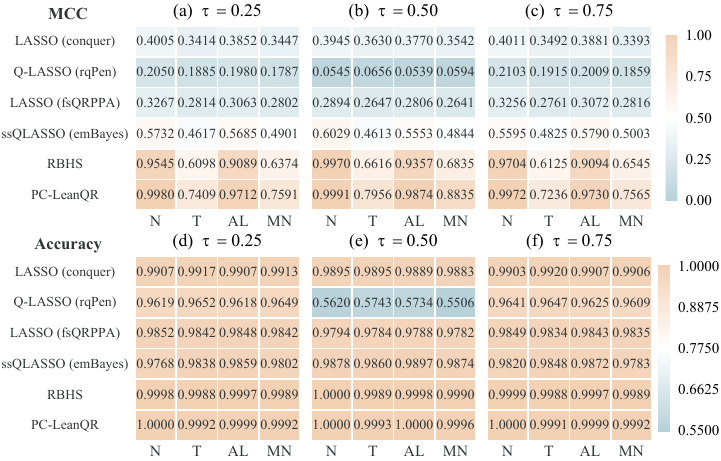}
	\caption{\small{Variable selection performance measured by the Matthews
		correlation coefficient (MCC: top three panels) and accuracy
		(bottom three panels)
		at $\tau\in\{0.25,0.50,0.75\}$ with $n=100$, $\bm{p=5000}$.
		Within each panel, rows represent methods and columns represent
		the N, T, AL, and MN error distributions.
		Cell values report averages across 100 simulation replications.
		Higher values indicate better performance.
		Color scales are shared across quantile levels within each metric,
		with warmer colors indicating higher values. Additional results for other comparative  methods: MCP (conquer), SCAD (conquer), Q-MCP (rqPen), Q-SCAD (rqPen), and RBHS+ are reported in Table~\ref{tab:additional-selection-all}.}}
	\label{fig:sim-selection-p5000}
\end{figure}

Tables~\ref{tab:sim-p1000}--\ref{tab:sim-p5000} and
Figures~\ref{fig:sim-selection-p1000}--\ref{fig:sim-selection-p5000}
extend the comparisons in Table~\ref{tab:sim-p2000} and
Figure~\ref{fig:sim-selection-p2000} of Section~\ref{sec:sim-Comparative-results} to $p=1000$ and $5000$.

Tables~\ref{tab:additional-p1000}--\ref{tab:additional-p5000}
report estimation and prediction results for five additional
methods, namely MCP (conquer), SCAD (conquer), Q-MCP (rqPen),
Q-SCAD (rqPen), and RBHS+. Together with the results in
Tables~\ref{tab:sim-p2000} and~\ref{tab:sim-p1000}--\ref{tab:sim-p5000},
these results cover all 11 methods across 36 simulation settings.
Entries are means over 100 replications, with standard deviations
in parentheses. Lower values indicate better performance.

Table~\ref{tab:additional-selection-all} reports the Matthews
correlation coefficient (MCC) and accuracy
for the five additional methods, complementing the variable
selection results in Figure~\ref{fig:sim-selection-p2000} and
Figures~\ref{fig:sim-selection-p1000}--\ref{fig:sim-selection-p5000}.
Higher values of both metrics indicate better variable selection
performance.

\begin{figure}[!htb]
	\centering
	\includegraphics[width=\textwidth]{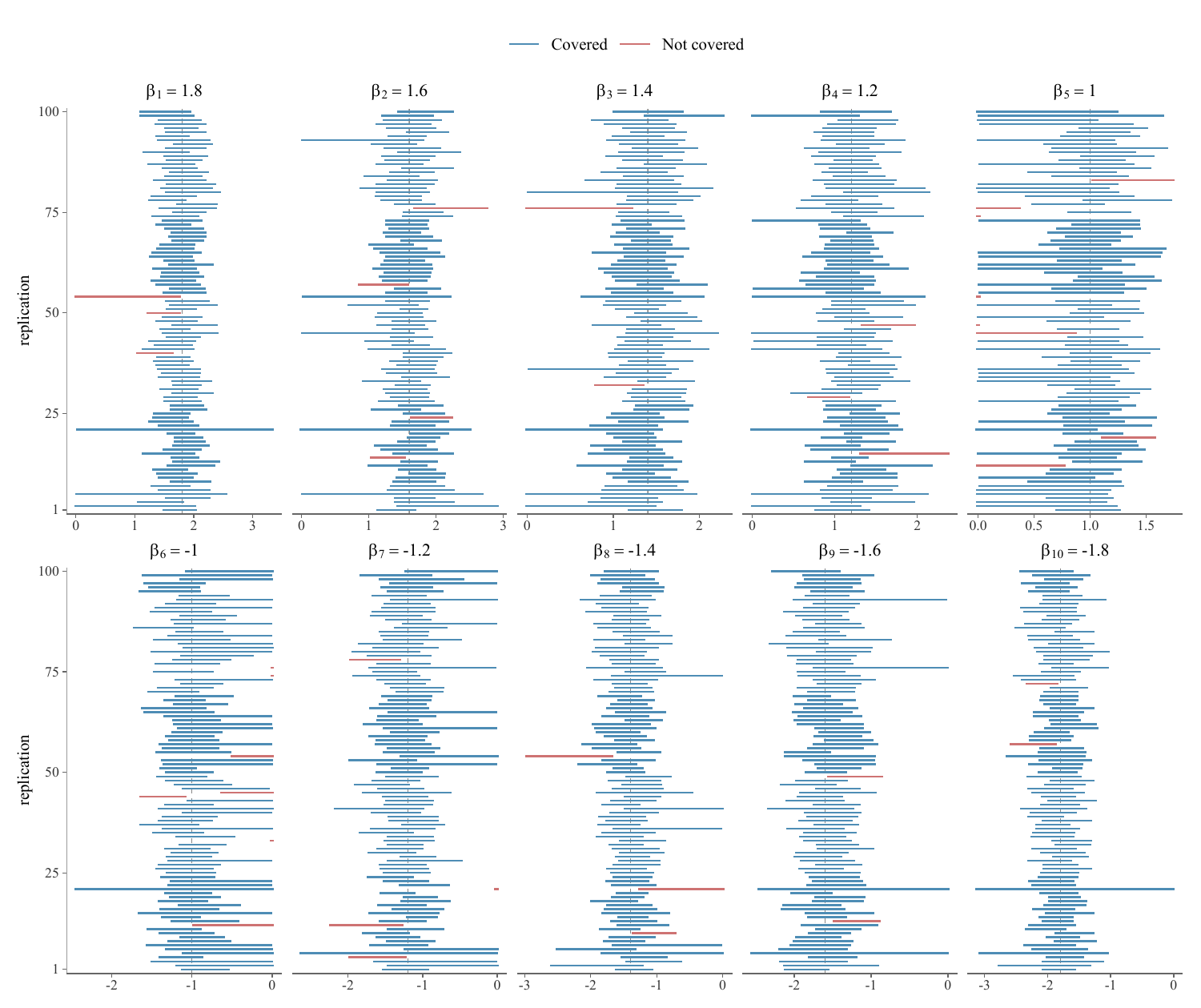}
	\caption{\small{PC-LeanQR's $95\%$ credible intervals for the ten active
		regression coefficients across 100 replications
		with $n=100$, $p=1000$, $\tau=0.50$, and MN errors. Each horizontal
		segment represents an interval computed from the retained posterior
		draws. Dashed gray vertical lines mark the true coefficient values. Blue indicates coverage of the true coefficient value, and red
		indicates noncoverage.}}
	\label{fig:addsim-interval100}
\end{figure}

Figure~\ref{fig:addsim-interval100} further
illustrates the credible intervals obtained by PC-LeanQR for
the ten active coefficients under MN errors with $n=100$,
$p=1000$, and $\tau=0.50$.
\begin{table}[p]
	\centering
	\fontsize{7}{8}\selectfont
	\setlength{\tabcolsep}{1.5pt}
	\renewcommand{\arraystretch}{0.90}
	\setlength{\aboverulesep}{1pt}
	\setlength{\belowrulesep}{1pt}
	\caption{\small{ Comparison of parameter estimation errors
			and prediction errors
			under four error distributions with $n=100$, $p=1000$,
			and $\tau\in\{0.25,0.50,0.75\}$.}}
	\label{tab:sim-p1000}
\begin{tabular}{@{}cclrrrrr@{}}
		\toprule
		$\tau$ & Error & Method & \multicolumn{1}{c}{QPE} & \multicolumn{1}{c}{MSE} & \multicolumn{1}{c}{MAE} & \multicolumn{1}{c}{L1E} & \multicolumn{1}{c}{L2E} \\
		\midrule
		\multirow[c]{26}{*}{0.25}  & \multirow[c]{6}{*}{N} & LASSO (conquer) & \mbox{0.5454{\fontsize{6}{7}\selectfont(0.0889)}} & \mbox{1.5174{\fontsize{6}{7}\selectfont(0.6398)}} & \mbox{0.9650{\fontsize{6}{7}\selectfont(0.1933)}} & \mbox{5.9995{\fontsize{6}{7}\selectfont(1.1606)}} & \mbox{1.6230{\fontsize{6}{7}\selectfont(0.6390)}} \\
		& & Q-LASSO (rqPen) & \mbox{0.6404{\fontsize{6}{7}\selectfont(0.1001)}} & \mbox{1.4737{\fontsize{6}{7}\selectfont(0.4908)}} & \mbox{0.9573{\fontsize{6}{7}\selectfont(0.1619)}} & \mbox{9.4059{\fontsize{6}{7}\selectfont(1.1411)}} & \mbox{2.0835{\fontsize{6}{7}\selectfont(0.5836)}} \\
		& & LASSO (fsQRPPA) & \mbox{0.6716{\fontsize{6}{7}\selectfont(0.1505)}} & \mbox{3.0348{\fontsize{6}{7}\selectfont(1.7786)}} & \mbox{1.3441{\fontsize{6}{7}\selectfont(0.3704)}} & \mbox{7.5265{\fontsize{6}{7}\selectfont(1.7460)}} & \mbox{3.1308{\fontsize{6}{7}\selectfont(1.5656)}} \\
		& & ssQLASSO (emBayes) & \mbox{0.4747{\fontsize{6}{7}\selectfont(0.0922)}} & \mbox{0.7895{\fontsize{6}{7}\selectfont(0.4039)}} & \mbox{0.6885{\fontsize{6}{7}\selectfont(0.1802)}} & \mbox{3.6732{\fontsize{6}{7}\selectfont(1.5680)}} & \mbox{1.0362{\fontsize{6}{7}\selectfont(0.5311)}} \\
		& & RBHS & \mbox{0.3743{\fontsize{6}{7}\selectfont(0.0316)}} & \mbox{0.2634{\fontsize{6}{7}\selectfont(0.0898)}} & \mbox{0.4049{\fontsize{6}{7}\selectfont(0.0716)}} & \mbox{5.5604{\fontsize{6}{7}\selectfont(0.5780)}} & \mbox{0.3340{\fontsize{6}{7}\selectfont(0.0955)}} \\
		& & PC-LeanQR & \mbox{\textbf{0.3452}{\fontsize{6}{7}\selectfont(0.0254)}} & \mbox{\textbf{0.1795}{\fontsize{6}{7}\selectfont(0.0814)}} & \mbox{\textbf{0.3303}{\fontsize{6}{7}\selectfont(0.0729)}} & \mbox{\textbf{1.8182}{\fontsize{6}{7}\selectfont(0.3380)}} & \mbox{\textbf{0.2102}{\fontsize{6}{7}\selectfont(0.0932)}} \\
\bottomrule
	\end{tabular}
	\par
	\fontsize{7.5}{9.5}\selectfont
	\noindent\textit{Note.} Additional results for other comparative methods: MCP (conquer), SCAD (conquer), Q-MCP (rqPen), Q-SCAD (rqPen), and RBHS+ are reported in Table~\ref{tab:additional-p1000}.
	\par
\end{table}
\begin{table}[p]
	\centering
	\caption{{\small Comparison of parameter estimation errors
			and prediction errors
			under four error distributions with $n=100$, $p=5000$,
			and $\tau\in\{0.25,0.50,0.75\}$.}}
	\label{tab:sim-p5000}
	\fontsize{7}{8}\selectfont
	\setlength{\tabcolsep}{1.5pt}
	\renewcommand{\arraystretch}{0.90}
	\setlength{\aboverulesep}{1pt}
	\setlength{\belowrulesep}{1pt}
\begin{tabular}{@{}cclrrrrr@{}}
		\toprule
		$\tau$ & Error & Method & \multicolumn{1}{c}{QPE} & \multicolumn{1}{c}{MSE} & \multicolumn{1}{c}{MAE} & \multicolumn{1}{c}{L1E} & \multicolumn{1}{c}{L2E} \\
		\midrule
		\multirow[c]{26}{*}{0.25} & \multirow[c]{6}{*}{N} & LASSO (conquer) & \mbox{0.7486{\fontsize{6}{7}\selectfont(0.2485)}} & \mbox{4.2847{\fontsize{6}{7}\selectfont(4.5895)}} & \mbox{1.5412{\fontsize{6}{7}\selectfont(0.6356)}} & \mbox{8.2912{\fontsize{6}{7}\selectfont(2.2540)}} & \mbox{3.9621{\fontsize{6}{7}\selectfont(3.5597)}} \\
		& & Q-LASSO (rqPen) & \mbox{1.2713{\fontsize{6}{7}\selectfont(0.2457)}} & \mbox{13.9820{\fontsize{6}{7}\selectfont(5.7309)}} & \mbox{2.9370{\fontsize{6}{7}\selectfont(0.6039)}} & \mbox{16.4342{\fontsize{6}{7}\selectfont(2.1586)}} & \mbox{13.4300{\fontsize{6}{7}\selectfont(5.6520)}} \\
		& & LASSO (fsQRPPA) & \mbox{0.9328{\fontsize{6}{7}\selectfont(0.2308)}} & \mbox{6.2109{\fontsize{6}{7}\selectfont(3.2681)}} & \mbox{1.9358{\fontsize{6}{7}\selectfont(0.4970)}} & \mbox{11.7153{\fontsize{6}{7}\selectfont(2.4672)}} & \mbox{5.8421{\fontsize{6}{7}\selectfont(2.4662)}} \\
		& & ssQLASSO (emBayes) & \mbox{0.5735{\fontsize{6}{7}\selectfont(0.1707)}} & \mbox{1.5997{\fontsize{6}{7}\selectfont(1.3150)}} & \mbox{0.9495{\fontsize{6}{7}\selectfont(0.3573)}} & \mbox{5.1448{\fontsize{6}{7}\selectfont(2.4693)}} & \mbox{1.8582{\fontsize{6}{7}\selectfont(1.3892)}} \\
		& & RBHS & \mbox{0.3740{\fontsize{6}{7}\selectfont(0.0733)}} & \mbox{0.2848{\fontsize{6}{7}\selectfont(0.4763)}} & \mbox{0.3883{\fontsize{6}{7}\selectfont(0.1798)}} & \mbox{6.1722{\fontsize{6}{7}\selectfont(2.3144)}} & \mbox{0.3947{\fontsize{6}{7}\selectfont(0.4567)}} \\
		& & PC-LeanQR & \mbox{\textbf{0.3419}{\fontsize{6}{7}\selectfont(0.0288)}} & \mbox{\textbf{0.1678}{\fontsize{6}{7}\selectfont(0.1116)}} & \mbox{\textbf{0.3152}{\fontsize{6}{7}\selectfont(0.0906)}} & \mbox{\textbf{1.7889}{\fontsize{6}{7}\selectfont(0.3992)}} & \mbox{\textbf{0.2063}{\fontsize{6}{7}\selectfont(0.1834)}} \\
\bottomrule
	\end{tabular}
	\par
	\fontsize{7.5}{9.5}\selectfont
	\noindent\textit{Note.} Additional results for other comparative methods: MCP (conquer), SCAD (conquer), Q-MCP (rqPen), Q-SCAD (rqPen), and RBHS+ are reported in Table~\ref{tab:additional-p5000}.
	\par
\end{table}

\begin{table}[!htbp]
	\centering
	\small
	\caption{\small{Comparison of parameter estimation errors
		($\mathrm{L1E}$ and $\mathrm{L2E}$) and prediction errors
		($\mathrm{QPE}$, $\mathrm{MSE}$, and $\mathrm{MAE}$) for additional methods: MCP (conquer), SCAD (conquer), Q-MCP (rqPen), Q-SCAD (rqPen), and RBHS+,
		under four error distributions with $n=100$, $p=1000$,
		and $\tau\in\{0.25,0.50,0.75\}$.
		Entries report the mean (standard deviation) over
		100 simulation replications. Lower values indicate better
		performance. }}
	\label{tab:additional-p1000}
	\fontsize{8}{8.8}\selectfont
	\setlength{\tabcolsep}{5pt}
	\renewcommand{\arraystretch}{0.90}
	\setlength{\aboverulesep}{1pt}
	\setlength{\belowrulesep}{1pt}
	\begin{tabular}{@{}lllrrrrr@{}}
		\toprule
		$\tau$ & Error & Method & \multicolumn{1}{c}{QPE} & \multicolumn{1}{c}{MSE} & \multicolumn{1}{c}{MAE} & \multicolumn{1}{c}{L1E} & \multicolumn{1}{c}{L2E} \\
		\hline
		\multirow[c]{20}{*}{0.25}
		& \multirow[c]{5}{*}{N} & MCP (conquer)  & \regest{0.5125}{0.1738} & \regest{1.8123}{2.0477} & \regest{0.9227}{0.5661} & \regest{3.3545}{2.2889} & \regest{2.4225}{2.7426} \\
		& & SCAD (conquer) & \regest{0.4940}{0.1702} & \regest{1.6260}{1.9788} & \regest{0.8660}{0.5500} & \regest{3.2117}{2.3125} & \regest{2.2723}{2.9058} \\
		& & Q-MCP (rqPen)  & \regest{0.5399}{0.1327} & \regest{1.4725}{1.1953} & \regest{0.9136}{0.3294} & \regest{6.4425}{2.4840} & \regest{1.9751}{1.5991} \\
		& & Q-SCAD (rqPen) & \regest{0.5543}{0.1388} & \regest{1.5311}{1.2290} & \regest{0.9338}{0.3389} & \regest{6.7843}{2.5719} & \regest{2.0293}{1.5949} \\
		& & RBHS+          & \regest{0.3756}{0.0326} & \regest{0.2746}{0.0935} & \regest{0.4125}{0.0729} & \regest{5.1593}{0.5735} & \regest{0.3444}{0.1036} \\
		\cmidrule(lr){2-8}
		& \multirow[c]{5}{*}{T} & MCP (conquer)  & \regest{1.2448}{0.5382} & \regest{10.5635}{11.7302} & \regest{2.3652}{1.1092} & \regest{13.0918}{15.5192} & \regest{12.2563}{11.3181} \\
		& & SCAD (conquer) & \regest{1.3349}{0.5716} & \regest{12.6811}{13.2892} & \regest{2.5848}{1.2338} & \regest{14.0915}{15.2574} & \regest{14.8385}{14.0456} \\
		& & Q-MCP (rqPen)  & \regest{1.0694}{0.3045} & \regest{5.8010}{4.8171} & \regest{1.7917}{0.7186} & \regest{10.9164}{4.2494} & \regest{6.6961}{4.9865} \\
		& & Q-SCAD (rqPen) & \regest{1.0661}{0.2900} & \regest{5.7567}{4.6688} & \regest{1.7848}{0.7033} & \regest{11.0200}{3.9372} & \regest{6.7498}{4.9583} \\
		& & RBHS+          & \regest{0.8450}{0.2700} & \regest{2.8867}{3.4173} & \regest{1.1761}{0.6795} & \regest{10.6507}{4.5549} & \regest{3.5877}{4.3805} \\
		\cmidrule(lr){2-8}
		& \multirow[c]{5}{*}{AL} & MCP (conquer)  & \regest{0.7840}{0.2425} & \regest{4.3023}{3.6358} & \regest{1.5002}{0.7173} & \regest{5.9684}{3.2478} & \regest{5.7868}{4.8571} \\
		& & SCAD (conquer) & \regest{0.7691}{0.2601} & \regest{4.3158}{4.3960} & \regest{1.4775}{0.7741} & \regest{5.8379}{3.2507} & \regest{5.6005}{4.8265} \\
		& & Q-MCP (rqPen)  & \regest{0.7696}{0.1886} & \regest{3.2142}{2.5780} & \regest{1.3499}{0.4826} & \regest{9.0792}{3.1055} & \regest{3.9546}{2.9651} \\
		& & Q-SCAD (rqPen) & \regest{0.7899}{0.2051} & \regest{3.4425}{2.8517} & \regest{1.3837}{0.5339} & \regest{9.2612}{3.0150} & \regest{4.2843}{3.2440} \\
		& & RBHS+          & \regest{0.5209}{0.0670} & \regest{0.6682}{0.4609} & \regest{0.6250}{0.1979} & \regest{7.1915}{1.4861} & \regest{0.7745}{0.5765} \\
		\cmidrule(lr){2-8}
		& \multirow[c]{5}{*}{MN} & MCP (conquer)  & \regest{1.0726}{0.2787} & \regest{7.5191}{4.9677} & \regest{2.0619}{0.7493} & \regest{9.1757}{4.9915} & \regest{9.6313}{5.7905} \\
		& & SCAD (conquer) & \regest{1.1335}{0.3133} & \regest{9.4382}{6.7269} & \regest{2.2796}{0.9251} & \regest{9.5376}{4.5009} & \regest{11.4279}{7.1561} \\
		& & Q-MCP (rqPen)  & \regest{1.0249}{0.2617} & \regest{5.5708}{4.1695} & \regest{1.7637}{0.6662} & \regest{11.1973}{4.5207} & \regest{6.5930}{4.7662} \\
		& & Q-SCAD (rqPen) & \regest{1.0314}{0.2469} & \regest{5.8045}{4.2496} & \regest{1.7981}{0.6648} & \regest{11.5999}{4.2736} & \regest{6.9510}{4.9534} \\
		& & RBHS+          & \regest{0.7616}{0.1933} & \regest{2.3096}{2.9134} & \regest{1.0480}{0.6082} & \regest{10.7645}{5.1515} & \regest{2.7354}{3.1543} \\
		\hline
		\multirow[c]{20}{*}{0.50}
		& \multirow[c]{5}{*}{N} & MCP (conquer)  & \regest{0.5428}{0.1583} & \regest{0.9515}{1.2072} & \regest{0.6496}{0.4398} & \regest{2.2701}{1.5197} & \regest{1.2561}{1.5171} \\
		& & SCAD (conquer) & \regest{0.5056}{0.1251} & \regest{0.6869}{0.8997} & \regest{0.5507}{0.3734} & \regest{1.9301}{1.2240} & \regest{0.8955}{1.1855} \\
		& & Q-MCP (rqPen)  & \regest{0.5498}{0.0970} & \regest{0.9306}{0.6676} & \regest{0.7323}{0.2401} & \regest{5.5786}{2.0770} & \regest{1.1117}{0.7765} \\
		& & Q-SCAD (rqPen) & \regest{0.5528}{0.1024} & \regest{0.9672}{0.8357} & \regest{0.7441}{0.2465} & \regest{6.0668}{2.0075} & \regest{1.1332}{0.8891} \\
		& & RBHS+          & \regest{0.4496}{0.0328} & \regest{0.2602}{0.0943} & \regest{0.4016}{0.0756} & \regest{4.8890}{0.6074} & \regest{0.2726}{0.0957} \\
		\cmidrule(lr){2-8}
		& \multirow[c]{5}{*}{T} & MCP (conquer)  & \regest{1.4652}{0.5701} & \regest{10.7404}{13.8748} & \regest{2.3002}{1.2561} & \regest{13.9465}{16.5699} & \regest{11.2183}{14.2659} \\
		& & SCAD (conquer) & \regest{1.4795}{0.5819} & \regest{11.0792}{13.0683} & \regest{2.3148}{1.3010} & \regest{13.1443}{15.3481} & \regest{11.1291}{13.0435} \\
		& & Q-MCP (rqPen)  & \regest{1.0051}{0.2301} & \regest{2.7262}{2.3793} & \regest{1.2346}{0.4850} & \regest{8.8601}{3.9268} & \regest{3.1278}{2.3017} \\
		& & Q-SCAD (rqPen) & \regest{0.9964}{0.2239} & \regest{2.6248}{2.2531} & \regest{1.2103}{0.4840} & \regest{9.0502}{3.9622} & \regest{3.0450}{2.2856} \\
		& & RBHS+          & \regest{0.8832}{0.2423} & \regest{1.5876}{2.2765} & \regest{0.8495}{0.5386} & \regest{7.0561}{2.7708} & \regest{1.8265}{2.4703} \\
		\cmidrule(lr){2-8}
		& \multirow[c]{5}{*}{AL} & MCP (conquer)  & \regest{0.7921}{0.2243} & \regest{2.3490}{2.2930} & \regest{1.0741}{0.5989} & \regest{3.7394}{2.2166} & \regest{2.9279}{2.7457} \\
		& & SCAD (conquer) & \regest{0.7777}{0.2634} & \regest{2.2389}{3.2961} & \regest{1.0228}{0.6378} & \regest{3.5551}{2.2730} & \regest{2.6709}{2.9854} \\
		& & Q-MCP (rqPen)  & \regest{0.7354}{0.1325} & \regest{1.6469}{1.2328} & \regest{0.9715}{0.3396} & \regest{6.9133}{2.5097} & \regest{1.9703}{1.4017} \\
		& & Q-SCAD (rqPen) & \regest{0.7342}{0.1283} & \regest{1.6022}{1.1365} & \regest{0.9589}{0.3251} & \regest{7.2681}{2.5647} & \regest{1.9192}{1.2978} \\
		& & RBHS+          & \regest{0.6008}{0.0830} & \regest{0.5354}{0.4909} & \regest{0.5474}{0.2115} & \regest{6.1085}{1.6266} & \regest{0.6223}{0.6843} \\
		\cmidrule(lr){2-8}
		& \multirow[c]{5}{*}{MN} & MCP (conquer)  & \regest{1.1854}{0.3082} & \regest{5.9302}{4.3632} & \regest{1.7974}{0.7615} & \regest{7.9124}{6.0940} & \regest{6.6646}{4.3623} \\
		& & SCAD (conquer) & \regest{1.2493}{0.3751} & \regest{7.2535}{6.1788} & \regest{1.9588}{0.9162} & \regest{8.5089}{6.1389} & \regest{7.7695}{5.4229} \\
		& & Q-MCP (rqPen)  & \regest{0.9186}{0.1817} & \regest{2.3481}{2.3488} & \regest{1.1316}{0.4728} & \regest{8.0141}{3.8151} & \regest{2.7760}{2.3101} \\
		& & Q-SCAD (rqPen) & \regest{0.9204}{0.1783} & \regest{2.3321}{2.1140} & \regest{1.1355}{0.4467} & \regest{8.5122}{3.7330} & \regest{2.7784}{2.2072} \\
		& & RBHS+          & \regest{0.7793}{0.1645} & \regest{1.1343}{1.9112} & \regest{0.7010}{0.4757} & \regest{6.6707}{3.5277} & \regest{1.3804}{2.0711} \\
		\hline
		\multirow[c]{20}{*}{0.75}
		& \multirow[c]{5}{*}{N} & MCP (conquer)  & \regest{0.5120}{0.1917} & \regest{1.8348}{2.4217} & \regest{0.9010}{0.6054} & \regest{3.2910}{2.3120} & \regest{2.3648}{2.7147} \\
		& & SCAD (conquer) & \regest{0.4748}{0.1610} & \regest{1.4129}{1.8412} & \regest{0.7944}{0.5271} & \regest{2.8846}{2.0055} & \regest{1.8632}{2.2670} \\
		& & Q-MCP (rqPen)  & \regest{0.5410}{0.1401} & \regest{1.5723}{1.5086} & \regest{0.9315}{0.3744} & \regest{6.2864}{2.3832} & \regest{1.9892}{1.7167} \\
		& & Q-SCAD (rqPen) & \regest{0.5383}{0.1279} & \regest{1.5381}{1.3554} & \regest{0.9267}{0.3538} & \regest{6.3858}{2.2799} & \regest{1.9518}{1.6341} \\
		& & RBHS+          & \regest{0.3773}{0.0409} & \regest{0.2799}{0.1126} & \regest{0.4168}{0.0826} & \regest{5.1479}{0.6085} & \regest{0.3431}{0.1281} \\
		\cmidrule(lr){2-8}
		& \multirow[c]{5}{*}{T} & MCP (conquer)  & \regest{1.2775}{0.5127} & \regest{11.2240}{11.7757} & \regest{2.4531}{1.1231} & \regest{14.7393}{15.6037} & \regest{12.6892}{11.3699} \\
		& & SCAD (conquer) & \regest{1.3059}{0.4834} & \regest{12.2990}{11.7531} & \regest{2.5671}{1.1453} & \regest{13.8714}{14.4058} & \regest{14.0159}{11.6226} \\
		& & Q-MCP (rqPen)  & \regest{1.0686}{0.3254} & \regest{6.5768}{6.4788} & \regest{1.8623}{0.8526} & \regest{11.0715}{4.5125} & \regest{7.6068}{6.5737} \\
		& & Q-SCAD (rqPen) & \regest{1.0814}{0.3237} & \regest{6.7691}{6.4995} & \regest{1.8954}{0.8577} & \regest{11.3435}{4.5561} & \regest{7.7584}{6.4768} \\
		& & RBHS+          & \regest{0.8484}{0.2677} & \regest{3.1316}{3.9109} & \regest{1.2160}{0.7242} & \regest{11.3392}{5.3262} & \regest{3.9175}{4.9294} \\
		\cmidrule(lr){2-8}
		& \multirow[c]{5}{*}{AL} & MCP (conquer)  & \regest{0.7710}{0.2204} & \regest{4.2053}{3.4681} & \regest{1.5100}{0.6609} & \regest{5.8175}{2.9193} & \regest{5.5660}{4.3429} \\
		& & SCAD (conquer) & \regest{0.7609}{0.2355} & \regest{4.2253}{4.3368} & \regest{1.4854}{0.7045} & \regest{5.7509}{3.1136} & \regest{5.5241}{5.2526} \\
		& & Q-MCP (rqPen)  & \regest{0.7677}{0.1814} & \regest{3.1843}{2.4455} & \regest{1.3469}{0.4809} & \regest{8.9662}{2.9756} & \regest{3.9221}{2.9610} \\
		& & Q-SCAD (rqPen) & \regest{0.7813}{0.2152} & \regest{3.3602}{3.0882} & \regest{1.3629}{0.5539} & \regest{9.4419}{3.4450} & \regest{4.0379}{3.1068} \\
		& & RBHS+          & \regest{0.5202}{0.0827} & \regest{0.6449}{0.4806} & \regest{0.6132}{0.2010} & \regest{7.1526}{1.6096} & \regest{0.7413}{0.6322} \\
		\cmidrule(lr){2-8}
		& \multirow[c]{5}{*}{MN} & MCP (conquer)  & \regest{1.0772}{0.2714} & \regest{7.5319}{4.6685} & \regest{2.0817}{0.6962} & \regest{10.0648}{6.0442} & \regest{9.7117}{5.5229} \\
		& & SCAD (conquer) & \regest{1.1014}{0.3086} & \regest{8.7490}{6.1311} & \regest{2.1897}{0.8666} & \regest{9.8629}{5.3576} & \regest{10.7738}{7.0722} \\
		& & Q-MCP (rqPen)  & \regest{0.9925}{0.2107} & \regest{5.5414}{3.7341} & \regest{1.7841}{0.6094} & \regest{10.7282}{3.5464} & \regest{6.7178}{4.8679} \\
		& & Q-SCAD (rqPen) & \regest{1.0071}{0.2216} & \regest{5.7598}{3.8964} & \regest{1.8132}{0.6260} & \regest{11.1993}{3.9675} & \regest{6.9647}{4.8170} \\
		& & RBHS+          & \regest{0.7750}{0.1951} & \regest{2.7053}{2.8600} & \regest{1.1629}{0.6197} & \regest{11.7487}{5.2458} & \regest{3.2259}{3.3168} \\
		\bottomrule
	\end{tabular}
	\par\vspace{5pt}
\end{table}

\clearpage
\begin{table}[!htbp]
	\small
	\centering
	\caption{\small{Comparison of parameter estimation errors
		($\mathrm{L1E}$ and $\mathrm{L2E}$) and prediction errors
		($\mathrm{QPE}$, $\mathrm{MSE}$, and $\mathrm{MAE}$) for additional methods: MCP (conquer), SCAD (conquer), Q-MCP (rqPen), Q-SCAD (rqPen), and RBHS+,
		under four error distributions with $n=100$, $p=2000$,
		and $\tau\in\{0.25,0.50,0.75\}$.
		Entries report the mean (standard deviation) over
		100 simulation replications. Lower values indicate better
		performance. }}
	\label{tab:additional-p2000}
	\fontsize{8}{8.8}\selectfont
	\setlength{\tabcolsep}{5pt}
	\renewcommand{\arraystretch}{0.90}
	\setlength{\aboverulesep}{1pt}
	\setlength{\belowrulesep}{1pt}
	\begin{tabular}{@{}lllrrrrr@{}}
		\toprule
		$\tau$ & Error & Method & \multicolumn{1}{c}{QPE} & \multicolumn{1}{c}{MSE} & \multicolumn{1}{c}{MAE} & \multicolumn{1}{c}{L1E} & \multicolumn{1}{c}{L2E} \\
		\hline
		\multirow[c]{20}{*}{0.25}
		& \multirow[c]{5}{*}{N} & MCP (conquer)  & \regest{0.6595}{0.2573} & \regest{3.7793}{4.0622} & \regest{1.3693}{0.7631} & \regest{5.0553}{3.0474} & \regest{4.5847}{4.3216} \\
		& & SCAD (conquer) & \regest{0.6359}{0.2999} & \regest{3.8027}{5.2395} & \regest{1.2977}{0.8819} & \regest{4.8537}{3.6227} & \regest{4.6542}{5.6893} \\
		& & Q-MCP (rqPen)  & \regest{0.6358}{0.2044} & \regest{2.6544}{3.0352} & \regest{1.1702}{0.5620} & \regest{7.6481}{3.1606} & \regest{3.2618}{3.5798} \\
		& & Q-SCAD (rqPen) & \regest{0.6347}{0.2014} & \regest{2.5455}{2.8933} & \regest{1.1432}{0.5519} & \regest{7.8230}{3.2942} & \regest{3.1941}{3.3857} \\
		& & RBHS+          & \regest{0.3775}{0.0417} & \regest{0.2391}{0.1036} & \regest{0.3839}{0.0819} & \regest{5.2747}{0.6135} & \regest{0.3236}{0.1469} \\
		\cmidrule(lr){2-8}
		& \multirow[c]{5}{*}{T} & MCP (conquer)  & \regest{1.3332}{0.4798} & \regest{11.8266}{9.3133} & \regest{2.5766}{0.9978} & \regest{14.3806}{11.2760} & \regest{12.9552}{9.2423} \\
		& & SCAD (conquer) & \regest{1.3777}{0.4495} & \regest{13.4264}{9.0923} & \regest{2.7617}{1.0190} & \regest{14.1763}{10.2590} & \regest{15.1604}{9.0622} \\
		& & Q-MCP (rqPen)  & \regest{1.2474}{0.3142} & \regest{9.1953}{6.1900} & \regest{2.2885}{0.7501} & \regest{13.5242}{4.7899} & \regest{10.3720}{6.7139} \\
		& & Q-SCAD (rqPen) & \regest{1.2635}{0.3114} & \regest{9.3522}{5.9428} & \regest{2.3198}{0.7328} & \regest{13.8258}{4.6408} & \regest{10.7196}{6.6450} \\
		& & RBHS+          & \regest{0.9549}{0.3059} & \regest{4.6310}{5.2194} & \regest{1.5241}{0.8164} & \regest{14.0388}{6.3617} & \regest{5.7599}{6.0539} \\
		\cmidrule(lr){2-8}
		& \multirow[c]{5}{*}{AL} & MCP (conquer)  & \regest{0.8480}{0.2726} & \regest{5.6441}{4.7528} & \regest{1.7178}{0.8088} & \regest{6.8374}{3.4503} & \regest{7.0460}{5.4035} \\
		& & SCAD (conquer) & \regest{0.9194}{0.3414} & \regest{7.3437}{6.7887} & \regest{1.9501}{0.9654} & \regest{7.7297}{3.9585} & \regest{8.6573}{6.6323} \\
		& & Q-MCP (rqPen)  & \regest{0.8819}{0.2312} & \regest{4.8401}{3.9298} & \regest{1.6412}{0.6235} & \regest{10.4362}{3.5808} & \regest{5.6256}{3.9276} \\
		& & Q-SCAD (rqPen) & \regest{0.9011}{0.2367} & \regest{4.9840}{3.9646} & \regest{1.6638}{0.6262} & \regest{10.9375}{3.6410} & \regest{5.7968}{4.1716} \\
		& & RBHS+          & \regest{0.5456}{0.1563} & \regest{1.0208}{1.8064} & \regest{0.6906}{0.4162} & \regest{8.0829}{2.8911} & \regest{1.2399}{2.2096} \\
		\cmidrule(lr){2-8}
		& \multirow[c]{5}{*}{MN} & MCP (conquer)  & \regest{1.1674}{0.3026} & \regest{9.2882}{5.6464} & \regest{2.3077}{0.7717} & \regest{10.5090}{4.8142} & \regest{11.0110}{5.8874} \\
		& & SCAD (conquer) & \regest{1.2509}{0.3106} & \regest{11.1581}{6.4463} & \regest{2.5550}{0.7761} & \regest{11.1947}{4.4597} & \regest{13.3592}{6.8124} \\
		& & Q-MCP (rqPen)  & \regest{1.1810}{0.2846} & \regest{8.5232}{5.9277} & \regest{2.2065}{0.7855} & \regest{13.3575}{4.0473} & \regest{9.8481}{6.3546} \\
		& & Q-SCAD (rqPen) & \regest{1.2060}{0.3068} & \regest{9.0785}{6.3449} & \regest{2.2698}{0.8328} & \regest{13.5691}{4.3098} & \regest{10.3615}{6.5189} \\
		& & RBHS+          & \regest{0.8718}{0.2851} & \regest{3.6302}{3.6639} & \regest{1.3500}{0.7301} & \regest{13.4857}{5.9724} & \regest{4.4344}{4.2893} \\
		\hline
		\multirow[c]{20}{*}{0.50}
		& \multirow[c]{5}{*}{N} & MCP (conquer)  & \regest{0.5777}{0.1772} & \regest{1.2026}{1.5536} & \regest{0.7346}{0.4829} & \regest{2.5265}{1.6772} & \regest{1.5396}{1.8132} \\
		& & SCAD (conquer) & \regest{0.5906}{0.2553} & \regest{1.4582}{3.1741} & \regest{0.7553}{0.6208} & \regest{2.5805}{1.9462} & \regest{1.6488}{2.3854} \\
		& & Q-MCP (rqPen)  & \regest{0.5860}{0.1125} & \regest{1.2166}{0.8741} & \regest{0.8376}{0.2862} & \regest{6.6219}{2.2267} & \regest{1.4582}{1.1698} \\
		& & Q-SCAD (rqPen) & \regest{0.5956}{0.1150} & \regest{1.2878}{0.9242} & \regest{0.8605}{0.2925} & \regest{7.1044}{2.3247} & \regest{1.5515}{1.2327} \\
		& & RBHS+          & \regest{0.4482}{0.0413} & \regest{0.2287}{0.1395} & \regest{0.3714}{0.0945} & \regest{5.0237}{0.6799} & \regest{0.2489}{0.1557} \\
		\cmidrule(lr){2-8}
		& \multirow[c]{5}{*}{T} & MCP (conquer)  & \regest{1.4907}{0.4669} & \regest{10.6458}{8.2180} & \regest{2.4096}{1.0275} & \regest{14.9595}{12.7633} & \regest{10.6286}{7.3064} \\
		& & SCAD (conquer) & \regest{1.5176}{0.5049} & \regest{11.4630}{9.4316} & \regest{2.4630}{1.1371} & \regest{15.0885}{12.7151} & \regest{11.2857}{8.1532} \\
		& & Q-MCP (rqPen)  & \regest{1.1195}{0.2917} & \regest{4.3021}{4.0646} & \regest{1.5399}{0.6269} & \regest{11.1523}{3.9042} & \regest{4.7901}{3.6926} \\
		& & Q-SCAD (rqPen) & \regest{1.1046}{0.2632} & \regest{4.0766}{3.4797} & \regest{1.5170}{0.5635} & \regest{11.6457}{3.6558} & \regest{4.6692}{3.3086} \\
		& & RBHS+          & \regest{0.9881}{0.2842} & \regest{2.6785}{3.1193} & \regest{1.1501}{0.6445} & \regest{9.3555}{3.6933} & \regest{3.2522}{3.5013} \\
		\cmidrule(lr){2-8}
		& \multirow[c]{5}{*}{AL} & MCP (conquer)  & \regest{0.9251}{0.2605} & \regest{3.8776}{3.3519} & \regest{1.4344}{0.6465} & \regest{5.5109}{3.6078} & \regest{4.5288}{3.3833} \\
		& & SCAD (conquer) & \regest{0.8862}{0.3216} & \regest{3.6274}{4.5864} & \regest{1.3256}{0.7661} & \regest{4.6636}{2.7694} & \regest{4.0538}{3.8798} \\
		& & Q-MCP (rqPen)  & \regest{0.8152}{0.1754} & \regest{2.5393}{1.9780} & \regest{1.2001}{0.4308} & \regest{9.3131}{3.1473} & \regest{3.0586}{2.2983} \\
		& & Q-SCAD (rqPen) & \regest{0.8325}{0.1862} & \regest{2.7046}{2.0649} & \regest{1.2383}{0.4463} & \regest{10.0607}{3.5734} & \regest{3.2442}{2.2784} \\
		& & RBHS+          & \regest{0.6023}{0.1099} & \regest{0.6331}{0.6918} & \regest{0.5758}{0.2733} & \regest{6.7240}{2.2020} & \regest{0.7550}{0.9331} \\
		\cmidrule(lr){2-8}
		& \multirow[c]{5}{*}{MN} & MCP (conquer)  & \regest{1.3035}{0.3069} & \regest{7.4159}{4.3026} & \regest{2.0648}{0.7180} & \regest{11.0177}{7.4190} & \regest{8.0528}{4.2128} \\
		& & SCAD (conquer) & \regest{1.3519}{0.3514} & \regest{8.4149}{5.5593} & \regest{2.1793}{0.8311} & \regest{10.2756}{6.7477} & \regest{8.7069}{5.0236} \\
		& & Q-MCP (rqPen)  & \regest{1.0346}{0.2390} & \regest{3.6131}{2.7931} & \regest{1.4144}{0.5446} & \regest{10.8651}{4.3393} & \regest{4.1246}{3.1105} \\
		& & Q-SCAD (rqPen) & \regest{1.0493}{0.2460} & \regest{3.7553}{3.0018} & \regest{1.4431}{0.5574} & \regest{11.4146}{4.1590} & \regest{4.4201}{3.6594} \\
		& & RBHS+          & \regest{0.8644}{0.2580} & \regest{1.9033}{2.6943} & \regest{0.9061}{0.6366} & \regest{8.4469}{4.9193} & \regest{2.3937}{3.3937} \\
		\hline
		\multirow[c]{20}{*}{0.75}
		& \multirow[c]{5}{*}{N} & MCP (conquer)  & \regest{0.6773}{0.2519} & \regest{4.0903}{3.8421} & \regest{1.4535}{0.7492} & \regest{5.4282}{3.0355} & \regest{5.1960}{4.3863} \\
		& & SCAD (conquer) & \regest{0.6621}{0.2838} & \regest{4.0342}{4.7134} & \regest{1.3850}{0.8260} & \regest{5.1076}{3.4143} & \regest{4.8996}{5.3262} \\
		& & Q-MCP (rqPen)  & \regest{0.6363}{0.1925} & \regest{2.6877}{2.6581} & \regest{1.2077}{0.5295} & \regest{7.8364}{3.1007} & \regest{3.3108}{3.2817} \\
		& & Q-SCAD (rqPen) & \regest{0.6436}{0.2105} & \regest{2.7873}{3.4759} & \regest{1.2040}{0.5833} & \regest{8.0943}{3.1071} & \regest{3.3197}{3.4005} \\
		& & RBHS+          & \regest{0.3741}{0.0378} & \regest{0.2457}{0.1266} & \regest{0.3871}{0.0912} & \regest{5.3560}{0.6258} & \regest{0.3344}{0.1472} \\
		\cmidrule(lr){2-8}
		& \multirow[c]{5}{*}{T} & MCP (conquer)  & \regest{1.2880}{0.4832} & \regest{10.8002}{10.1636} & \regest{2.4333}{1.0513} & \regest{13.4232}{11.2279} & \regest{11.9717}{8.9167} \\
		& & SCAD (conquer) & \regest{1.4003}{0.3885} & \regest{13.8807}{7.9842} & \regest{2.8605}{0.8866} & \regest{14.2885}{10.2829} & \regest{15.4067}{7.6586} \\
		& & Q-MCP (rqPen)  & \regest{1.2087}{0.3151} & \regest{9.1188}{6.6015} & \regest{2.2602}{0.8593} & \regest{12.8135}{4.2973} & \regest{10.3582}{7.2876} \\
		& & Q-SCAD (rqPen) & \regest{1.2209}{0.3053} & \regest{9.1721}{6.6585} & \regest{2.2794}{0.8460} & \regest{13.1881}{4.2518} & \regest{10.4589}{7.2593} \\
		& & RBHS+          & \regest{0.9204}{0.2857} & \regest{4.2045}{4.7167} & \regest{1.4442}{0.7740} & \regest{13.5297}{6.2509} & \regest{5.1437}{5.2260} \\
		\cmidrule(lr){2-8}
		& \multirow[c]{5}{*}{AL} & MCP (conquer)  & \regest{0.8757}{0.2344} & \regest{6.0449}{4.0429} & \regest{1.8562}{0.6722} & \regest{7.5540}{3.1954} & \regest{7.6130}{4.6086} \\
		& & SCAD (conquer) & \regest{0.9178}{0.3074} & \regest{7.2929}{6.1018} & \regest{1.9741}{0.8856} & \regest{7.9468}{3.8146} & \regest{9.0299}{6.8186} \\
		& & Q-MCP (rqPen)  & \regest{0.8876}{0.2441} & \regest{5.4286}{4.5421} & \regest{1.7332}{0.6698} & \regest{10.7552}{3.6730} & \regest{6.3459}{5.3115} \\
		& & Q-SCAD (rqPen) & \regest{0.8922}{0.2432} & \regest{5.5221}{4.7608} & \regest{1.7378}{0.7053} & \regest{10.8209}{3.6767} & \regest{6.4093}{5.5770} \\
		& & RBHS+          & \regest{0.5445}{0.1353} & \regest{0.9732}{1.2658} & \regest{0.7051}{0.3602} & \regest{8.2177}{2.9988} & \regest{1.2065}{1.7047} \\
		\cmidrule(lr){2-8}
		& \multirow[c]{5}{*}{MN} & MCP (conquer)  & \regest{1.1623}{0.2770} & \regest{9.1306}{5.1736} & \regest{2.3016}{0.7400} & \regest{10.3899}{4.5967} & \regest{10.8565}{5.4991} \\
		& & SCAD (conquer) & \regest{1.2558}{0.3152} & \regest{12.1596}{7.1098} & \regest{2.6373}{0.9058} & \regest{11.3056}{4.1727} & \regest{15.1201}{8.6196} \\
		& & Q-MCP (rqPen)  & \regest{1.1720}{0.2605} & \regest{8.8327}{5.6141} & \regest{2.2462}{0.7661} & \regest{13.4537}{4.6163} & \regest{10.2968}{6.9514} \\
		& & Q-SCAD (rqPen) & \regest{1.1869}{0.2642} & \regest{9.1551}{5.9643} & \regest{2.2932}{0.7844} & \regest{13.5980}{4.6594} & \regest{10.6860}{7.3570} \\
		& & RBHS+          & \regest{0.8590}{0.3049} & \regest{3.6557}{4.6936} & \regest{1.3213}{0.7842} & \regest{13.4363}{8.0816} & \regest{4.4286}{5.6078} \\
		\bottomrule
	\end{tabular}
	\par
\end{table}

\begin{table}[!htbp]
	\centering
	\small
	\caption{\small{Comparison of parameter estimation errors
		($\mathrm{L1E}$ and $\mathrm{L2E}$) and prediction errors
		($\mathrm{QPE}$, $\mathrm{MSE}$, and $\mathrm{MAE}$) for additional methods: MCP (conquer), SCAD (conquer), Q-MCP (rqPen), Q-SCAD (rqPen), and RBHS+,
		under four error distributions with $n=100$, $p=5000$,
		and $\tau\in\{0.25,0.50,0.75\}$.
		Entries report the mean (standard deviation) over
		100 simulation replications. Lower values indicate better
		performance. }}
	\label{tab:additional-p5000}
	\fontsize{8}{8.8}\selectfont
	\setlength{\tabcolsep}{4pt}
	\renewcommand{\arraystretch}{0.90}
	\setlength{\aboverulesep}{1pt}
	\setlength{\belowrulesep}{1pt}
	\begin{tabular}{@{}lllrrrrr@{}}
		\toprule
		$\tau$ & Error & Method & \multicolumn{1}{c}{QPE} & \multicolumn{1}{c}{MSE} & \multicolumn{1}{c}{MAE} & \multicolumn{1}{c}{L1E} & \multicolumn{1}{c}{L2E} \\
		\hline
		\multirow[c]{20}{*}{0.25}
		& \multirow[c]{5}{*}{N} & MCP (conquer)  & \regest{0.7236}{0.2885} & \regest{4.7172}{4.3573} & \regest{1.5321}{0.8114} & \regest{5.9127}{3.4805} & \regest{5.7393}{4.7379} \\
		& & SCAD (conquer) & \regest{0.6820}{0.3040} & \regest{4.2783}{4.9977} & \regest{1.4266}{0.8588} & \regest{5.4474}{3.5590} & \regest{5.1965}{5.1500} \\
		& & Q-MCP (rqPen)  & \regest{0.8805}{0.3115} & \regest{5.9605}{5.7720} & \regest{1.7679}{0.8145} & \regest{11.0579}{3.6050} & \regest{6.3187}{5.1086} \\
		& & Q-SCAD (rqPen) & \regest{0.8944}{0.3258} & \regest{6.1888}{5.8467} & \regest{1.8029}{0.8351} & \regest{11.3581}{3.9441} & \regest{6.7614}{5.4486} \\
		& & RBHS+          & \regest{1.8264}{3.4168} & \regest{87.1650}{367.5948} & \regest{3.5413}{6.6402} & \regest{53.2513}{115.5834} & \regest{86.3218}{362.1969} \\
		\cmidrule(lr){2-8}
		& \multirow[c]{5}{*}{T} & MCP (conquer)  & \regest{1.4876}{0.3975} & \regest{14.3249}{8.3634} & \regest{2.9291}{0.8118} & \regest{16.1281}{9.1300} & \regest{15.3546}{7.4722} \\
		& & SCAD (conquer) & \regest{1.5021}{0.3875} & \regest{15.6105}{7.1893} & \regest{3.0720}{0.8096} & \regest{15.5942}{7.6802} & \regest{17.5580}{7.1728} \\
		& & Q-MCP (rqPen)  & \regest{1.4884}{0.3026} & \regest{14.9345}{7.9373} & \regest{2.9787}{0.8295} & \regest{15.2843}{3.5164} & \regest{15.9727}{8.2536} \\
		& & Q-SCAD (rqPen) & \regest{1.5085}{0.3058} & \regest{15.5507}{8.2216} & \regest{3.0437}{0.8620} & \regest{15.4304}{3.5086} & \regest{16.5095}{8.4619} \\
		& & RBHS+          & \regest{2.5370}{4.9108} & \regest{195.4943}{1091.2716} & \regest{4.9899}{10.1619} & \regest{62.6488}{143.1008} & \regest{160.0530}{825.3049} \\
		\cmidrule(lr){2-8}
		& \multirow[c]{5}{*}{AL} & MCP (conquer)  & \regest{0.9632}{0.3192} & \regest{7.6837}{5.6595} & \regest{2.0488}{0.8616} & \regest{8.3772}{3.9252} & \regest{9.4270}{6.2819} \\
		& & SCAD (conquer) & \regest{0.9578}{0.3142} & \regest{7.8559}{6.2510} & \regest{2.0700}{0.8586} & \regest{8.3679}{3.8155} & \regest{9.7158}{6.9433} \\
		& & Q-MCP (rqPen)  & \regest{1.1049}{0.3359} & \regest{8.8693}{6.8450} & \regest{2.2145}{0.8531} & \regest{12.7701}{3.7146} & \regest{9.4362}{6.3824} \\
		& & Q-SCAD (rqPen) & \regest{1.1396}{0.3308} & \regest{9.3724}{7.0468} & \regest{2.2967}{0.8721} & \regest{13.1656}{3.8876} & \regest{10.0601}{6.9326} \\
		& & RBHS+          & \regest{1.6450}{3.3533} & \regest{72.7735}{427.0004} & \regest{3.1482}{6.2960} & \regest{44.2784}{98.4386} & \regest{85.0253}{500.6724} \\
		\cmidrule(lr){2-8}
		& \multirow[c]{5}{*}{MN} & MCP (conquer)  & \regest{1.3050}{0.3584} & \regest{11.9094}{6.1278} & \regest{2.6454}{0.7971} & \regest{12.0890}{5.1896} & \regest{13.7689}{6.5978} \\
		& & SCAD (conquer) & \regest{1.3738}{0.3818} & \regest{14.1692}{7.7989} & \regest{2.8604}{0.9015} & \regest{12.7000}{5.0311} & \regest{15.9799}{7.8015} \\
		& & Q-MCP (rqPen)  & \regest{1.4747}{0.3539} & \regest{15.6992}{8.9353} & \regest{3.0376}{0.9469} & \regest{15.4465}{3.6497} & \regest{16.2520}{8.4540} \\
		& & Q-SCAD (rqPen) & \regest{1.4930}{0.3428} & \regest{16.0707}{9.1586} & \regest{3.0765}{0.9550} & \regest{15.6612}{3.2388} & \regest{16.4631}{8.7242} \\
		& & RBHS+          & \regest{2.0239}{2.8685} & \regest{68.7956}{297.9490} & \regest{3.8962}{5.3716} & \regest{51.7190}{99.2616} & \regest{73.6747}{306.4391} \\
		\hline
		\multirow[c]{20}{*}{0.50}
		& \multirow[c]{5}{*}{N} & MCP (conquer)  & \regest{0.7572}{0.3033} & \regest{3.0767}{3.5170} & \regest{1.1997}{0.7287} & \regest{4.3074}{2.8677} & \regest{3.5603}{3.4862} \\
		& & SCAD (conquer) & \regest{0.6714}{0.2295} & \regest{2.0819}{2.3107} & \regest{1.0057}{0.5722} & \regest{3.4302}{1.9763} & \regest{2.5533}{2.4349} \\
		& & Q-MCP (rqPen)  & \regest{0.7210}{0.2253} & \regest{2.5255}{2.8091} & \regest{1.1721}{0.5121} & \regest{9.1151}{4.0598} & \regest{2.8058}{2.6479} \\
		& & Q-SCAD (rqPen) & \regest{0.7377}{0.2329} & \regest{2.7211}{3.2086} & \regest{1.2114}{0.5323} & \regest{9.4528}{3.7157} & \regest{2.9933}{2.6778} \\
		& & RBHS+          & \regest{1.0947}{3.6223} & \regest{83.7111}{780.5217} & \regest{1.8503}{7.3088} & \regest{25.2396}{104.1773} & \regest{80.8637}{745.2792} \\
		\cmidrule(lr){2-8}
		& \multirow[c]{5}{*}{T} & MCP (conquer)  & \regest{1.6233}{0.4545} & \regest{12.7806}{8.1302} & \regest{2.7092}{0.9798} & \regest{18.9337}{14.2871} & \regest{12.7477}{6.7142} \\
		& & SCAD (conquer) & \regest{1.6979}{0.4618} & \regest{14.2908}{8.5948} & \regest{2.8648}{1.0131} & \regest{18.0256}{12.7442} & \regest{13.5184}{6.7333} \\
		& & Q-MCP (rqPen)  & \regest{1.3407}{0.3108} & \regest{7.3148}{4.6496} & \regest{2.0706}{0.6493} & \regest{14.7987}{4.2778} & \regest{7.5468}{3.9649} \\
		& & Q-SCAD (rqPen) & \regest{1.3482}{0.2954} & \regest{7.4270}{4.2641} & \regest{2.0930}{0.6122} & \regest{15.6123}{4.2534} & \regest{7.7505}{3.8510} \\
		& & RBHS+          & \regest{1.5566}{0.7539} & \regest{13.6248}{26.9015} & \regest{2.5114}{1.5739} & \regest{26.3101}{30.6122} & \regest{15.3716}{31.6005} \\
		\cmidrule(lr){2-8}
		& \multirow[c]{5}{*}{AL} & MCP (conquer)  & \regest{0.9710}{0.3521} & \regest{4.7612}{4.6237} & \regest{1.5426}{0.8258} & \regest{5.8030}{3.8216} & \regest{5.2192}{4.3650} \\
		& & SCAD (conquer) & \regest{1.0250}{0.3957} & \regest{5.7456}{6.2150} & \regest{1.6809}{0.9328} & \regest{6.1154}{3.6936} & \regest{6.0401}{5.1078} \\
		& & Q-MCP (rqPen)  & \regest{0.9540}{0.2683} & \regest{4.3068}{3.7175} & \regest{1.5429}{0.6277} & \regest{11.7835}{4.1507} & \regest{4.6452}{3.4887} \\
		& & Q-SCAD (rqPen) & \regest{0.9496}{0.2526} & \regest{4.2005}{3.4486} & \regest{1.5365}{0.5834} & \regest{11.7922}{3.9345} & \regest{4.6572}{3.3012} \\
		& & RBHS+          & \regest{1.0692}{1.0262} & \regest{11.5014}{51.3851} & \regest{1.7160}{2.0999} & \regest{22.0432}{40.5083} & \regest{12.9137}{51.1144} \\
		\cmidrule(lr){2-8}
		& \multirow[c]{5}{*}{MN} & MCP (conquer)  & \regest{1.4563}{0.3752} & \regest{10.1354}{5.8566} & \regest{2.4105}{0.8114} & \regest{13.5354}{7.5981} & \regest{10.1643}{4.6913} \\
		& & SCAD (conquer) & \regest{1.5090}{0.4266} & \regest{11.2505}{6.9785} & \regest{2.5179}{0.9188} & \regest{12.4851}{6.8845} & \regest{10.8220}{5.5417} \\
		& & Q-MCP (rqPen)  & \regest{1.2472}{0.3191} & \regest{6.7614}{4.7104} & \regest{1.9691}{0.6817} & \regest{14.3661}{4.6245} & \regest{7.0828}{4.1970} \\
		& & Q-SCAD (rqPen) & \regest{1.2680}{0.3264} & \regest{7.1059}{4.8669} & \regest{2.0221}{0.7073} & \regest{15.1066}{4.7873} & \regest{7.4823}{4.2308} \\
		& & RBHS+          & \regest{1.8000}{2.0123} & \regest{40.1274}{148.0801} & \regest{3.0886}{4.0750} & \regest{39.2658}{76.2789} & \regest{42.6908}{165.9144} \\
		\hline
		\multirow[c]{20}{*}{0.75}
		& \multirow[c]{5}{*}{N} & MCP (conquer)  & \regest{0.7052}{0.2462} & \regest{4.3926}{3.7888} & \regest{1.5294}{0.7014} & \regest{5.9861}{3.2551} & \regest{5.7770}{4.8725} \\
		& & SCAD (conquer) & \regest{0.6876}{0.2714} & \regest{4.2338}{4.3973} & \regest{1.4544}{0.7945} & \regest{5.6279}{3.4400} & \regest{5.5099}{5.4062} \\
		& & Q-MCP (rqPen)  & \regest{0.8402}{0.3086} & \regest{5.8665}{6.3093} & \regest{1.7410}{0.8556} & \regest{10.4969}{3.6953} & \regest{6.5825}{6.4409} \\
		& & Q-SCAD (rqPen) & \regest{0.8715}{0.3157} & \regest{6.3666}{6.3754} & \regest{1.8232}{0.8782} & \regest{11.0990}{3.7877} & \regest{7.2600}{6.6389} \\
		& & RBHS+          & \regest{1.3546}{2.6891} & \regest{50.5717}{262.7467} & \regest{2.6748}{5.0908} & \regest{37.3644}{79.1549} & \regest{46.1521}{225.8138} \\
		\cmidrule(lr){2-8}
		& \multirow[c]{5}{*}{T} & MCP (conquer)  & \regest{1.4221}{0.4859} & \regest{13.6285}{8.7179} & \regest{2.8051}{0.9744} & \regest{16.4055}{12.3393} & \regest{14.7915}{7.7939} \\
		& & SCAD (conquer) & \regest{1.4931}{0.4461} & \regest{16.6500}{9.8966} & \regest{3.1141}{1.0101} & \regest{16.2618}{11.5426} & \regest{18.2624}{9.3818} \\
		& & Q-MCP (rqPen)  & \regest{1.4654}{0.3404} & \regest{14.8598}{8.4579} & \regest{2.9538}{0.8735} & \regest{15.4781}{3.4575} & \regest{15.9743}{8.6456} \\
		& & Q-SCAD (rqPen) & \regest{1.4693}{0.3475} & \regest{15.1561}{8.9059} & \regest{2.9660}{0.9258} & \regest{15.3635}{3.4631} & \regest{16.2803}{8.9270} \\
		& & RBHS+          & \regest{2.2947}{3.3722} & \regest{89.6815}{320.0397} & \regest{4.3499}{6.0660} & \regest{57.7311}{103.5280} & \regest{92.0007}{329.2699} \\
		\cmidrule(lr){2-8}
		& \multirow[c]{5}{*}{AL} & MCP (conquer)  & \regest{0.9001}{0.2698} & \regest{6.7165}{5.0036} & \regest{1.9329}{0.7546} & \regest{7.7988}{3.3554} & \regest{8.6020}{5.6618} \\
		& & SCAD (conquer) & \regest{0.9385}{0.3024} & \regest{7.5201}{5.8657} & \regest{2.0181}{0.8623} & \regest{8.2552}{3.8754} & \regest{9.4922}{6.5850} \\
		& & Q-MCP (rqPen)  & \regest{1.0726}{0.3227} & \regest{9.1995}{7.6003} & \regest{2.2474}{0.9316} & \regest{12.8304}{4.0139} & \regest{10.1438}{7.9403} \\
		& & Q-SCAD (rqPen) & \regest{1.1139}{0.3247} & \regest{9.9274}{7.9235} & \regest{2.3356}{0.9571} & \regest{13.0526}{3.9484} & \regest{11.0620}{8.5712} \\
		& & RBHS+          & \regest{2.5188}{4.5045} & \regest{165.6114}{735.9608} & \regest{4.9463}{9.0030} & \regest{74.0385}{150.9447} & \regest{167.6018}{706.5102} \\
		\cmidrule(lr){2-8}
		& \multirow[c]{5}{*}{MN} & MCP (conquer)  & \regest{1.2449}{0.3290} & \regest{11.0030}{6.0022} & \regest{2.5391}{0.7661} & \regest{11.7852}{4.8133} & \regest{13.3179}{6.2988} \\
		& & SCAD (conquer) & \regest{1.3263}{0.3070} & \regest{13.5550}{7.3874} & \regest{2.8255}{0.7724} & \regest{12.8468}{4.3159} & \regest{15.6869}{7.3456} \\
		& & Q-MCP (rqPen)  & \regest{1.4307}{0.3221} & \regest{15.2201}{7.9408} & \regest{3.0040}{0.8445} & \regest{15.8730}{3.6501} & \regest{16.6135}{8.4069} \\
		& & Q-SCAD (rqPen) & \regest{1.4209}{0.3217} & \regest{15.1360}{8.1386} & \regest{2.9842}{0.8762} & \regest{15.9598}{3.3932} & \regest{16.5926}{8.9513} \\
		& & RBHS+          & \regest{1.8348}{2.1558} & \regest{43.4752}{149.9894} & \regest{3.5757}{3.8463} & \regest{45.1214}{66.4652} & \regest{45.2193}{150.9650} \\
		\bottomrule
	\end{tabular}
	\par
\end{table}

\clearpage
\begin{table}[!htbp]
	\centering
	\small
	\fontsize{7}{8}\selectfont
	\setlength{\tabcolsep}{2.3pt}
	\renewcommand{\arraystretch}{0.90}
	\setlength{\aboverulesep}{1pt}
	\setlength{\belowrulesep}{1pt}
	\caption{\small{Variable-selection performance of the additional methods: MCP (conquer), SCAD (conquer), Q-MCP (rqPen), Q-SCAD (rqPen), and RBHS+,
		measured by the MCC and accuracy,
		under four error distributions with $n=100$,
		$p\in\{1000,2000,5000\}$, and
		$\tau\in\{0.25,0.50,0.75\}$.
		Entries report the mean (standard deviation) across simulation
		replications. Higher values indicate better performance.
		Accuracy is averaged over all 100 replications. For MCC, superscripts indicate the number of valid replications whenever this number is below 100.}
	}
	\label{tab:additional-selection-all}\par\vspace{3pt}
\begin{tabular}{@{}lllrrrrrr@{}}
		\toprule
		\multirow{2}{*}{$p$} & \multirow{2}{*}{Error} & \multirow{2}{*}{Method} & \multicolumn{2}{c}{$\tau=0.25$} & \multicolumn{2}{c}{$\tau=0.50$} & \multicolumn{2}{c}{$\tau=0.75$} \\
		\cmidrule(lr){4-5}\cmidrule(lr){6-7}\cmidrule(l){8-9}
		& & & \multicolumn{1}{c}{MCC} &\multicolumn{1}{c}{ Accuracy }& \multicolumn{1}{c}{MCC} & \multicolumn{1}{c}{Accuracy} & \multicolumn{1}{c}{MCC} &\multicolumn{1}{c}{Accuracy }\\
		\midrule

		\multirow[c]{20}{*}{1000} & \multirow[c]{5}{*}{N} & MCP (conquer) & \mbox{0.9188{\fontsize{6}{7}\selectfont(0.0853)}} & \mbox{0.9985{\fontsize{6}{7}\selectfont(0.0015)}} & \mbox{0.9547{\fontsize{6}{7}\selectfont(0.0587)}} & \mbox{0.9991{\fontsize{6}{7}\selectfont(0.0011)}} & \mbox{0.9199{\fontsize{6}{7}\selectfont(0.0904)}} & \mbox{0.9986{\fontsize{6}{7}\selectfont(0.0016)}} \\*
		&  & SCAD (conquer) & \mbox{0.9257{\fontsize{6}{7}\selectfont(0.0888)}} & \mbox{0.9986{\fontsize{6}{7}\selectfont(0.0015)}} & \mbox{0.9589{\fontsize{6}{7}\selectfont(0.0540)}} & \mbox{0.9992{\fontsize{6}{7}\selectfont(0.0012)}} & \mbox{0.9367{\fontsize{6}{7}\selectfont(0.0736)}} & \mbox{0.9988{\fontsize{6}{7}\selectfont(0.0013)}} \\*
		&  & Q-MCP (rqPen) & \mbox{0.3601{\fontsize{6}{7}\selectfont(0.1025)}} & \mbox{0.9230{\fontsize{6}{7}\selectfont(0.0446)}} & \mbox{0.3049{\fontsize{6}{7}\selectfont(0.1301)}} & \mbox{0.8727{\fontsize{6}{7}\selectfont(0.0866)}} & \mbox{0.3661{\fontsize{6}{7}\selectfont(0.1016)}} & \mbox{0.9269{\fontsize{6}{7}\selectfont(0.0418)}} \\*
		&  & Q-SCAD (rqPen) & \mbox{0.3296{\fontsize{6}{7}\selectfont(0.0945)}} & \mbox{0.9086{\fontsize{6}{7}\selectfont(0.0498)}} & \mbox{0.2552{\fontsize{6}{7}\selectfont(0.1083)}} & \mbox{0.8321{\fontsize{6}{7}\selectfont(0.0982)}} & \mbox{0.3426{\fontsize{6}{7}\selectfont(0.0970)}} & \mbox{0.9168{\fontsize{6}{7}\selectfont(0.0436)}} \\
\bottomrule
	\end{tabular}\par\vspace{5pt}
\end{table}

\end{document}